\PassOptionsToPackage{nolongtablepatch}{edtable}
\documentclass[a4paper,USenglish,cleveref,thm-restate,nolineno]{socg-lipics-v2021}

\title{Crossing Numbers in the Annulus Revisited}

\author{Grzegorz Gutowski}
{Institute of Theoretical Computer Science, Faculty of Mathematics and Computer Science, Jagiellonian University, Krak{\'o}w, Poland \and \url{https://grzegorz.gutowscy.pl}}
{grzegorz.gutowski@uj.edu.pl}
{https://orcid.org/0000-0003-3313-1237}
{Partially supported by grant no.~2023/49/B/ST6/01738 from National Science Centre, Poland.}

\author{Dominik Jilg}{Universit\"at W\"urzburg, Germany \and
\url{https://www.informatik.uni-wuerzburg.de/en/algo/team/jilg-dominik/}}
{dominik.jilg@uni-wuerzburg.de}{https://orcid.org/0009-0004-4527-9583}{}

\author{Ignaz Rutter}{University of Passau, Germany}
{rutter@fim.uni-passau.de}{https://orcid.org/0000-0002-3794-4406}{}

\author{Alexander~Wolff}{Universit\"at W\"urzburg, Germany \and
  \url{https://www.informatik.uni-wuerzburg.de/en/algo/team/wolff-alexander/}}{}
{https://orcid.org/0000-0001-5872-718X}{}

\authorrunning{G.~Gutowski, D.~Jilg, I.~Rutter, and A.~Wolff} 

\Copyright{Grzegorz Gutowski, Dominik Jilg, Ignaz Rutter, Alexander Wolff}



\relatedversion{} 

\acknowledgements{We thank the anonymous reviewers for pointing out
errors in an earlier version of this paper.}

\hideLIPIcs
\EventEditors{John Q. Open and Joan R. Access}
\EventNoEds{2}
\EventLongTitle{42nd Conference on Very Important Topics (CVIT 2016)}
\EventShortTitle{CVIT 2016}
\EventAcronym{CVIT}
\EventYear{2016}
\EventDate{December 24--27, 2016}
\EventLocation{Little Whinging, United Kingdom}
\EventLogo{}
\SeriesVolume{42}
\ArticleNo{23}

\usepackage{booktabs}
\usepackage{mathtools}
\usepackage{stmaryrd}
\usepackage{array}
\usepackage{siunitx}
\usepackage{xcolor}
\usepackage[size=footnotesize,disable]{todonotes}
\usepackage{xspace}
\usepackage[disableredefinitions]{complexity}
\usepackage{gensymb}
\usepackage{cite}
\usepackage{pgfplots}
\usepackage{tikz}
\usetikzlibrary{arrows.meta,backgrounds,fit}
\usepackage{amsmath}
\usepackage{tcolorbox}
\usepackage{caption}
\usepackage{apptools}
\usepackage{float}
\usepackage{graphicx}

\newcommand{\dummy}[1]{}
\newcommand{\restateref}[1]{\IfAppendix{\hyperref[#1]{$\star$}}{\hyperref[#1*]{$\star$}}}
\newcommand{\crstar}{\hyperref[thm:cr*]{$\star$}}
\newcommand{\pcrstar}{\hyperref[thm:eq*]{$\star$}}
\newcommand{\ocrstar}{\hyperref[thm:ocr*]{$\star$}}

\newcommand{\defproblem}[4]{
  \begin{tcolorbox}%
    \begin{list}{}{%
      \setlength{\labelwidth}{0.13\linewidth}%
      \setlength{\labelsep}{0.01\linewidth}%
      \setlength{\leftmargin}{0.115\linewidth}%
      \setlength{\rightmargin}{-0.015\linewidth}%
      \setlength{\itemsep}{.5ex}%
      \setlength{\parsep}{0pt}%
      \setlength{\topsep}{0pt}%
      \setlength{\partopsep}{0pt}%
      \renewcommand{\makelabel}[1]{\normalfont\sffamily\bfseries\color{gray}##1\hfil}%
    }
      \item[Problem:] #1
      \item[Input:] #2
      \item[#4:] #3
    \end{list}
  \end{tcolorbox}
}
\newcommand{\defdecproblem}[3]{\defproblem{#1}{#2}{#3}{Task}}

\pgfplotsset{compat=1.18,small,scale only axis}
\graphicspath{{./figures/}}

\DeclareMathOperator{\crc}{cr}
\DeclareMathOperator{\scrc}{scr}
\DeclareMathOperator{\ocrc}{ocr}
\DeclareMathOperator{\pcrc}{pcr}

\theoremstyle{definition}

\crefname{problem}{Problem}{Problems}
\Crefname{problem}{Problem}{Problems}
\newcommand{\probname}[1]{{\normalfont\textsc{#1}}\xspace}

\newcommand{\ORCM}{\probname{One-Sided Radial Crossing Minimization}}
\newcommand{\AOCN}{\probname{Annulus Odd Crossing Number}}
\newcommand{\APCN}{\probname{Annulus Pair Crossing Number}}
\newcommand{\ACN}{\probname{Annulus Crossing Number}}
\newcommand{\POPCN}{\probname{Pair-of-Pants Crossing Number}}
\newcommand{\Partition}{\probname{Partition}}

\newcommand{\link}{\mathrel{\raisebox{1pt}{$\scriptstyle\to$}}}
\newcommand{\dlink}{\mathrel{\raisebox{1pt}{$\scriptstyle\leftrightarrow$}}}

\newcounter{dummy}

\theoremstyle{claimstyle}

\newcommand{\bino}[1]{\llbracket #1 \rrbracket}

\definecolor{dark blue}{rgb}{0.121,0.47,0.705}
\let\emph\relax\DeclareTextFontCommand{\emph}{\color{dark blue}\em}

\theoremstyle{plain}
\newtheorem*{theorem*}{Theorem}

\begin{document}
\maketitle

\begin{abstract}
Given a drawing of a graph in the plane, one can count the number of crossings in different ways:
the \emph{crossing number} counts the total number of crossings,
the \emph{pair crossing number} counts the number of pairs of edges that cross,
and the \emph{odd crossing number} counts the number of pairs of edges that cross an odd number of times.
For a graph, the corresponding numbers are defined to be the minima over all drawings.
Pelsmajer, Schaefer, and \v{S}tefankovi\v{c} [GD 2005, DCG 2008] investigated the three crossing numbers in the annulus setting, where the vertices of a bipartite graph are placed on two concentric circles according to prescribed cyclic orders, and the edges are drawn in the annulus formed by the circles.
In this setting, they constructed a family of instances whose crossing number exceeds their odd crossing number by an arbitrarily large additive amount.
Then they used this difference to construct a family of graphs that separate the two crossing numbers with respect to drawings in the plane.
In the annulus setting they further showed that the crossing number can be computed in polynomial time (by solving a linear program) and conjectured that crossing number and pair crossing number are equal.

We resolve this twenty-year-old conjecture in the affirmative: by a
surprisingly simple averaging argument, we show that the two crossing
numbers coincide in the annulus setting.
Moreover, we show that computing the crossing number (and the pair
crossing number) in the annulus setting can be reduced to computing a
single minimum $s$--$t$ cut in a network with $2m+2$ nodes and
$O(m^2)$ links, where $m$ is the number of edges of the given graph.
Next, we prove that computing the odd crossing number is weakly
\NP-hard in the weighted case.
Finally, we discuss extensions from the annulus (which is homeomorphic
to the sphere with two disjoint holes) to the sphere with three holes and
propose the first polynomial-time algorithm for computing the 
crossing number in this setting, thereby settling a long-standing open 
problem by Schaefer [Electron.\ J.\ Combin., 2013].
\end{abstract}

\section{Introduction}

A topological drawing $\Gamma$ of an undirected graph~$G$ is a mapping
such that every vertex~$v$ of~$G$ is mapped to a distinct
point~$\Gamma(v)$ of the plane and every edge $e=uv$ of~$G$ is
mapped to a simple plane curve $\Gamma(e)$ that connects the two
points $\Gamma(u)$ and $\Gamma(v)$.
No edge contains a vertex other than its endpoints, edge interiors
intersect only at proper crossings, and no three edges cross at the same
point. Given such a drawing $\Gamma$,
one can count the number of crossings in different ways:
\begin{itemize}
\item the \emph{crossing number} $\crc(\Gamma)$ counts the total
  number of crossings in $\Gamma$ (that is, the number of points in the plane
  where two edges cross),
\item the \emph{pair crossing number} $\pcrc(\Gamma)$ counts the
  number of pairs of edges that cross, and
\item the \emph{odd crossing number} $\ocrc(\Gamma)$ counts the number
  of pairs of edges that cross an odd number of times.
\end{itemize}
For a graph $G$, the corresponding numbers $\crc(G)$, $\pcrc(G)$, and
$\ocrc(G)$ are defined to be the minima over all drawings.
A drawing is \emph{simple} if no edge crosses itself, no two
edges cross more than once, and adjacent edges do not cross.
The minimum crossing number $\crc(G)$ is attained by a simple drawing of $G$.
This follows from the standard \emph{rerouting argument}: if two edges
$e$ and $f$ have two points in common (crossings or a shared endpoint),
consider the subarcs of $e$ and $f$ between these points and redraw the
subarc with more crossings with other edges alongside the other one.
This does not increase the number of crossings with other edges and
removes at least one crossing between $e$ and $f$.
Note that the argument fails for $\pcrc$ and $\ocrc$, since the
rerouted edge may cross edges that it did not cross before.
Pach and T{\'o}th~\cite{pach_toth_2000} formally introduced $\pcrc(G)$ and
$\ocrc(G)$, and showed that, for every
graph $G$, $\crc(G) \le 2 \cdot \ocrc(G)^2$.  Garey and
Johnson~\cite{garey_johnson_1983} proved that the decision problem for
$\crc(G)$ is \NP-complete. Pach and T{\'o}th proved the corresponding
result for $\ocrc(G)$ and showed that the decision problem for
$\pcrc(G)$ is \NP-hard; its membership in \NP\ was established later by
Schaefer, Sedgwick, and \v{S}tefankovi\v{c}~\cite{schaefer_sedgwick_stefankovic_2003}.
These complexity results were
later complemented by Pelsmajer, Schaefer, and
\v{S}tefankovi\v{c}~\cite{pelsmajer_crossing_2011},
who showed that the corresponding decision problems for $\crc(G)$ and
$\ocrc(G)$ are \NP-complete
also for graphs with (or without) a given rotation system, even for
graphs of maximum degree~3.  They also studied multigraphs with fixed
rotation system.
As Schaefer~\cite{Schaefer2013} observed in his survey about crossing numbers, 
the three notions have often been confused.  Clearly, for every graph~$G$, $\ocrc(G) \le \pcrc(G) \le \crc(G)$. 
It was long open whether the three
notions coincide.  The famous Hanani--Tutte theorem established a remarkable connection:
\begin{theorem*}[Hanani~\cite{Chojnacki-FM34}, Tutte~\cite{Tutte-JCT70}]
  For every graph $G$, if $\ocrc(G) = 0$, then $\crc(G) = 0$.
\end{theorem*}
Finally, Pelsmajer et al.~\cite{pelsmajer_odd_2008,pelsmajer-odd-GD05}
showed that there is a graph whose odd crossing number is less than
its pair crossing number.  
They first showed this for a weighted matching (with only four edges) in the annulus with the
cyclic order of its endpoints prescribed on each boundary circle.
Then they translated this instance into
a family of graphs $(G_i)_{i \geq 1}$ that separate the two crossing numbers with respect
to drawings in the plane (with $\ocrc(G_i)\le(\sqrt{3}/2+o(1))\pcrc(G_i)$).

Pelsmajer et al.\ also investigated the computational
complexity of determining the annulus crossing
number
(also called {\em (bipartite) cylindrical crossing number}).
To this end, they reduce the problem of routing the edges of the given
graph within the annulus to a combinatorial problem, which they then
solve by linear programming.

A \emph{cyclically ordered weighted bipartite graph} is a tuple
$G=(U,V,\sigma_U,\sigma_V,E,w)$, where $(U\cup V,E)$ is a
bipartite graph\footnote{Pelsmajer et al.~\cite{pelsmajer_odd_2008} do
  not restrict graphs to being bipartite.  We make this simplification
  since edges that connect vertices on the same circle of the annulus
  do not cause any double crossings, and it is easy to preprocess
  these edges when minimizing (weighted) crossings.}
with vertex classes $U$ and $V$, $\sigma_U$ and $\sigma_V$ are
their respective cyclic orders, and $w$ assigns each edge~$e$ a positive
integer weight $w_e=w(e)$.
In the unweighted case, $w_e=1$ for every edge~$e$.
An \emph{annulus matching} is such a graph in which every vertex has
degree~$1$.
An \emph{annulus drawing} of~$G$ places $U$ and $V$ on two concentric
circles, $U$ on the inner circle in order~$\sigma_U$ and $V$ on the
outer circle in order~$\sigma_V$. Both orders are read clockwise, and
each edge is drawn as
a simple curve in the annulus that meets the two circles only at its endpoints.
From now on, ``drawing'' always means annulus drawing.

In a drawing~$\Gamma$, each crossing of two edges $e$ and~$f$ contributes
$w_e w_f$ to $\crc(\Gamma)$. The pair contributes $w_e w_f$ to
$\pcrc(\Gamma)$ if the edges cross at least once and to $\ocrc(\Gamma)$
if they cross an odd number of times. We write $\crc(G)$, $\pcrc(G)$,
and $\ocrc(G)$ for the respective minima over all annulus drawings of~$G$.
As in the plane, $\crc(G)$ is attained by a simple annulus drawing.
The rerouting argument carries over if the two subarcs are compared by 
the total weight of the edges other than $e$ and $f$ that they cross, counted once per crossing.

\begin{nolinenumbers}
\defdecproblem%
{\ACN, \textsc{Annulus ( Pair $|$ Odd ) Crossing Number}}
{A cyclically ordered weighted bipartite graph~$G$ and a non-negative
    integer~$k$.}%
{Is $\crc(G)$ (respectively, $\pcrc(G)$ or $\ocrc(G)$) at most~$k$?}%
\end{nolinenumbers}
In all three problems, the edge weights and~$k$ are encoded in binary.
Throughout, we assume that $G$ has at least one edge and no isolated
vertices; removing isolated vertices changes none of the three counts.
Let $m=|E|$ and $\hat{w}=1+\max_{e\in E} w_e$.

Bachmaier~\cite{Bachmaier-TVCG07} considered a related problem, \ORCM,
where only one of the two cyclic orders, $\sigma_U$, is given, and the
task is to find the second order, $\sigma_V$, and a routing of the
edges such that the number of crossings is minimum.  He showed that
the problem is \NP-hard and adapted the Sugiyama framework to the
radial setting (with several concentric circles).  For \ORCM, Hong and
Nagamochi~\cite{hong_old_2008} presented an approximation algorithm
with a ratio of 15, which they later improved to
$4.3992$ for instances where the vertices on the variable side have degree
at least~$2$~\cite{hong_new_2009}. Apparently unaware of the results of
Pelsmajer et al., Hong and Nagamochi~\cite{hong_new_2009} asked whether \ACN\ can be solved in
polynomial time and mentioned that their work implies a 3-approximation.

\subparagraph{Our Contribution.}

In \cref{sec:preliminaries}, using so-called covering spaces~\cite[Section 1.3]{hatcher01},
we first show that both \ACN\ and \APCN\ admit optimal solutions in
which every edge is drawn as an Archimedean spiral (which has constant
speed in both radial and angular direction).
For annulus matchings, this also holds for \AOCN.

Then, in \cref{sec:algorithm}, we improve the following result of
Pelsmajer et al.~\cite{pelsmajer_odd_2008}.
\begin{theorem*}[\!\!\cite{pelsmajer_odd_2008}]
  \ACN\ can be solved in polynomial time.
\end{theorem*}
Pelsmajer et al.~\cite{pelsmajer_odd_2008} reduce the problem to
linear programming with $O(m^2)$ variables and constraints.  Actually,
their linear program is a \emph{convex cost integer dual network flow
  problem} that can be solved in $O(m^3 \log m)$ time with existing
techniques~\cite{AhujaHO03}.

We show that computing the annulus crossing number reduces to a
{\em single} minimum $s$--$t$ cut computation.  In our flow network,
the links that leave the source side and go across the cut are in
one-to-one correspondence with the pairs of edges that cross in a
drawing in the annulus.
\begin{restatable}[{\crstar}]{theorem}{thmcr}
  \label{thm:cr}
  \ACN\ can be solved in $O(m^{2+o(1)}\log \hat{w})$ time.
\end{restatable}
For polynomially bounded weights, including the unweighted case, the running time is $O(m^{2+o(1)})$. 

Next we complement the following negative result of Pelsmajer et
al.~\cite{pelsmajer_odd_2008}.
\begin{theorem*}[\!\!\cite{pelsmajer_odd_2008}]
  \label{thm:neq}
  For some cyclically ordered weighted bipartite graph $G$, $\ocrc(G) \ne \crc(G)$.
\end{theorem*}
Pelsmajer et al.\ conjectured that the pair crossing number and the
crossing number are equal in the annulus setting.  In
\cref{sec:main-result}, we prove their conjecture.  This is our main result.

\begin{restatable}[{\pcrstar}]{theorem}{thmpcrsummary}
  \label{thm:eq}
  For every cyclically ordered weighted bipartite graph~$G$, $\pcrc(G) = \crc(G)$.
\end{restatable}

For the odd crossing number, we address the complexity of computing it
in the annulus, which Pelsmajer et al.~\cite{pelsmajer_odd_2008,pelsmajer-odd-GD05}
left open.
In \cref{sec:odd-hardness} we give a reduction from \Partition\ that constructs an annulus matching with binary-encoded weights in which
minimizing the odd crossing number amounts to partitioning the edges
into two classes whose total weights are as close as possible.

\begin{restatable}[{\ocrstar}]{theorem}{thmocr}
  \label{thm:ocr}
  \AOCN\ is weakly \NP-hard.
\end{restatable}

Finally, we take a step beyond the annulus. The \emph{sphere with $k$
holes} is obtained by removing the interiors of $k$ disjoint disks from
the sphere; for $k=2$ this is an annulus.
Pelsmajer et al.~\cite{pelsmajer_odd_2008} studied crossing numbers on
these surfaces. \POPCN, the 3-hole analogue of \ACN, admits an optimal
\emph{Archimedean tripod drawing}
(\cref{sec:three-holes,fig:redrawing_3holes}). Using this normal form,
we extend our minimum-cut construction to obtain a polynomial-time
algorithm for \POPCN; see \cref{sec:three-hole-algorithm}, where we
employed large language models to cope with the additional technical
complexity.  Our result answers an open question\footnote{Other than Schaefer's definition, our result insists on the input graph being tripartite.}
 of Schaefer
\cite[p.~73]{Schaefer2013}.
\newcommand{\popcnstar}{\hyperref[thm:popcn:appendix-start]{$\star$}}
\begin{restatable}[{\popcnstar}]{theorem}{thmpopcn}
  \label{thm:popcn}
  \POPCN\ can be solved in $O(m^{11+o(1)}\log \hat{w})$ time.
\end{restatable}

\section{Preliminaries}
\label{sec:preliminaries}

In the annulus setting, let $G$ be a cyclically ordered weighted
bipartite graph with $m$ edges.
Our results also hold for multigraphs, but, to simplify the
presentation, we assume that $G$ has no multiple edges.
This is not an important restriction. To see this, fix any of the three counts. Among multiple edges with the same endpoints, choose
one whose contribution to this count with edges outside the set is smallest per unit
of its own weight. Reroute the others alongside it. This does not increase
the chosen count, and the set then behaves like a single edge whose weight
is the sum of the individual weights.

\subparagraph{Coverings and the Lifting Property.}

Compared to drawings between two parallel lines, the interactions between curves in annulus drawings can be more involved. We use the concept of coverings from topology to transfer the problem to a periodic setting on two linear layers.  Formally, a \emph{covering space} of a topological space $X$ is a topological space $\tilde X$ together with a continuous map $p \colon \tilde X \to X$ that satisfies the following: every point $x \in X$ has an open neighborhood $U \subseteq X$ such that $p^{-1}(U)$ is a disjoint union of open sets in $\tilde X$, each of which is homeomorphically mapped to $U$ by $p$.  A \emph{universal covering} of $X$ is a covering by a space $\tilde X$ that is simply connected.  The universal covering of a space is unique up to isomorphism.

It is convenient to consider a curve in a space $X$ as a continuous map $c \colon I \to X$, where $I = [0,1]$ denotes the unit interval.  Lifts of maps are a key concept.  A \emph{lift} of a continuous map $f \colon Y \to X$ is a map $\tilde f \colon Y \to \tilde X$ with $f = p \circ \tilde f$.
In particular, coverings have the \emph{path lifting property}~\cite[Proposition 1.30 ff.]{hatcher01}, which says that for each curve $c \colon I  \to X$ and each lift $\tilde x_0$ of $x_0 = c(0)$, there is a unique lift $\tilde c \colon I \to \tilde X$  with $\tilde c(0) = \tilde x_0$.  More generally, it holds that, for any $t \in I$ and $\tilde x$ that is a lift of $x=c(t)$, there is a unique lift $\tilde c \colon I \to \tilde X$ with $\tilde c(t) = \tilde x$.

\subparagraph{Lifts of Annulus Drawings.}

\begin{figure}[ht]
    \centering
    \includegraphics[page=1]{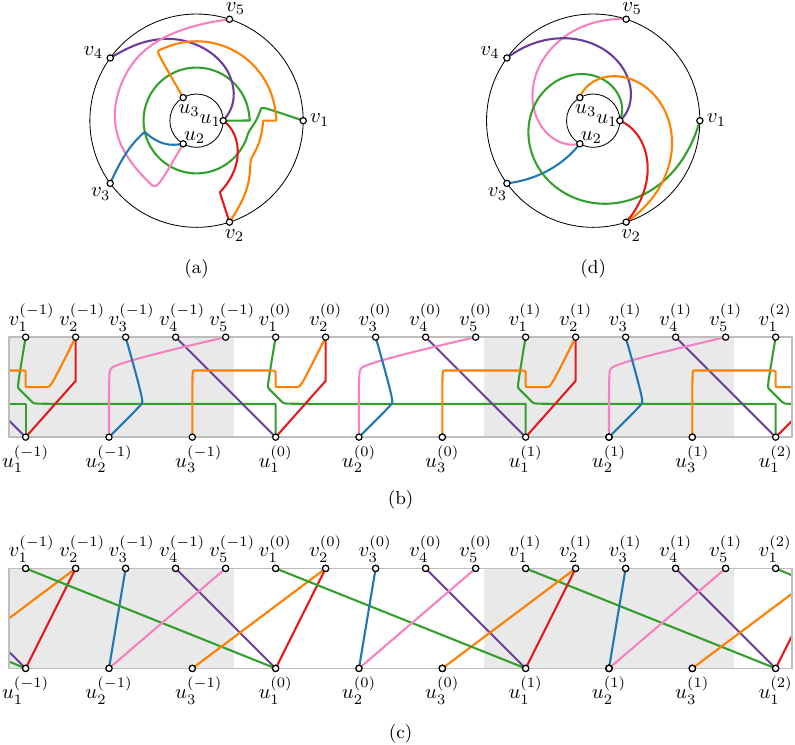}
    \caption{(a) A drawing $\Gamma$ with non-monotone edges in the annulus $A$, (b)~the lift of $\Gamma$ to the infinite strip $S$, (c)~the straightened drawing $\bar\Gamma$, (d)~projecting $\bar\Gamma$ back to $A$ yields $\Gamma'$.}
    \label{fig:lift}
\end{figure}

For any fixed $u_1 \in U$ and $v_1 \in V$, we can \emph{linearize} the
cyclic orders~$\sigma_U$ and~$\sigma_V$ to obtain linear
orders~$\pi_U$ and~$\pi_V$ with minima~$u_1$ and~$v_1$, respectively.
This allows us to number vertices in~$U$ as $u_1,\dots,u_{|U|}$
according to~$\pi_U$ and to number vertices in~$V$ as
$v_1,\dots,v_{|V|}$ according to~$\pi_V$.
Recall that $\mathbb S^1$ is obtained from the interval $[0,1]$ by identifying its endpoints.
Let $\Gamma$ be an annulus drawing of~$G$.
Let $A = \mathbb S^1 \times [0,1]$ denote the annulus into which the edges of $G$ are drawn and let $S = \mathbb R \times [0,1]$ denote the infinite strip between two parallel lines.  It is well known that $S$ is the universal covering of $A$ via the map $p(x,y) = (x \bmod 1, y)$, where $x \bmod 1 := x - \lfloor x \rfloor$ is the fractional part of $x$; see \cref{fig:lift}.
\newcommand{\cross}{\mathrm{cr}}

For each point $u_i$ on the inner circle, $p^{-1}(u_i)$ consists of infinitely many translated copies on the lower boundary line of $S$ and any pair has integral difference.
For $a \in \mathbb Z$, let $u_i^{(a)}$ denote the preimage of $u_i$
that lies in the interval $[a,a+1)$.  We likewise define $v_j^{(b)}$.
We choose the coordinates such that the clockwise direction on both
circles corresponds to increasing~$x$ and such that
$u_1^{(0)},\dots,u_{|U|}^{(0)}$ and $v_1^{(0)},\dots,v_{|V|}^{(0)}$
appear in this order in $[0,1)$.
Let $\gamma$ be a curve that connects $u_i$ to $v_j$ in $\Gamma$.
The curve $\gamma$ lifts to a family of curves, each connecting one of the points $u_i^{(a)}$ to some point $v_j^{(b)}$.
Let $\gamma^{(a)}$ denote the curve in the lift of $\gamma$ that starts at $u_i^{(a)}$.
If $\gamma^{(a)}$ connects $u_i^{(a)}$ to $v_j^{(b)}$, then $\gamma^{(a+k)}$ connects $u_i^{(a+k)}$ to $v_j^{(b+k)}$ for every $k \in \mathbb Z$.

For simplicity, we assume that all curves are parameterized locally
injectively, i.e., they are described by locally injective continuous
maps from~$I$ to~$A$.  We further assume that any two distinct
curves~$c_1$ and~$c_2$ intersect only in a finite number of points.
Let $\cross(c_1,c_2)$ denote the number of proper crossings between
the interiors of~$c_1$ and~$c_2$.

\begin{restatable}[\restateref{lem:lifting-properties}]{lemma}{lemliftingproperties}
    \label{lem:lifting-properties}
    Let $\Gamma$ be a drawing.  We have the following properties:
    \begin{enumerate}[(a)]
    \item A curve $\gamma \in \Gamma$ does not cross itself if and
      only if (i)~no lift~$\gamma^{(a)}$ crosses itself and (ii)~any
      two of its lifts $\gamma^{(a)}$ and $\gamma^{(b)}$ with
      $a \ne b \in \mathbb Z$ are disjoint.
      
    \item For any two distinct curves $\gamma,\rho \in \Gamma$, we have $\cross(\gamma,\rho) = \sum_{k \in \mathbb Z} \cross(\gamma^{(0)},\rho^{(k)})$.
    
    \item Moreover, the number of crossings of $\gamma$ is $\sum_{(\rho,k) \in \Gamma \times \mathbb Z \setminus \{(\gamma,0)\}} \cross(\gamma^{(0)},\rho^{(k)})$.
    \end{enumerate}
\end{restatable}

This point of view gives us a natural candidate curve to connect $u_i^{(a)}$ to $v_j^{(b)}$, namely the straight-line segment (with a linear parametrization).  We refer to the process of replacing each curve in the lifted drawing $\tilde \Gamma$ by a straight-line connection between its endpoints as \emph{straightening}; see \Cref{fig:lift}(c).  Mapping the straightened drawing back to the annulus, we obtain a drawing where each curve is represented by an \emph{Archimedean spiral}, which has constant speed both in the radial and in the angular direction; see \Cref{fig:lift}(d).  We call such a drawing an \emph{Archimedean drawing}.
By slightly moving the vertices along their circles, which changes
neither the cyclic orders nor any crossing count, we may assume that no
three segments of a straightened drawing pass through a common point.

Note that two curves in the strip with pairwise distinct endpoints cross
an odd number of times exactly when their endpoints appear in different
orders on the top and bottom boundary lines. Two straight-line segments
cross once in this case and do not cross otherwise. Consequently,
straightening increases neither the number of crossings of any pair of
edges nor the set of pairs that cross. It also preserves crossing parity
for every pair of independent (that is, nonadjacent) edges, and hence preserves the odd crossing number for annulus matchings. We 
summarize this.

\begin{lemma}
\label{straighten}
    Straightening an annulus drawing $\Gamma$ yields an Archimedean
    drawing $\Gamma'$ with $\crc(\Gamma') \le \crc(\Gamma)$ and
    $\pcrc(\Gamma') \le \pcrc(\Gamma)$.
    If $G$ is an annulus matching, then also
    $\ocrc(\Gamma') = \ocrc(\Gamma)$.
\end{lemma}

\subparagraph{Linearized Instances.}
Fix linearizations $\pi_U$ and $\pi_V$ of $\sigma_U$ and $\sigma_V$, respectively.
For an edge $e$, let $u_e\in U$ and $v_e\in V$ denote its endpoints.
For distinct edges $e$ and $f$, we say that $e$ is \emph{left of} $f$
if $u_e\le_{\pi_U}u_f$ and $v_e\le_{\pi_V}v_f$.
Two distinct edges are \emph{adjacent} if they share an endpoint, and
\emph{independent} otherwise.
We classify ordered pairs $(e,f)$ of distinct edges as follows.
If $e$ and $f$ are independent, then $(e,f)$ is \emph{parallel} if $e$ is
left of $f$, and \emph{alternating} if $u_e<_{\pi_U}u_f$ and
$v_f<_{\pi_V}v_e$.
If $e$ and $f$ are adjacent and $e$ is left of $f$, then $(e,f)$
is \emph{neighboring}.
Let~$\mathcal P$, $\mathcal A$, and~$\mathcal N$ be the sets of
parallel, alternating, and neighboring pairs, respectively.
Since $G$ has no multiple edges, exactly one ordering of each pair $\{e,f\}$ lies in
$\mathcal P\cup\mathcal A\cup\mathcal N$.

For a fixed linearization and a drawing $\Gamma$ in the annulus $A$,
the \emph{shift} of the edge~$u_iv_j$ represented by the
curve~$\gamma$ in~$\Gamma$ is the unique integer $b$ such that
$\gamma^{(0)}$ connects~$u_i^{(0)}$ to~$v_j^{(b)}$.
A~\emph{shift assignment} is a function
$\delta \colon E \to \mathbb{Z}$, and the shifts of all edges form the
shift assignment~$\delta_\Gamma$ of~$\Gamma$.
Conversely, every shift assignment $\delta$ yields an Archimedean drawing
$\Gamma_\delta$: for every edge $e=u_iv_j$ and integer $a$, connect
$u_i^{(a)}$ and $v_j^{(a+\delta(e))}$ by a line segment in the infinite
strip and map the result back to the annulus.  For distinct edges~$e$
and~$f$, let $\crc_\delta(e,f)$ be the unweighted number of
crossings of~$e$ and~$f$ in~$\Gamma_\delta$.
We summarize these observations.
\begin{observation}
  \label{obs:shifts_drawings}
    \begin{enumerate}[(i)]
    \item Every drawing $\Gamma$ yields a shift assignment $\delta_\Gamma$.
    \item Every shift assignment $\delta$ yields an Archimedean drawing
    $\Gamma_\delta$ with $\delta_{\Gamma_\delta}=\delta$.
     \item Adding the same integer to all shifts does not change
    $\crc_\delta(e,f)$.
    \end{enumerate}
  \end{observation}

\subparagraph{Crossing Contributions of Shifts.}

For a Boolean expression~$B$, let $\bino{B}$ be $1$ if $B$ is true and $0$ otherwise.

In the Archimedean drawing~$\Gamma_\delta$, the 
contributions of distinct edges $e,f$ are
\[
\pcrc_\delta(e,f)=\bino{\crc_\delta(e,f)>0},\qquad
\ocrc_\delta(e,f)=\bino{\crc_\delta(e,f)\text{ is odd}}.
\]

For a fixed linearization, we write $\crc(\delta)$,
$\pcrc(\delta)$, and $\ocrc(\delta)$ for the respective weighted
crossing numbers of $\Gamma_{\delta}$. Explicitly,
\[
\crc(\delta)=\hspace{-2ex}\sum_{\{e,f\}\subseteq E}\hspace{-1ex}w_e w_f\crc_\delta(e,f),\enspace
\pcrc(\delta)=\hspace{-2ex}\sum_{\{e,f\}\subseteq E}\hspace{-1ex}w_e w_f\pcrc_\delta(e,f),\enspace
\ocrc(\delta)=\hspace{-2ex}\sum_{\{e,f\}\subseteq E}\hspace{-1ex}w_e w_f\ocrc_\delta(e,f).
\]

A lift of $e$ crosses a lift of $f$ in the infinite strip precisely
when their endpoints occur in strictly inverted orders on the two
boundary lines; in particular, lifts that share an endpoint do not
cross. Counting these lifts gives\\

\vspace*{-6ex}

\[
\crc_\delta(e,f)=
\begin{cases}
|\delta(e)-\delta(f)|,&(e,f)\in\mathcal P,\\
|\delta(e)-\delta(f)+1|,&(e,f)\in\mathcal A,\\
\max\big\{\delta(e)-\delta(f)-\bino{u_e=u_f},\;\delta(f)-\delta(e)-\bino{v_e=v_f}\big\},&(e,f)\in\mathcal N\text{.}
\end{cases}
\]
This yields $\crc_\delta(e,f)\ge|\delta(e)-\delta(f)|-1$
for every pair $\{e,f\}$ of distinct edges.
For oriented curves on an oriented
surface, the \emph{signed crossing number} $\scrc(c_1,c_2)$ counts
each such crossing with sign $+1$ if $c_2$ crosses $c_1$ from left
to right and with sign $-1$ otherwise.
Thus $\scrc(c_2,c_1)=-\scrc(c_1,c_2)$. For oriented edges $e,f$ in a
drawing~$\Gamma$, we write $\scrc_\Gamma(e,f)$ for the signed crossing
number of their curves. In the annulus, we orient edges from~$U$
to~$V$.

Let $\scrc_\delta(e,f)=\scrc_{\Gamma_\delta}(e,f)$.
Assume that $e$ and~$f$ are independent.
Let $e^{(0)}$ be the lift of~$e$ that starts at $u_e^{(0)}$.
A lift~$f'$ of~$f$ that crosses~$e^{(0)}$ contributes $+1$ ($-1$) to
$\crc_\delta(e,f)$ if $f'$ starts to the left (right) of~$e^{(0)}$.

Since the lifts of~$f$ are parallel, all these crossings have the same sign.
Counting them with sign yields\\

\vspace*{-6ex}

\begin{equation}
  \label{eq:bino_cr}
  \begin{aligned}
    \scrc_\delta(e,f)&=\delta(f)-\delta(e)+\bino{u_f<_{\pi_U}u_e}-\bino{v_f<_{\pi_V}v_e},\\
    \crc_\delta(e,f)&=|\scrc_\delta(e,f)|.
  \end{aligned}
\end{equation}
For an integer~$t$,
increasing $\delta(f)$ by~$t$ increases $\scrc_\delta(e,f)$ by~$t$;
increasing $\delta(e)$ by~$t$ decreases $\scrc_\delta(e,f)$ by~$t$.
Also, $\delta(e)<\delta(f)$ implies $\scrc_\delta(e,f)\ge0$.

\section{Crossing Number in the Annulus}
\label{sec:algorithm}

Fix arbitrary linearizations $\pi_U,\pi_V$ of $\sigma_U,\sigma_V$.
We first show that there exists an optimal Archimedean drawing with at most three distinct shifts.
Then, we show that such a drawing can be found by solving a single minimum $s$--$t$ cut instance of bounded size.

\begin{lemma}
\label{lem:three-shifts}
There exists a crossing-number-optimal Archimedean drawing of $G$ with every shift in $\{0,1,2\}$.
\end{lemma}
\begin{proof}
By \cref{straighten}, there is an optimal Archimedean drawing
$\Gamma_\delta$ of $G$.
By the rerouting argument, no two edges cross more than once in
$\Gamma_\delta$: otherwise, rerouting one of them along the other
between two of their crossings would yield a drawing with smaller
weighted crossing number.
Hence, $\crc_\delta(e,f)\le1$ for any two edges $e$ and $f$.
As $\crc_\delta(e,f)\ge|\delta(e)-\delta(f)|-1$, we get $|\delta(e)-\delta(f)|\le2$.
Hence the largest and smallest shifts differ by at most two.
By \cref{obs:shifts_drawings}\,(iii), subtracting the smallest shift
from every shift yields an Archimedean drawing with the same number of
crossings where every shift is in $\{0,1,2\}$.
\end{proof}

\subparagraph{Encoding Shifts and Crossing Numbers.}

For each edge $e$, we introduce two binary variables~$x_{e,1}$
and~$x_{e,2}$ with the intended meaning
\[
x_{e,1}=\bino{\delta(e)\ge1},\qquad x_{e,2}=\bino{\delta(e)\ge2}.
\]
Under the constraint $x_{e,2}\le x_{e,1}$, the assignment
$(x_{e,1},x_{e,2})=(0,1)$ is excluded; the assignments
$(0,0),(1,0),(1,1)$ encode shifts $0,1,2$, respectively, and
$\delta(e)=x_{e,1}+x_{e,2}$.

For independent edges~$e$ and~$f$ with shifts in $\{0,1,2\}$, we have \\

\vspace*{-6ex}

\begin{equation}
\label{eq:cut-cost}
\crc_\delta(e,f)=|\scrc_\delta(e,f)|=
\begin{cases}
  |x_{e,1}-x_{f,1}|+|x_{e,2}-x_{f,2}|, &(e,f)\in\mathcal P,\\
  1-x_{f,1}+|x_{e,1}-x_{f,2}|+x_{e,2}, &(e,f)\in\mathcal A.
\end{cases}
\end{equation}

\subparagraph{The Network.}

Construct a directed flow network $\mathcal F_G$ with source $s$, sink $t$, and two nodes
$e_1,e_2$ for every $e\in E$.
Node $e_1$ is associated with variable $x_{e,1}$, 
and node $e_2$ is associated with variable $x_{e,2}$.
Our construction will ensure that
an $s$--$t$ cut represents a binary assignment by setting $x_{e,i}=1$
if and only if~$e_i$ lies on the source side.
The \emph{cost} of a cut is the sum
of the capacities of links directed from the source side to the sink side.

We will use the following contributions of links to the cost of a cut to encode the contributions of pairs of edges to $\crc(\delta)$.
For a node with associated variable~$x$, a link of capacity $c$ from $s$
to that node contributes $c(1-x)$ to the cost of the cut, and a
link of capacity~$c$ from that node to~$t$ contributes $cx$.  For two
nodes associated with variables~$x$ and~$x'$, a link of capacity~$c$
directed from the first to the second contributes $cx(1-x')$;
two opposite links, written with a double arrow~$\dlink$, contribute $c|x-x'|$.

\begin{figure}[p]
  \centering
  \begin{subfigure}{\linewidth}
    \centering
    \begingroup
\input{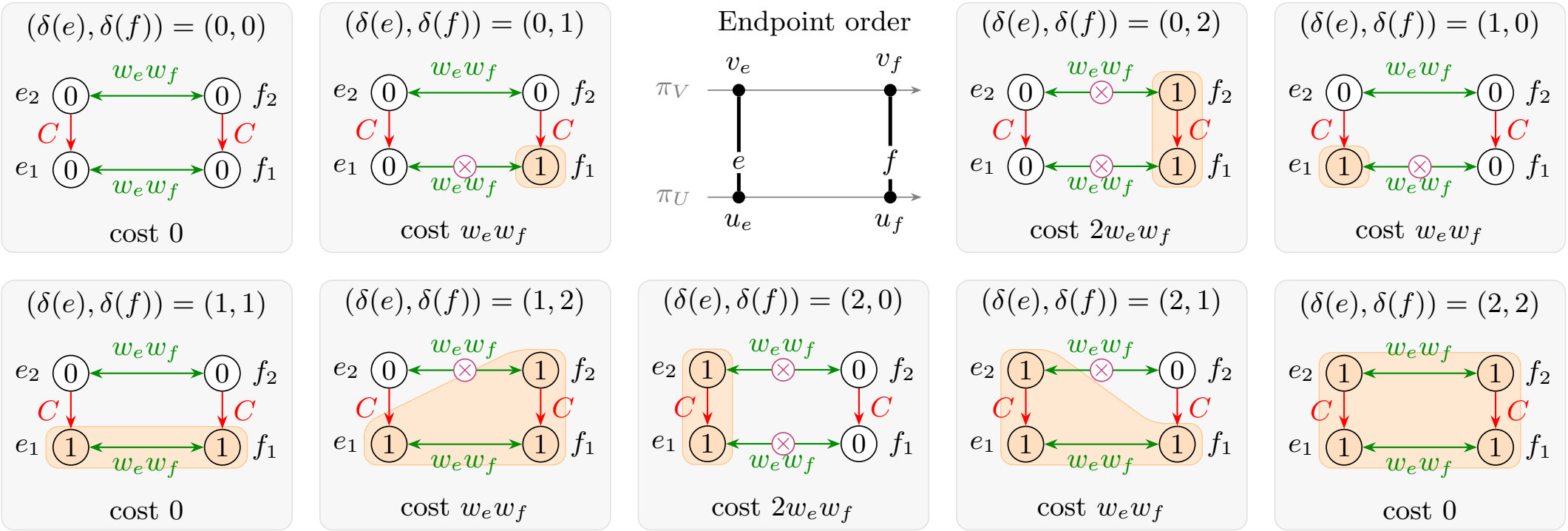}
\flowMeasureSketch{0}
\resizebox{\linewidth}{!}{%
\begin{tikzpicture}[flow diagram]
  \flowPlaceSketch
  \foreach \de/\df/\col/\row in \flowCasePositions {
    \begin{scope}[case position=28mm]
      \flowCasePanel{28mm}{
        \flowNodes{\de}{\df}{0}
        \draw[pair,green!55!black] (e2) -- node[above] {$w_e w_f$} (f2);
        \draw[pair,green!55!black] (e1) -- node[below] {$w_e w_f$} (f1);
        \ifnum\xetwo=\xftwo\relax\else
          \path (e2.east) -- node[midway,charged] {} (f2.west);
        \fi
        \ifnum\xeone=\xfone\relax\else
          \path (e1.east) -- node[midway,charged] {} (f1.west);
        \fi
        \pgfmathtruncatemacro{\paircost}{abs(\de-\df)}
        \flowCaseLabels{\de}{\df}{\paircost}
      }
    \end{scope}
  }
\end{tikzpicture}%
}
\endgroup\par
    \subcaption{Parallel pair.}\label{fig:flow-parallel}
  \end{subfigure}\par
  \smallskip
  \begin{subfigure}{\linewidth}
    \centering
    \begingroup
\input{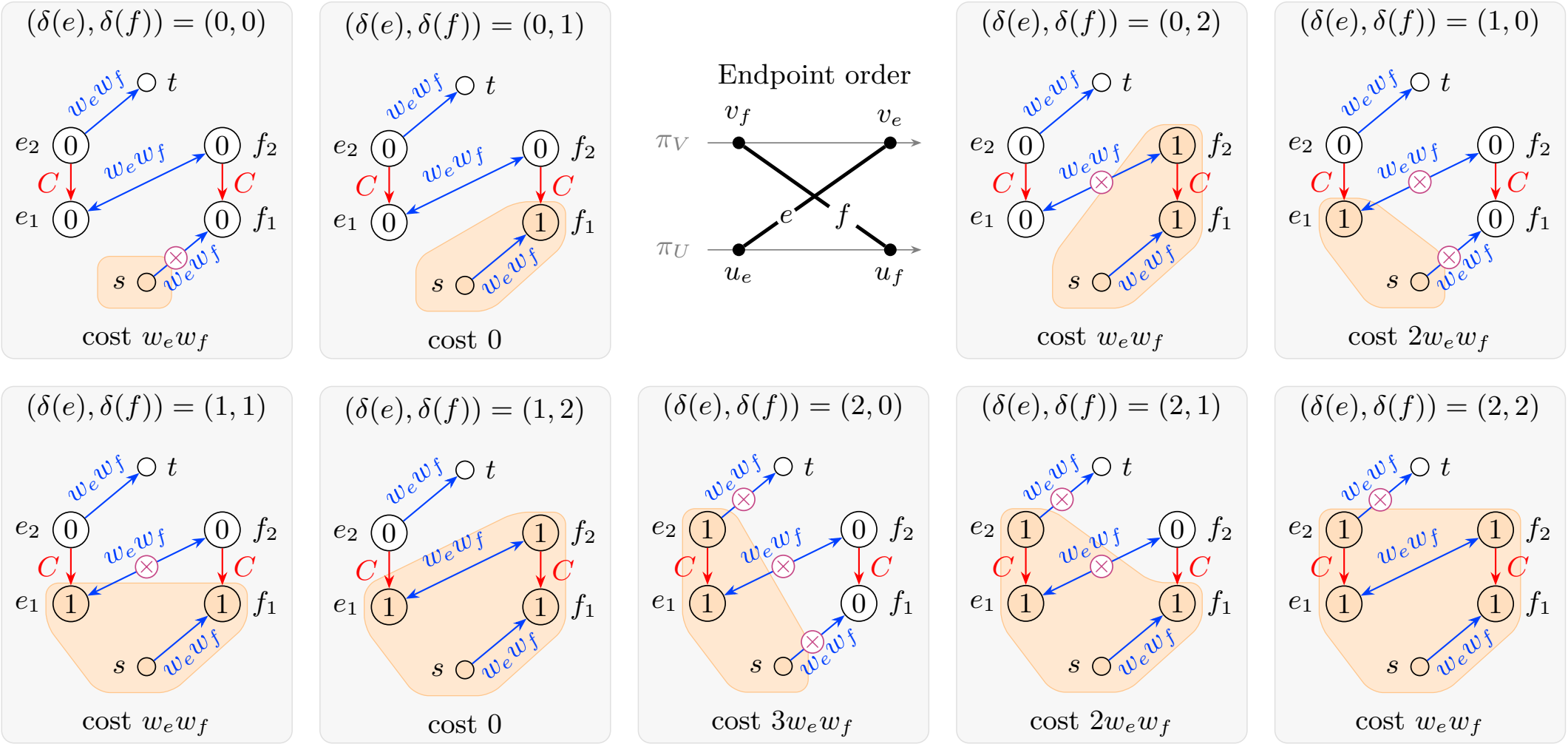}
\flowMeasureSketch{1}
\resizebox{\linewidth}{!}{%
\begin{tikzpicture}[flow diagram]
  \flowPlaceSketch
  \foreach \de/\df/\col/\row in \flowCasePositions {
    \begin{scope}[case position=40mm]
      \flowCasePanel{40mm}{
        \flowNodes{\de}{\df}{1}
        \node[terminal,label=right:$t$] (t) at (.85,1.85) {};
        \node[terminal,fill=orange!25,label=left:$s$] (s) at (.85,-.85) {};
        \coordinate (case-top) at (t.north);
        \coordinate (case-bottom) at (s.south);
        \draw[pair,blue!75!cyan] (e1) -- node[above,sloped] {$w_e w_f$} (f2);
        \draw[soft] (s) -- node[below,sloped] {$w_e w_f$} (f1);
        \draw[soft] (e2) -- node[above,sloped] {$w_e w_f$} (t);
        \pgfmathanglebetweenpoints{\pgfpointanchor{s}{center}}{\pgfpointanchor{f1}{center}}
        \let\terminalangle\pgfmathresult
        \pgfmathsetmacro{\terminalbackangle}{\terminalangle+180}
        \ifnum\xeone=\xftwo\relax\else
          \path (e1) -- node[midway,charged] {} (f2);
        \fi
        \ifnum\xfone=0\relax
          \path (s.\terminalangle) -- node[midway,charged] {}
            ([shift={(\terminalbackangle:1.5mm)}]f1.\terminalbackangle);
        \fi
        \ifnum\xetwo=1\relax
          \path (e2.\terminalangle) -- node[midway,charged] {}
            ([shift={(\terminalbackangle:1.5mm)}]t.\terminalbackangle);
        \fi
        \pgfmathtruncatemacro{\paircost}{abs(\de-\df+1)}
        \flowCaseLabels{\de}{\df}{\paircost}
      }
    \end{scope}
  }
\end{tikzpicture}%
}
\endgroup\par
    \subcaption{\nolinenumbers{}Alternating pair.}\label{fig:flow-alternating}
  \end{subfigure}\par
  \smallskip
  \begin{subfigure}{\linewidth}
    \centering
    \begingroup
\input{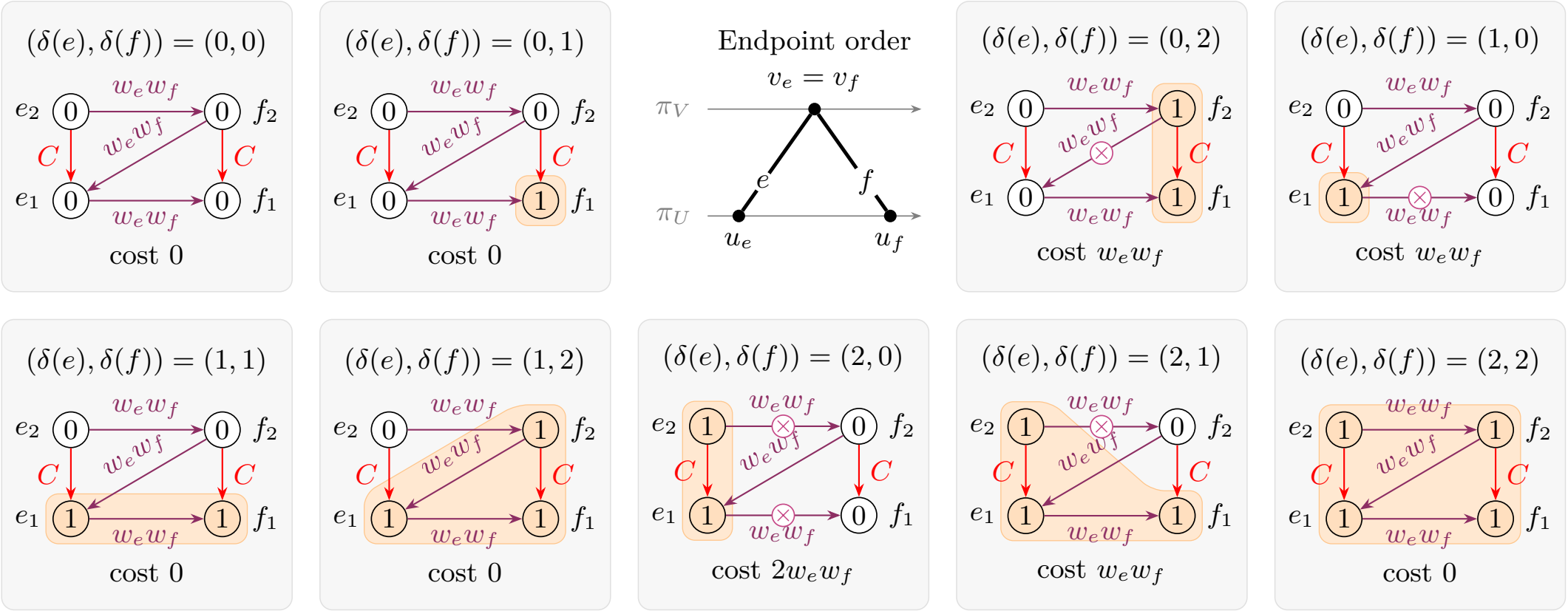}
\flowMeasureSketch{2}
\resizebox{\linewidth}{!}{%
\begin{tikzpicture}[flow diagram,y=1cm]
  \flowPlaceSketch
  \foreach \de/\df/\col/\row in \flowCasePositions {
    \begin{scope}[case position=\flowPanelWidth]
      \flowCasePanel[y=1cm]{\flowPanelWidth}{
        \flowNodes{\de}{\df}{0}
        \draw[neighboring link] (e2) -- node[above] {$w_e w_f$} (f2);
        \draw[neighboring link] (e1) -- node[below] {$w_e w_f$} (f1);
        \draw[neighboring link] (f2) -- node[above,sloped] {$w_e w_f$} (e1);
        \ifnum\xetwo>\xftwo\relax
          \path (e2.east) -- node[midway,charged] {} (f2.west);
        \fi
        \ifnum\xeone>\xfone\relax
          \path (e1.east) -- node[midway,charged] {} (f1.west);
        \fi
        \ifnum\xftwo>\xeone\relax
          \path (f2) -- node[midway,charged] {} (e1);
        \fi
        \pgfmathtruncatemacro{\paircost}{max(0,\de-\df)+max(0,\df-\de-1)}
        \flowCaseLabels[3mm]{\de}{\df}{\paircost}
      }
    \end{scope}
  }
\end{tikzpicture}%
}
\endgroup\par
    \subcaption{\nolinenumbers{}Neighboring pair.}\label{fig:flow-neighboring}
  \end{subfigure}\par
  \caption{Cut cost $w_e w_f\,\crc_\delta(e,f)$ for each shift assignment
    (\cref{eq:cut-cost,eq:adjacent-cut-cost}).
    Panel~(\subref{fig:flow-neighboring}) shows $v_e=v_f$ and
    $u_e<_{\pi_U}u_f$. The case $u_e=u_f$ and $v_e<_{\pi_V}v_f$ is symmetric.
    Orange shading marks the source side and crossed circles mark links leaving it.
    Red links have capacity~$C$ and are added once per edge.
    Links of capacity~$w_e w_f$ are green for parallel pairs, blue for
    alternating pairs, and purple for neighboring pairs.
    }
  \label{fig:flow-pairs}
\end{figure}

For each edge $e$, add the link $e_2 \link e_1$ of capacity
$C=1+\sum_{\{e,f\}\subseteq E}w_e w_f$, shown in red in
\cref{fig:flow-pairs}.
This ensures that, for any cut of cost less than~$C$,
we have $x_{e,2}\le x_{e,1}$ for every edge $e$.
Next, for every pair $e,f$ of independent edges, add the following
links to encode $w_ew_f\,\crc_\delta(e,f)$ as given by \cref{eq:cut-cost} using the
contributions listed above.
\begin{itemize}
\item If $(e,f)\in\mathcal P$, add the four links
  $e_1 \dlink f_1$, $e_2 \dlink f_2$,
  each of capacity $w_e w_f$ (see \cref{fig:flow-parallel}).
\item If $(e,f)\in\mathcal A$, add the links $s \link f_1, e_1 \dlink f_2, e_2 \link t$,
  each of capacity $w_e w_f$ (see \cref{fig:flow-alternating}).
\end{itemize}
For adjacent edges $e=u_ev_e$ and $f=u_fv_f$ with $v_e=v_f$ and $u_e<_{\pi_U}u_f$, we have\\

\begin{figure}[H]
  \centering
  \begingroup
\usetikzlibrary{decorations.markings}
\input{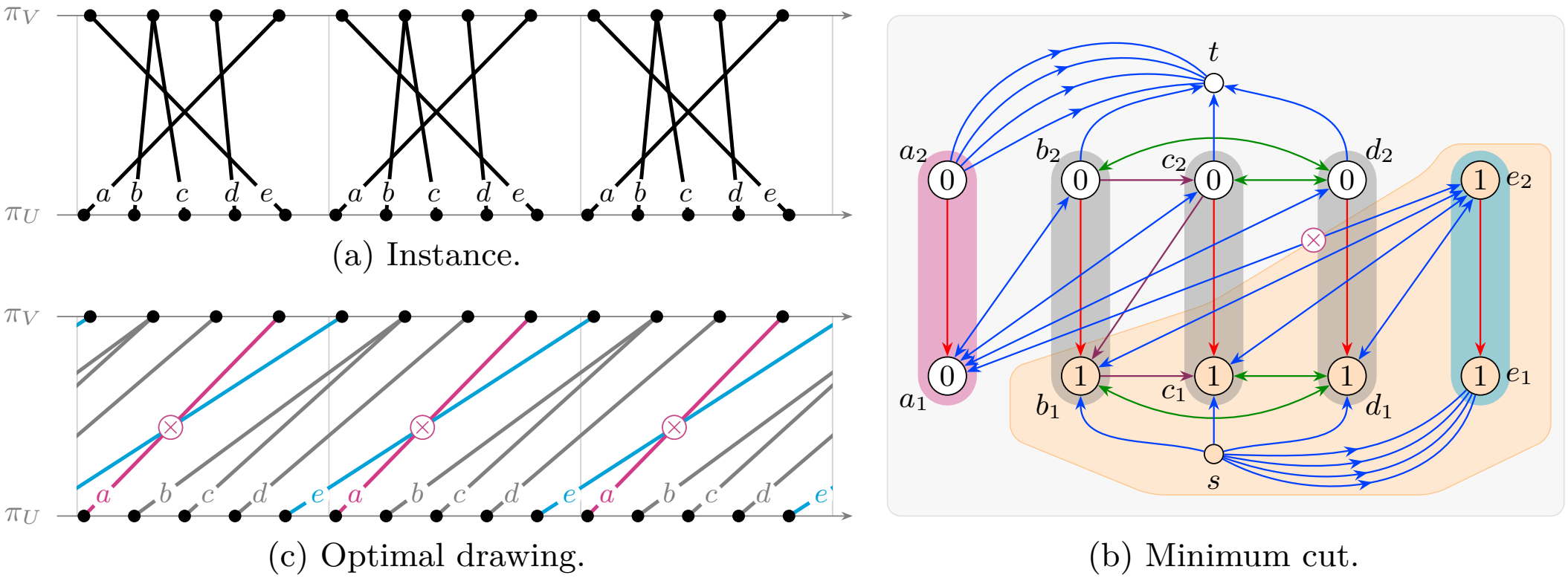}
\colorlet{shift0}{magenta!88!black}
\colorlet{shift1}{gray}
\colorlet{shift2}{cyan!88!black}
\def\stripHeight{2.1cm}
\newcommand{\exampleStrip}[1]{%
  \begin{tikzpicture}[flow diagram,flow graph]
  \def\seam{.073}
  \def\axisOverhang{.08}
  \begin{scope}[x=2.65cm,y=\stripHeight,shift={(-\seam,0)}]
    \foreach \k in {0,...,3}
      \draw[black!18] (\k+\seam,0) -- (\k+\seam,1);
    \foreach \y/\order in {0/U,1/V}{
      \draw[gray,-{Stealth[length=1.2mm]}] (\seam-\axisOverhang,\y) coordinate (axis-start)
        -- (3+\seam+\axisOverhang,\y);
      \node[gray,anchor=east,inner sep=0pt,outer sep=0pt]
        at ([xshift=-1.5mm]axis-start) {$\pi_{\order}$};
    }
    \begin{scope}
      \clip (\seam,0) rectangle (3+\seam,1);
      \foreach \edge/\u/\v/\shift/\inkRise/\inkOffset in {
        a/.1/.875/0/1.72/.08,b/.3/.375/1/2.67/.03,c/.5/.375/1/1.89/.12,
        d/.7/.625/1/2.46/-.36,e/.9/.125/2/1.88/.28}{
        \def\ink{black}
        \ifnum#1=1 \edef\ink{shift\shift}\fi
        \foreach \k in {-2,...,2}
          \draw[graph edge,\ink] (\k+\u,0) -- ({\k+\v+#1*\shift},1);
        \pgfmathsetmacro{\inkPosition}{.07+(\inkRise*1pt)/(\stripHeight)}
        \foreach \k in {0,1,2}{
          \path (\k+\u,0) -- coordinate[pos=\inkPosition] (edge-label)
            ({\k+\v+#1*\shift},1);
          \fill[white] (edge-label) circle[radius=3.9pt];
          \node[font=\footnotesize,anchor=base,inner sep=0pt,text=\ink]
            at ([xshift=\inkOffset pt,yshift=-\inkRise pt]edge-label) {$\edge$};
        }
      }
      \ifnum#1=1
        \foreach \k in {0,1,2}
          \node[charged] at ({\k+4/9},4/9) {};
      \fi
    \end{scope}
    \coordinate (strip-top) at (\seam,1);
    \coordinate (strip-bottom) at (\seam,0);
    \foreach \k in {0,1,2}{
      \foreach \u in {.1,.3,.5,.7,.9}
        \node[graph endpoint] at (\k+\u,0) {};
      \foreach \v in {.125,.375,.625,.875}
        \node[graph endpoint] at (\k+\v,1) {};
    }
  \end{scope}
  \coordinate (strip-west) at (current bounding box.west);
  \coordinate (strip-east) at (current bounding box.east);
  \pgfresetboundingbox
  \path[use as bounding box] (strip-west |- strip-bottom) rectangle (strip-east |- strip-top);
  \end{tikzpicture}%
}
\newsavebox{\exampleInstanceBox}
\newsavebox{\exampleCutBox}
\begin{lrbox}{\exampleInstanceBox}
\begin{subfigure}[b]{.54\linewidth}
  \centering
  \resizebox{\linewidth}{!}{\exampleStrip{0}}\par
  \subcaption{\nolinenumbers{}Instance.}\label{fig:flow-instance}
\end{subfigure}
\end{lrbox}
\begin{lrbox}{\exampleCutBox}
\begin{subfigure}[b]{.43\linewidth}
  \centering
  \resizebox{\linewidth}{!}{%
  \begin{tikzpicture}[flow diagram,y=1cm]
    \node[terminal,label={[name=t-label]above:$t$}] (t) at (2.8,3.08) {};
    \node[terminal,fill=orange!25,label={[name=s-label]below:$s$}] (s) at (2.8,-.82) {};
    \coordinate (cut-start) at (2.75,.76);
    \coordinate (cut-end) at (5.05,2.16);
    \begin{scope}[on background layer]
      \node[case panel,fit={(t-label) (s-label) (-.63,0) (6.48,0)},
        inner xsep=0pt,inner ysep=1.6mm,outer sep=0pt] (network-panel) {};
      \path[sourcearea] (.66,-.65) -- (.66,.08) -- (cut-start)
        -- (cut-end) -- (5.25,2.44) -- (6.34,2.44) -- (6.34,-.65)
        -- (5.10,-1.25) -- (2.13,-1.25) -- cycle;
      \foreach \x/\ink in {0/shift0,1.4/shift1,2.8/shift1,4.2/shift1,5.6/shift2}
        \draw[\ink,opacity=.4,line width=6.2mm,line cap=round] (\x,0) -- (\x,2.06);
    \end{scope}
    \foreach \edge/\x/\lowerbit/\upperbit in {a/0/0/0,b/1.4/1/0,c/2.8/1/0,d/4.2/1/0,e/5.6/1/1}{
      \foreach \i/\y/\bitvalue in {1/0/\lowerbit,2/2.06/\upperbit}{
        \ifnum\bitvalue=1 \def\bitfill{orange!25}\else\def\bitfill{white}\fi
        \node[bit,fill=\bitfill] (\edge\i) at (\x,\y) {$\bitvalue$};
      }
      \draw[hard] (\edge2) -- (\edge1);
    }
    \foreach \i/\bend in {1/28,2/-28}{
      \draw[pair,green!55!black] (b\i) to[bend right=\bend] (d\i);
      \draw[pair,green!55!black] (c\i) -- (d\i);
      \draw[neighboring link] (b\i) -- (c\i);
    }
    \draw[neighboring link] (c2) -- (b1);
    \foreach \start/\finish in {a1.69/b2,a1.50/c2,a1.31/d2,a1.12/e2.192,
        b1/e2.211,c1/e2.230,d1/e2.249}
      \draw[pair,blue!75!cyan] (\start) -- (\finish);
    \tikzset{parallel unit link/.style={soft,-,postaction={decorate},
      decoration={markings,mark=at position .52 with {\arrow{Stealth[length=1.5mm]}}}}}
    \foreach \aAngle/\tAngle/\sAngle/\eAngle in {
        29/182/-2/225,46/167/-11/235,63/152/-20/245,80/137/-29/255}{
      \draw[parallel unit link] (a2.\aAngle) to[out=\aAngle,in=\tAngle] (t.\tAngle);
      \draw[parallel unit link] (s.\sAngle) to[out=\sAngle,in=\eAngle] (e1.\eAngle);
    }
    \foreach \edge/\angle in {b/195,c/270,d/345}{
      \draw[soft] (\edge2) to[out=90,in=\angle] (t);
      \draw[soft] (s) to[out={360-\angle},in=270] (\edge1);
    }
    \foreach \edge in {a,b}{
      \node[above left,inner sep=1pt] at (\edge2.north west) {$\edge_2$};
      \node[below left,inner sep=1pt] at (\edge1.south west) {$\edge_1$};
    }
    \node[above right,inner sep=1pt] at (d2.north east) {$d_2$};
    \node[below right,inner sep=1pt] at (d1.south east) {$d_1$};
    \foreach \i/\dy in {1/-.18,2/.18}{
      \node[anchor=east,inner sep=0pt] at ([xshift=-2.6mm,yshift=\dy cm]c\i.center) {$c_\i$};
    }
    \node[right,inner sep=1.5pt] at (e2.east) {$e_2$};
    \node[right,inner sep=1.5pt] at (e1.east) {$e_1$};
    \node[charged] at (intersection of a1.12--e2.192 and cut-start--cut-end) {};
    \pgfresetboundingbox
    \path[use as bounding box] (network-panel.south west) rectangle (network-panel.north east);
  \end{tikzpicture}%
  }\par
  \subcaption{\nolinenumbers{}Minimum cut.}\label{fig:flow-mincut}
\end{subfigure}
\end{lrbox}
\begin{minipage}[b][\ht\exampleCutBox][s]{.54\linewidth}
  \usebox{\exampleInstanceBox}\par
  \vfill
  \begin{subfigure}[b]{\linewidth}
    \centering
    \resizebox{\linewidth}{!}{\exampleStrip{1}}\par
    \subcaption{Optimal drawing.}\label{fig:flow-optimal}
  \end{subfigure}
\end{minipage}\hfill
\usebox{\exampleCutBox}
\endgroup
  \caption{Crossing minimization by minimum cut:
    (\subref{fig:flow-instance}) The five unit-weight edges have endpoint
    orders $\pi_U$ and $\pi_V$.
    (\subref{fig:flow-mincut}) Orange shading marks the source side
    of a minimum $s$--$t$ cut. Node~$f_i$ displays the binary
    value~$x_{f,i}$. Link colors follow \cref{fig:flow-pairs}, with
    capacity $C=11$ for red links and $1$ for all others.
    Only $e_2 \link a_1$ leaves the source side, so the cut cost is~$1$.
    The column colors in~(\subref{fig:flow-mincut}) and the edge colors
    in~(\subref{fig:flow-optimal}) show the corresponding shifts
    $\delta(a)=0$ (magenta), $\delta(b)=\delta(c)=\delta(d)=1$ (gray),
    and $\delta(e)=2$ (cyan).
    The crossed circles mark the cut link (\subref{fig:flow-mincut})
    and the corresponding crossing~(\subref{fig:flow-optimal}).}
  \label{fig:flow-example}
\end{figure}

\vspace*{-6ex}

\begin{equation}
\label{eq:adjacent-cut-cost}
\begin{aligned}
\crc_\delta(e,f)
&=\max\{0,\delta(e)-\delta(f)\}
  +\max\{0,\delta(f)-\delta(e)-1\}\\
&=x_{e,1}(1-x_{f,1})+x_{e,2}(1-x_{f,2})
  +x_{f,2}(1-x_{e,1}).
\end{aligned}
\end{equation}
Add the links $e_1 \link f_1$, $e_2 \link f_2$,
and $f_2 \link e_1$, each of capacity $w_e w_f$.
For $i \in \{1,2\}$,
the link $e_i \link f_i$ leaves the source side exactly when
$\delta(f)<i\le\delta(e)$. The link $f_2 \link e_1$ leaves it exactly
when $(\delta(e),\delta(f))=(0,2)$, the only assignment for which
$\delta(f)-\delta(e)-1$ is positive.
\Cref{fig:flow-neighboring} shows all nine shift assignments and their cut costs.
For the remaining case $u_e=u_f$ and $v_e<_{\pi_V}v_f$, add the links
$f_1 \link e_1$, $f_2 \link e_2$, and $e_2 \link f_1$, each of capacity $w_e w_f$.
Observe that the flow network has $2m+2$ nodes and $O(m^2)$ links, and all capacities are integers bounded by $C=O(m^2\hat{w}^2)$.
See \cref{fig:flow-example} for a complete example of the reduction.

\vspace*{5ex}

\begin{proposition}
\label{prop:mincut}
\ACN\ reduces to finding a minimum $s$--$t$ cut in a network with
$2m+2$ nodes and $O(m^2)$ links. The minimum cut cost equals the
minimum weighted crossing number, and a minimum cut yields an optimal
shift assignment. The reduction takes $O(m^2)$ arithmetic operations
and gives integer capacities in $O(m^2\hat{w}^2)$.
\end{proposition}
\begin{proof}
Construct the network as described above. By \cref{lem:three-shifts}, there exists an optimal drawing with shifts in $\{0,1,2\}$.
The cut with only $s$ on the source side has cost at most $\sum_{(e,f)\in\mathcal A}w_e w_f<C$,
so a minimum cut crosses no capacity-$C$ link. It therefore encodes
shifts in $\{0,1,2\}$. By \cref{eq:cut-cost,eq:adjacent-cut-cost}, its cost is exactly the
weighted crossing number of the encoded drawing.
Conversely, the optimal drawing from \cref{lem:three-shifts}
defines a cut whose cost equals its weighted crossing number. 
\end{proof}

\renewcommand{\crstar}{\hyperref[thm:cr]{$\star$}}
\thmcr*\label{thm:cr*}
\begin{proof}
Apply \cref{prop:mincut}.
The network has $M=O(m^2)$ links and can be constructed
in $O(m^2)$ arithmetic operations by inspecting each pair of edges. Its
capacities are $O(m^2\hat{w}^2)$.
The deterministic minimum-cost flow algorithm of van den Brand
et al.~\cite{BrandCPKLGSS-FOCS23} computes a minimum $s$--$t$ cut in
this network in $M^{1+o(1)}\log(2+m\hat{w}) = O(m^{2+o(1)}\log \hat{w})$ time.
\end{proof}

\section{Pair Crossing Number in the Annulus}
\label{sec:main-result}
\label{sec:matching-equality}

We prove that the crossing number and the pair crossing number coincide in 
the annulus. We first prove the result for unweighted annulus matchings and then
extend it to all cyclically ordered weighted bipartite graphs.

Let $G$ be an unweighted annulus matching.
Without loss of generality, we assume $m\ge2$.
Fix linearizations $\pi_U$ and $\pi_V$ of $\sigma_U$ and $\sigma_V$ as in \cref{sec:preliminaries}. By \cref{straighten}, it suffices to consider
the Archimedean drawings~$\Gamma_\delta$ of shift assignments~$\delta$.
Since $G$ is an annulus matching, any two distinct edges are
independent, so \cref{eq:bino_cr} applies to every pair.

For a shift assignment $\delta$, we define $\kappa(\delta)=\max_{\{e,f\}\subseteq E}\crc_\delta(e,f)$ as the maximum number of crossings of any pair of edges in~$\Gamma_\delta$.  Moreover, for an edge~$e$, we define $\mathcal M_\delta(e)=\{f\in E\setminus\{e\}: \crc_\delta(e,f)=\kappa(\delta)\}$ as the set of edges with which it attains this maximum.  

There is nothing to prove when $\kappa(\delta)\leq1$, so in the following we assume $\kappa(\delta)\geq2$.  We then call an edge $e$ \emph{active} if $\mathcal M_\delta(e)\ne\emptyset$.
The following triangle inequality is a crucial property regarding shifts and crossings.

\begin{lemma}[Crossing triangle inequality]
  \label{lem:crossing-triangle-inequality}
  Let $e,f,g$ be distinct edges.
  \begin{enumerate}[(i)]
  \item $|\scrc_\delta(e,f)+\scrc_\delta(f,g)-\scrc_\delta(e,g)|\le1$. In particular,
    $\crc_\delta(e,g)\le\crc_\delta(e,f)+\crc_\delta(f,g)+1$.
  \item If $\delta(e)<\delta(f)<\delta(g)$, then
    $\crc_\delta(e,g)\ge\crc_\delta(e,f)+\crc_\delta(f,g)-1$.
  \end{enumerate}
\end{lemma}

\begin{proof}
For three distinct elements $a,b,c$ of a linear order, we have
$0\le\bino{b<a}+\bino{c<b}-\bino{c<a}\le1$: the lower bound holds since
$c<a$ implies $c<b$ or $b<a$, and the upper bound holds since $b<a$ and
$c<b$ imply $c<a$. The shifts cancel in
$\scrc_\delta(e,f)+\scrc_\delta(f,g)-\scrc_\delta(e,g)$, which therefore equals
\[
  \bigl(\bino{u_f<_{\pi_U}u_e}+\bino{u_g<_{\pi_U}u_f}-\bino{u_g<_{\pi_U}u_e}\bigr)
  -\bigl(\bino{v_f<_{\pi_V}v_e}+\bino{v_g<_{\pi_V}v_f}-\bino{v_g<_{\pi_V}v_e}\bigr),
\]
the difference of two numbers in $\{0,1\}$. This proves~(i).
For~(ii), the shift order gives $\scrc_\delta(e,f)\ge0$ and $\scrc_\delta(f,g)\ge0$,
so~(i) yields
\[
  \crc_\delta(e,f)+\crc_\delta(f,g)=\scrc_\delta(e,f)+\scrc_\delta(f,g)
  \le \scrc_\delta(e,g)+1\le\crc_\delta(e,g)+1\text{.}\qedhere
\]
\end{proof}

\begin{corollary}
  \label{lem:unique_side}
  Let $e$ be active. Then either $\delta(f)>\delta(e)$ for every $f\in\mathcal M_\delta(e)$, 
  or $\delta(f)<\delta(e)$ for every $f\in\mathcal M_\delta(e)$.
\end{corollary}

\begin{proof}
  Let $f \in \mathcal M_\delta(e)$.  Observe that~$\delta(e) = \delta(f)$ implies $\crc_\delta(e,f) \le 1$, contradicting the assumption that~$\crc_\delta(e,f) = \kappa(\delta) \ge 2$.  If $f,g \in \mathcal M_\delta(e)$ satisfy $\delta(f)<\delta(e)<\delta(g)$, then
  \cref{lem:crossing-triangle-inequality}\,(ii) gives
  $\crc_\delta(f,g)\ge2\kappa(\delta)-1>\kappa(\delta)$, a contradiction.
\end{proof}

\begin{definition}
  \label{def:transformation}
  Let $e$ be active, and let $\kappa = \kappa(\delta)$. Define the shift
  assignment $\delta'$ by\\

  \vspace*{-6ex}
  
  \[
    \delta'(f) =
    \begin{cases}
      \delta(f) - (\kappa - 1), & \text{if } f \in \mathcal M_\delta(e) \text{ and } \delta(f) > \delta(e),\\
      \delta(f) + (\kappa - 1), & \text{if } f \in \mathcal M_\delta(e) \text{ and } \delta(f) < \delta(e),\\
      \delta(f), & \text{otherwise.}
    \end{cases}
  \]
  We say that $\delta'$ is obtained by \emph{moving $\delta$ towards $e$}.
\end{definition}
Each pair $\{e,f\}$ with $f\in\mathcal M_\delta(e)$ crosses exactly once after the move.

\emph{Mirroring} reverses both linear orders $\pi_U$ and~$\pi_V$ and
negates every shift. By \cref{eq:bino_cr}, this negates every signed
crossing number. Hence it preserves $\crc_\delta(e,f)$ for every pair
of edges, and therefore $\kappa(\delta)$, the sets $\mathcal M_\delta(e)$,
and the active edges. Moreover, mirroring commutes with moves: moving
towards~$e$ and then mirroring gives the same shift assignment as
mirroring and then moving towards~$e$.
Next we show a crucial property of moving $\delta$ towards $e$.
\begin{lemma}
  \label{lem:kappa-reducing}
  Let $e$ be active and let $\delta'$ be obtained by moving $\delta$
  towards $e$. Then
  \begin{enumerate}[(i)]
    \item $\kappa(\delta')\le\kappa(\delta)$, and
    \item $\big\{\{f,g\}:\crc_{\delta'}(f,g)=\kappa(\delta)\big\} \subsetneq \big\{\{f,g\}:\crc_\delta(f,g)=\kappa(\delta)\big\}$.
  \end{enumerate}
\end{lemma}
\begin{proof}
  Let $\kappa=\kappa(\delta)$. By \cref{lem:unique_side} and mirroring, we may assume that $\delta(f)>\delta(e)$ for every $f\in\mathcal M_\delta(e)$, so the move decreases the shifts of these edges.  Let~$f,g$ be two edges.  If~$f,g \in \mathcal M_\delta(e)$ or $f,g \notin \mathcal M_\delta(e)$, then $\crc_{\delta}(f,g) = \crc_{\delta'}(f,g)$.  
  Pairs $\{e,f\}$ with $f\in\mathcal M_\delta(e)$ cross once after the move.
  It remains to consider $f\in\mathcal M_\delta(e)$ and $g\notin\mathcal M_\delta(e)\cup\{e\}$.
  \begin{description}
  \item[Case 1: $\delta(g)<\delta(f)$.] Then $\scrc_\delta(g,f)=\crc_\delta(g,f)\in [0,\kappa]$,
  and since the move decreases $\delta(f)$ by $\kappa-1$, we get
  $\crc_{\delta'}(g,f)=|\scrc_\delta(g,f)-(\kappa-1)|\le\kappa-1$, as $\kappa\ge2$.
  \item[Case 2: $\delta(g)>\delta(f)$.] Then the shifts satisfy $\delta(e)<\delta(f)<\delta(g)$ and by 
  \cref{lem:crossing-triangle-inequality}\,(ii) we observe
  $\crc_\delta(f,g) \le \crc_\delta(e,g)-\crc_\delta(e,f)+1 \le (\kappa-1)-\kappa+1=0$.
  Thus $f$ and $g$ do not cross. This gives $\crc_{\delta'}(f,g)=\kappa-1$.
  \item[Case 3: $\delta(g)=\delta(f)$.] Then $\scrc_\delta(f,g)\in\{-1,0,1\}$, and 
  $\crc_{\delta'}(f,g)=\scrc_\delta(f,g)+\kappa-1$. This exceeds $\kappa-1$ only if $\scrc_\delta(f,g)=1$.
  In that case, since $\scrc_\delta(e,f)=\kappa$, \cref{lem:crossing-triangle-inequality}\,(i) gives
  $\scrc_\delta(e,g)\ge\scrc_\delta(e,f)+\scrc_\delta(f,g)-1=\kappa$, so $g\in\mathcal M_\delta(e)$, a contradiction.
  \end{description}
  Thus every pair with exactly one moved edge crosses fewer than $\kappa$ times after the move. 
  This proves (i) and the inclusion in (ii). The inclusion is strict because $\mathcal M_{\delta}(e) \ne \emptyset$ and 
  $\{f \in E \setminus \{e\}: \crc_{\delta'}(e,f)=\kappa\} = \emptyset$.
\end{proof}

To eliminate multiple crossings without increasing $\pcrc$, we need an active edge with nonpositive change in the pair crossing number. 
A nonpositive sum over active edges suffices. For fixed
$\delta$, write
\begin{equation}
  \label{eq:Sigma*}
  \Delta(e)=\pcrc(\delta')-\pcrc(\delta),
\end{equation}
where $e$ is active and $\delta'$ is obtained by moving $\delta$ towards $e$.
\begin{lemma}
  \label{lem:average}
  If $\kappa(\delta)\ge2$, then $\sum_{e\in E\colon\mathcal M_\delta(e)\ne\emptyset}\Delta(e)\le0$.
  In particular, some active edge $e$ satisfies $\Delta(e)\le0$.
\end{lemma}
\begin{proof}
  Let $e$ be an active edge and let $\delta'$ be obtained by moving $\delta$ towards $e$.
  For distinct edges $f,x \in E \setminus\{e\}$, we define
  \begin{equation}
    \rho(e,f,x)=\pcrc_{\delta'}(f,x)-\pcrc_\delta(f,x).
  \end{equation}
  Since $\pcrc_\delta$ takes values in $\{0,1\}$, we have $\rho(e,f,x)\le0$
  whenever $f$ and~$x$ cross in~$\Gamma_\delta$.
  A nonzero contribution to $\Delta(e)$ comes from a pair with exactly one moved
  edge, say $f$, and an unmoved edge, say $x$. The pair $\{e,f\}$ itself contributes zero because it 
  crossed $\kappa(\delta)$ times before and still crosses once. Thus every nonzero term has a unique index $(e,f,x)$ with
  $f\in\mathcal M_\delta(e)$ and $x\notin\{e,f\}$. Grouping by the unordered pair $\{e,f\}$ gives
  \begin{equation}
        \sum_{e\in E\colon\mathcal M_\delta(e)\ne\emptyset}\Delta(e) =\sum_{\substack{\{e,f\}\subseteq E\\
        \crc_\delta(e,f)=\kappa(\delta)}}\ \sum_{x\notin\{e,f\}}
      \bigl(\rho(e,f,x)+\rho(f,e,x)\bigr).
  \end{equation}
  We claim that $\rho(e,f,x)+\rho(f,e,x)\le0$ for every such pair $\{e,f\}$ and every
  $x\notin\{e,f\}$, which implies the lemma.
  Fix one such pair $\{e,f\}$ and assume $\delta(e)<\delta(f)$. Then $\scrc_\delta(e,f)=\kappa(\delta)$.
  Let $\delta''$ be obtained by moving $\delta$ towards $f$.
  Thus $\delta'$ decreases $\delta(f)$ by $\kappa(\delta)-1$, and $\delta''$ increases $\delta(e)$ by $\kappa(\delta)-1$.
  Fix $x\notin\{e,f\}$. By \cref{lem:crossing-triangle-inequality}\,(i),
  $\kappa(\delta)\le\crc_\delta(e,x)+\crc_\delta(x,f)+1$, so $x$ crosses $e$ or~$f$.
  Mirroring preserves every value of~$\rho$ and reverses the order of
  the shifts. Hence mirroring and
  swapping the names of $e$ and $f$ preserves both the claim and the assumption
  $\delta(e)<\delta(f)$. By this symmetry, we may assume that $x$ crosses $e$,
  that is, $\pcrc_\delta(e,x)=1$. We distinguish three cases; the figures use $\kappa(\delta)=3$ and show $\delta'$ dashed.
  \begin{description}
    \item[Case 1: $\pcrc_\delta(f,x)=1$.] Since $\pcrc_\delta(e,x)=\pcrc_\delta(f,x)=1$, we get
    $\rho(e,f,x),\rho(f,e,x)\le0$.
    \item[Case 2: $\pcrc_\delta(f,x)=0$ and $x\in\mathcal M_\delta(e)$.] Since $f,x\in\mathcal M_\delta(e)$, both shifts change by the same amount
  (\cref{lem:unique_side}), so $\pcrc_{\delta'}(f,x)=\pcrc_\delta(f,x)=0$
  and therefore $\rho(e,f,x)=0$. Since $\pcrc_\delta(e,x) =1$, we also
  have $\rho(f,e,x)\leq0$; see \cref{case2a}.
  \begin{figure}[!ht]
    \centering
    \includegraphics[page=1]{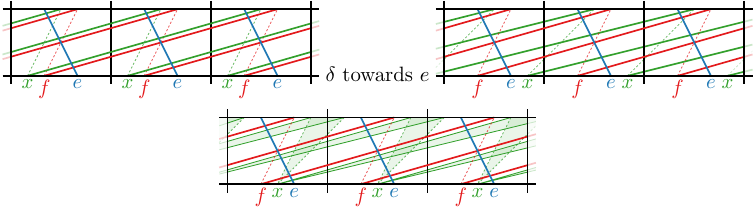}
    \caption{Case 2: All possibilities for $\pcrc_\delta(e,x) =1$ and $\pcrc_\delta(f,x) =0$ and $x \in \mathcal{M}_\delta(e)$.} 
    \label{case2a}
  \end{figure}
  \item[Case 3: $\pcrc_\delta(f,x)=0$ and $x\notin\mathcal M_\delta(e)$.] Since $x \notin \mathcal{M}_\delta(e)$,
  we have $\crc_\delta(e,x)\le\kappa(\delta)-1$, and $\crc_\delta(f,x)=0$ gives $\scrc_\delta(x,f)=0$.
  By \cref{lem:crossing-triangle-inequality}\,(i),
  $\scrc_\delta(e,x)\ge\scrc_\delta(e,f)-\scrc_\delta(x,f)-1=\kappa(\delta)-1$, so $\scrc_\delta(e,x)=\kappa(\delta)-1$.
  Neither move changes $\delta(x)$, since $x\notin\mathcal M_\delta(e)\cup\mathcal M_\delta(f)$.
  Hence $\scrc_{\delta'}(x,f)=-(\kappa(\delta)-1)$ and $\scrc_{\delta''}(e,x)=0$, that is,
  $\rho(e,f,x)=1$ and $\rho(f,e,x)=-1$; see \cref{case2b}.
  \begin{figure}[!ht]
    \centering
    \includegraphics[page=2]{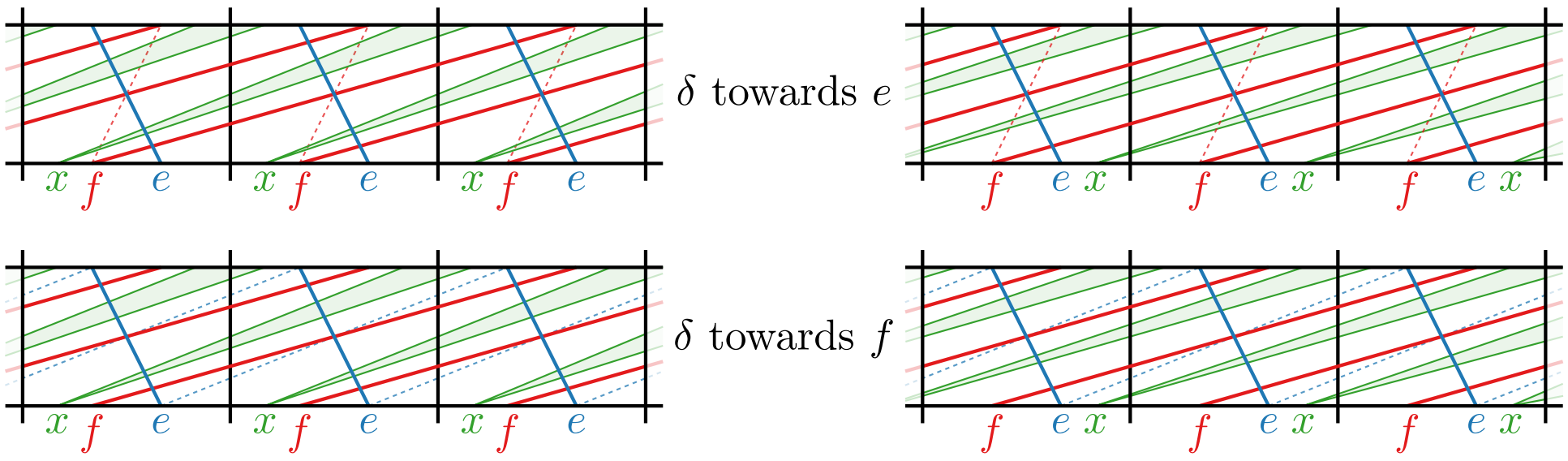}
    \caption{Case 3: All possibilities for $\pcrc_\delta(e,x) =1$ and $\pcrc_\delta(f,x) =0$ and $x \notin \mathcal{M}_\delta(e)$.} 
    \label{case2b}
  \end{figure}
  \end{description}
  In every case $\rho(e,f,x) +\rho(f,e,x) \leq 0$, which concludes the proof.
\end{proof}

\begin{lemma}
  \label{lem:matching-redrawing}
  Let $\Gamma$ be a drawing of an unweighted annulus matching~$G$. Then $G$ admits a simple drawing~$\Gamma'$
  with $\crc(\Gamma')\leq\pcrc(\Gamma)$.
\end{lemma}
\begin{proof}
  Let $\delta=\delta_\Gamma$. By \cref{straighten},
  $\pcrc(\delta)\le\pcrc(\Gamma)$. As long as
  $\kappa(\delta)\ge2$, \cref{lem:average} supplies a move that does not
  increase $\pcrc$. By \cref{lem:kappa-reducing}, either the maximum
  crossing multiplicity decreases or fewer pairs attain it. Thus, the procedure
  terminates with $\kappa(\delta)\le1$. The resulting drawing $\Gamma'=\Gamma_\delta$ satisfies
  $\crc(\Gamma')=\pcrc(\Gamma')\le\pcrc(\Gamma)$.
\end{proof}

\begin{lemma}
  \label{lem:general}
  Let $\Gamma$ be a drawing of a cyclically ordered weighted
  bipartite graph~$G$. Then $G$ admits a drawing~$\Gamma'$ in
  which any two edges cross at most once and
  $\crc(\Gamma')\le\pcrc(\Gamma)$.
\end{lemma}
\begin{proof}
For an annulus matching with arbitrary weights, let
$\delta=\delta_\Gamma$ and replace each edge~$e$
by a block of $w_e$ unit-weight copies whose endpoints are consecutive
and in the same order on both circles, and give each copy the shift
of~$e$. The result is an unweighted annulus matching. Copies of one
edge do not cross, and every copy of~$e$ crosses every copy of~$f$
exactly $\crc_\delta(e,f)$ times, so each pair contribution is
multiplied by $w_ew_f$. In the procedure from the proof of
\cref{lem:matching-redrawing}, every move changes the shifts of whole
blocks. Hence the final shifts are constant on blocks and define a
shift assignment of the weighted matching with the required properties.

For a general graph~$G$, first straighten $\Gamma$ using \cref{straighten}. 
Increase the inner radius and decrease the outer radius by a small $\varepsilon>0$ 
such that all crossings lie between the new circles. Each edge meets each new circle once, and the
cut points are distinct. The portions between the circles thus form an annulus matching.

Apply the result for annulus matchings with the cut points fixed. Reattach the original 
crossing-free end pieces to restore the original instance. The resulting drawing $\Gamma'$ satisfies
$\crc(\Gamma')=\pcrc(\Gamma')\le\pcrc(\Gamma)$.
\end{proof}
\renewcommand{\pcrstar}{\hyperref[thm:eq]{$\star$}}
\hypertarget{thm:three-copy}{\thmpcrsummary*}
\label{thm:eq*}
\begin{proof}
  Clearly, $\pcrc(G)\le\crc(G)$. Conversely, applying \cref{lem:general} to a drawing~$\Gamma$
  with $\pcrc(\Gamma)=\pcrc(G)$ yields a drawing~$\Gamma'$ with
  $\crc(G)\le\crc(\Gamma')\le\pcrc(G)$.
\end{proof}

\section{Odd Crossing Number in the Annulus}
\label{sec:odd-hardness}

By \cref{straighten}, we may restrict attention to Archimedean drawings
when minimizing the odd crossing number of an annulus matching. If every pair of
edges is alternating, then two edges cross an odd number of times
exactly when their shifts have the same parity. We use this observation
to encode a partition of the edge weights.

\renewcommand{\ocrstar}{\hyperref[thm:ocr]{$\star$}}
\thmocr*\label{thm:ocr*}
\begin{proof}
We reduce from \Partition~\cite{Karp1972}. Given positive integers
$a_1,\ldots,a_\ell$, encoded in binary, the task is to decide whether some
subset sums to half their total.  Let
$T=\sum_{i=1}^\ell a_i$ and $Q=\sum_{i=1}^\ell a_i^2$.
We may assume that $T$ is even and $\max_i a_i\le T/2$; otherwise the
instance is negative and we output some fixed negative instance.
Construct an annulus matching with edges $e_i=u_iv_i$ with $w_{e_i}=a_i$,
with cyclic orders $\sigma_U,\sigma_V$ whose chosen linearizations are
\[
\pi_U=(u_1,\ldots,u_\ell),\qquad
\pi_V=(v_\ell,\ldots,v_1).
\]
For $i<j$, the pair $(e_i,e_j)$ is alternating, so \eqref{eq:bino_cr} gives
$\scrc_\delta(e_i,e_j)=\delta(e_j)-\delta(e_i)-1$.
Hence $\ocrc_\delta(e_i,e_j)=1$ exactly when $\delta(e_i)$ and
$\delta(e_j)$ have the same parity.
Let $J=\{i:\delta(e_i)\equiv0\pmod2\}$ and
$X=\sum_{i\in J}a_i$. Only pairs within the two parity classes contribute,
so
\begin{equation}
\label{eq:partition-cost}
\begin{aligned}
\ocrc(\delta)
&=\sum_{\substack{i<j\\i,j\in J}}a_i a_j
 +\sum_{\substack{i<j\\i,j\notin J}}a_i a_j
 =\frac{X^2+(T-X)^2-Q}{2}%
=\frac{T^2}{4}-\frac Q2+\left(X-\frac T2\right)^2.
\end{aligned}
\end{equation}
Set $k=T^2/4-Q/2$.
By \cref{straighten}, $\ocrc(G)$ is the minimum of $\ocrc(\delta)$
over all shift assignments~$\delta$. Hence, by
\eqref{eq:partition-cost}, $\ocrc(G)\le k$ if and only if $X=T/2$ for
some~$\delta$. Every subset $J$ is realized by assigning shift
$0$ to its edges and shift $1$ to the remaining edges. The weights and~$k$
have polynomial encoding length, so this is a
polynomial-time reduction.
The reduction uses binary-encoded weights. It does not establish
hardness for the unweighted problem.
\end{proof}

\section{Discussion and Extensions}
\label{sec:three-holes}

\begin{figure}[ht]
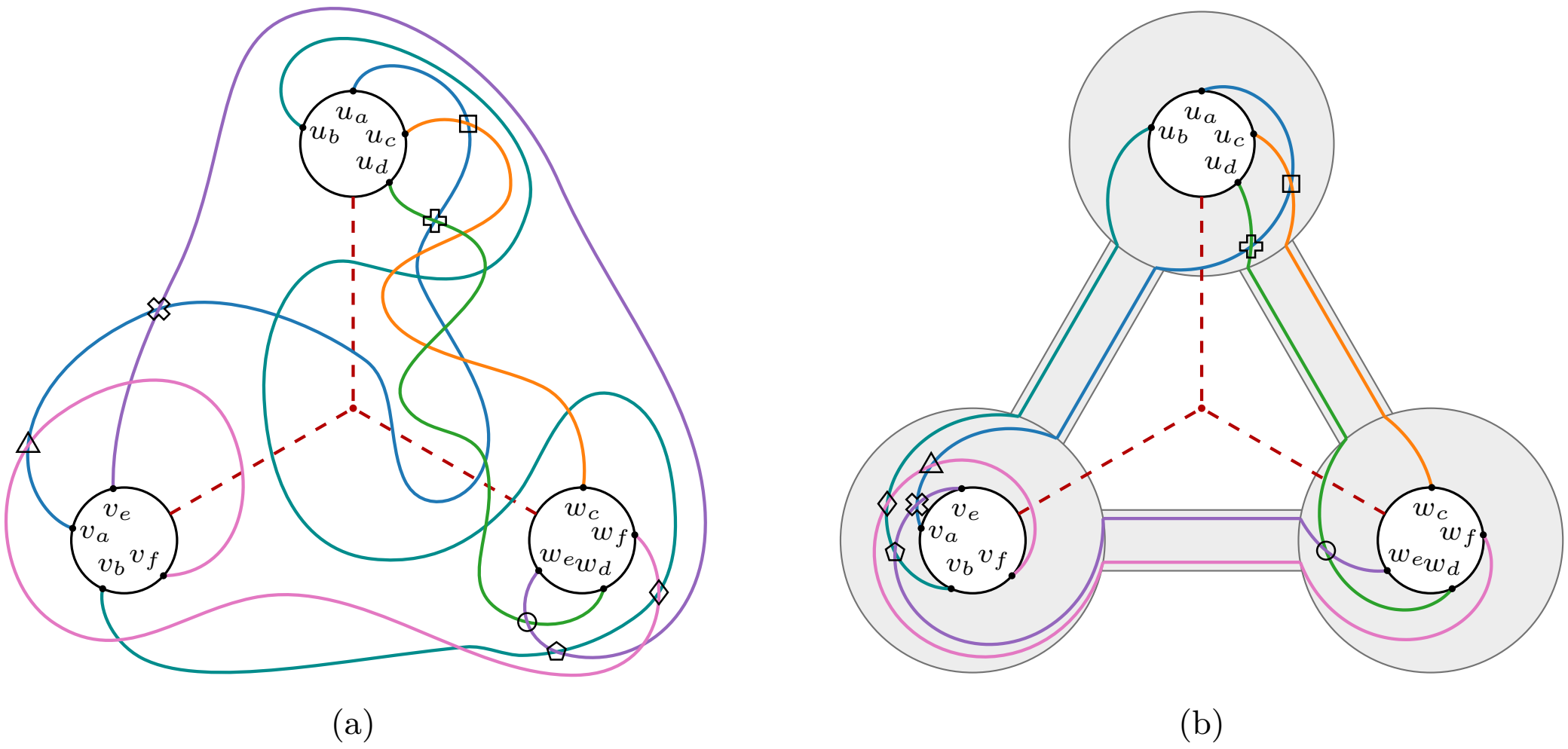

  \centering
\pgfdeclareplotmark{tripod hollow plus}{%
  \draw[line join=miter]
    (-1.15pt,3.15pt) -- (1.15pt,3.15pt) -- (1.15pt,1.15pt)
    -- (3.15pt,1.15pt) -- (3.15pt,-1.15pt) -- (1.15pt,-1.15pt)
    -- (1.15pt,-3.15pt) -- (-1.15pt,-3.15pt) -- (-1.15pt,-1.15pt)
    -- (-3.15pt,-1.15pt) -- (-3.15pt,1.15pt) -- (-1.15pt,1.15pt)
    -- cycle;
}
\newcommand{\tripodCrossingMarks}[1]{%
  \foreach \markname/\anglemark/\radiusmark/\beforepoint/\afterpoint in {
      square/0/2.30pt/{(1.739,4.304)}/{(1.354,3.396)},
      tripod hollow plus/0/3.15pt/{(1.236,2.835)}/{(.748,2.447)},
      tripod hollow plus/45/3.15pt/{(-2.940,1.502)}/{(-4.306,-1.457)},
      triangle/0/3.65pt/{(-4.917,-.564)}/{(-4.092,-.871)},
      pentagon/0/2.75pt/{(3.076,-3.686)}/{(-4.639,-2.181)},
      diamond/0/3.40pt/{(4.625,-2.786)}/{(-4.757,-1.445)},
      o/0/2.55pt/{(2.632,-3.236)}/{(1.881,-2.155)}} {
    \begin{scope}[shift/.expanded={#1},line width=.48pt]
      \pgftransformresetnontranslations
      \pgftransformscale{.88}
      \pgftransformrotate{\anglemark}
      \pgfsetplotmarksize{\radiusmark}
      \pgfuseplotmark{\markname}
    \end{scope}
  }%
}
\begin{tikzpicture}[scale=.58]
  \path[use as bounding box] (-5.55,-4.8) rectangle (5.55,6.2);
  \foreach \centerpoint/\footpoint in {
      {(0,4)}/{(0,3.2)},
      {(-3.464,-2)}/{(-2.771,-1.6)},
      {(3.464,-2)}/{(2.771,-1.6)}} {
    \draw[semithick] \centerpoint circle (.8);
    \draw[red!70!black,thick,dashed] \footpoint -- (0,0);
  }
  \fill[red!70!black] (0,0) circle (1.6pt);

  \draw[color={rgb,1:red,0.12;green,0.47;blue,0.71},thick]
    (0,4.800)
    .. controls (.20,5.50) and (1.55,5.18) .. (1.74,4.30)
    .. controls (1.96,3.28) and (.70,2.65) .. (1.02,1.90)
    .. controls (1.37,1.09) and (2.33,.07) .. (1.97,-.89)
    .. controls (1.76,-1.45) and (1.04,-1.63) .. (.78,-1.09)
    .. controls (.51,-.53) and (.67,.36) .. (.19,.72)
    .. controls (-.45,1.20) and (-1.97,1.92) .. (-3.08,1.45)
    .. controls (-4.37,.91) and (-5.03,-.05) .. (-4.91,-.91)
    .. controls (-4.85,-1.34) and (-4.55,-1.72) .. (-4.243,-1.817);
  \draw[color={rgb,1:red,0.0;green,0.55;blue,0.55},thick]
    (-.761,4.247)
    .. controls (-1.36,4.60) and (-1.12,5.53) .. (-.27,5.59)
    .. controls (1.04,5.69) and (2.97,4.18) .. (2.65,3.04)
    .. controls (2.22,1.51) and (.99,1.98) .. (.05,2.20)
    .. controls (-.83,2.41) and (-1.38,1.32) .. (-1.35,.25)
    .. controls (-1.32,-.98) and (-.86,-2.15) .. (.28,-2.28)
    .. controls (1.32,-2.40) and (2.00,-1.88) .. (2.48,-1.31)
    .. controls (2.86,-.85) and (3.17,.44) .. (3.98,.20)
    .. controls (4.61,.01) and (4.81,-.76) .. (4.86,-1.42)
    .. controls (4.933,-2.262) and (4.741,-2.799) .. (4.314,-3.125)
    .. controls (3.921,-3.425) and (3.328,-3.726) .. (2.560,-3.740)
    .. controls (2.287,-3.746) and (1.999,-3.585) .. (1.703,-3.613)
    .. controls (-.115,-3.787) and (-2.245,-4.279) .. (-3.20,-3.78)
    .. controls (-3.65,-3.54) and (-3.86,-3.03) .. (-3.789,-2.731);
  \draw[color={rgb,1:red,1.0;green,0.5;blue,0.05},thick]
    (.786,4.150)
    .. controls (1.34,4.65) and (2.45,4.25) .. (2.38,3.33)
    .. controls (2.32,2.55) and (.35,2.47) .. (.45,1.64)
    .. controls (.55,.80) and (2.27,.68) .. (2.93,.29)
    .. controls (3.41,.00) and (3.55,-.69) .. (3.481,-1.200);
  \draw[color={rgb,1:red,0.17;green,0.63;blue,0.17},thick]
    (.548,3.417)
    .. controls (.63,2.78) and (1.75,2.90) .. (1.97,2.31)
    .. controls (2.25,1.56) and (.38,.73) .. (.76,.07)
    .. controls (1.09,-.50) and (1.90,-.20) .. (2.03,-.92)
    .. controls (2.20,-1.88) and (1.52,-2.66) .. (2.26,-3.09)
    .. controls (2.91,-3.46) and (3.68,-3.22) .. (3.789,-2.731);
  \draw[color={rgb,1:red,0.58;green,0.4;blue,0.74},thick]
    (-3.630,-1.217)
    .. controls (-3.66,-.16) and (-3.20,1.00) .. (-2.68,2.05)
    .. controls (-1.87,3.68) and (-2.11,5.49) .. (-.96,5.93)
    .. controls (.42,6.46) and (2.36,5.15) .. (3.11,3.42)
    .. controls (3.85,1.73) and (5.20,.23) .. (5.32,-1.50)
    .. controls (5.44,-3.18) and (4.27,-4.02) .. (3.15,-3.71)
    .. controls (2.58,-3.55) and (2.42,-2.91) .. (2.807,-2.457);
  \draw[color={rgb,1:red,0.89;green,0.47;blue,0.76},thick]
    (-2.870,-2.535)
    .. controls (-1.82,-2.52) and (-1.41,-1.40) .. (-1.82,-.39)
    .. controls (-2.30,.79) and (-3.66,.53) .. (-4.55,-.17)
    .. controls (-5.55,-.95) and (-5.42,-2.64) .. (-4.54,-3.24)
    .. controls (-3.51,-3.94) and (-2.64,-3.10) .. (-1.52,-2.87)
    .. controls (.12,-2.53) and (1.72,-4.07) .. (3.37,-4.04)
    .. controls (4.84,-4.01) and (4.85,-2.37) .. (4.260,-1.916);

  \input{figures/tripod/matching_vertices}
  \tripodCrossingMarks{\beforepoint}
  \node[font=\footnotesize] at (0,-4.8) {(a)};
\end{tikzpicture}\hfill
\begin{tikzpicture}[scale=.58]
  \path[use as bounding box] (-5.55,-4.8) rectangle (5.55,6.2);
  \input{figures/tripod/matching_archimedean}
  \input{figures/tripod/matching_vertices}
  \tripodCrossingMarks{\afterpoint}
  \node[font=\footnotesize] at (0,-4.8) {(b)};
\end{tikzpicture}
  \caption{A three-hole matching (a)~before redrawing and (b)~as an
    Archimedean tripod drawing with the same vertices. The tripod is
    dashed, and equal symbols mark corresponding crossings.}
  \label{fig:redrawing_3holes}
\end{figure}

Our annulus results raise two natural questions.  Does the algorithm
of \cref{sec:algorithm} extend to the sphere with more holes?  Do our
techniques for proving $\pcrc=\crc$ generalize?
In a \emph{three-hole drawing} of a tripartite graph on the sphere with
three holes,
each vertex class lies on its own boundary circle in its prescribed
cyclic order. To record how the edges wind between these circles, fix
a tripod as in \cref{fig:redrawing_3holes}(a). A shift assignment~$\delta$
fixes, for every edge, an integer shift at each end. In the corresponding
\emph{Archimedean tripod drawing}~$\Gamma_\delta$ (see
\cref{fig:redrawing_3holes}(b)), each edge consists of
two spirals, one around each end hole, joined by a straight-line segment.
The segments in each tube are parallel.  We can transform any
three-hole drawing into this form while preserving every noncrossing
pair of edges; see \Cref{tripod:app:normal-form}.

For \APCN, removing the crossings of a pair of edges at one end does
not help if the pair still crosses at the other end, so we cannot
apply Thm.~\ref{thm:eq} locally.

Nevertheless, our averaging approach extends to unweighted three-hole
matchings with at most three crossings per pair.  Unlike in
\cref{sec:matching-equality}, we move all edges that cross a given
edge~$e$ at least twice towards~$e$, at each common end hole.  Again
by an averaging argument similar to (but more involved than) that in
\cref{lem:average}, we obtain the following; see
\cref{app:three-untangle}.

\begin{restatable}[\restateref{thm:upto-three}]{theorem}{thmuptothree}
  \label{thm:upto-three}
  Let $\delta$ be a shift assignment of an unweighted three-hole
  matching such that every pair of edges crosses at most three times
  in~$\Gamma_\delta$. Then there is a shift assignment~$\delta^*$ such
  that every pair of edges crosses at most once in~$\Gamma_{\delta^*}$
  and $\pcrc(\delta^*)\le\pcrc(\delta)$.
\end{restatable}

Other than in the annulus, however, we construct an example (see
\cref{app:three-average}) where each pair of edges crosses up to five
times and the sum of the changes in $\pcrc$ over all moves is strictly
positive (even though some moves still do decrease~$\pcrc$).  At even
larger multiplicities there exist drawings where {\em every} move
increases~$\pcrc$ (see \cref{tripod:app:ai-no-move}).  These drawings
are far from being crossing-optimal, so they limit our method and are
no evidence against the equality $\pcrc=\crc$ for three holes (which
we conjecture to hold).

For \POPCN, it turns out that, with a lot more computational effort,
we can extend the minimum-cut construction of \cref{sec:algorithm} to
three holes.
We first show that for every cyclically ordered weighted tripartite graph $G$,
$\crc(G)$ is attained by an Archimedean tripod drawing. For each hole we guess
three edges incident to the hole. For a given guess, we construct and solve
an instance of $s$--$t$ cut and show that one of the $O(m^9)$ cuts corresponds to a 
crossing-optimal drawing.

\thmpopcn*\label{thm:popcn:chap6}

\subparagraph{Open Problems.}

Pach and T\'oth~\cite{pach_toth_2000} ask whether $\pcrc(G)=\crc(G)$
for every graph~$G$ in the plane. As intermediate cases, does equality
hold for three or four holes?
Can we compute the crossing number in polynomial time for 
four holes?
Is the unweighted variant of \AOCN\ \NP-hard?
Can we solve \ACN\ faster?

\bibliographystyle{plainurl}
\bibliography{abbrv,literature} 

\subparagraph{AI Statement.}
Generative AI assisted with language editing and presentation.
The second counterexample in \cref{app:three-average} and technical
parts of the construction in \cref{sec:three-hole-algorithm} were
developed with the help of large language models.
The authors take full responsibility for the content of this article.

\newpage

\appendix
\crefalias{section}{appendix}
\crefalias{subsection}{appendix}

\section{Omitted Material from \texorpdfstring{\Cref{sec:preliminaries}}{Section \ref{sec:preliminaries}}}

\lemliftingproperties*\label{lem:lifting-properties*}

\begin{proof}
  All three statements are consequences of the path lifting property.  We prove statement (a); the remaining statements can be proved in a similar fashion. Let $t_0,t_1 \in I$ be such that $\gamma^{(a)}(t_0) = \gamma^{(b)}(t_1)$ and $t_0 \ne t_1$ or $a \ne b$.
  If $t_0=t_1$, then $a\ne b$, but distinct integer translates of the same lift
  cannot meet at the same parameter value. Hence $t_0\ne t_1$.
  Projecting the original equality gives
  \[
  \gamma(t_0)=p(\gamma^{(a)}(t_0))=p(\gamma^{(b)}(t_1))=\gamma(t_1),
  \]
  so $\gamma$ has a self-intersection.

  Conversely, assume that $x = \gamma(t_0) = \gamma(t_1)$ for some $t_0 < t_1 \in I$ and that none of the lifts $\gamma^{(a)}$ crosses itself.  Consider a point $\tilde x$ in the preimage $p^{-1}(x)$.  The path lifting property implies that there exist unique lifts $\gamma^{(a)}$ with $\gamma^{(a)}(t_0) = \tilde x = \gamma^{(b)}(t_1)$.  Since $t_0 \ne t_1$ and $\gamma^{(a)}$ does not cross itself, we find $a \ne b$.  This concludes the proof of statement~(a).
\end{proof}

\section{Drawings on Three Holes}
\label{app:three-holes}

\subsection{Archimedean Tripod Drawings}
\label{tripod:app:normal-form}

\begin{figure}[htbp]
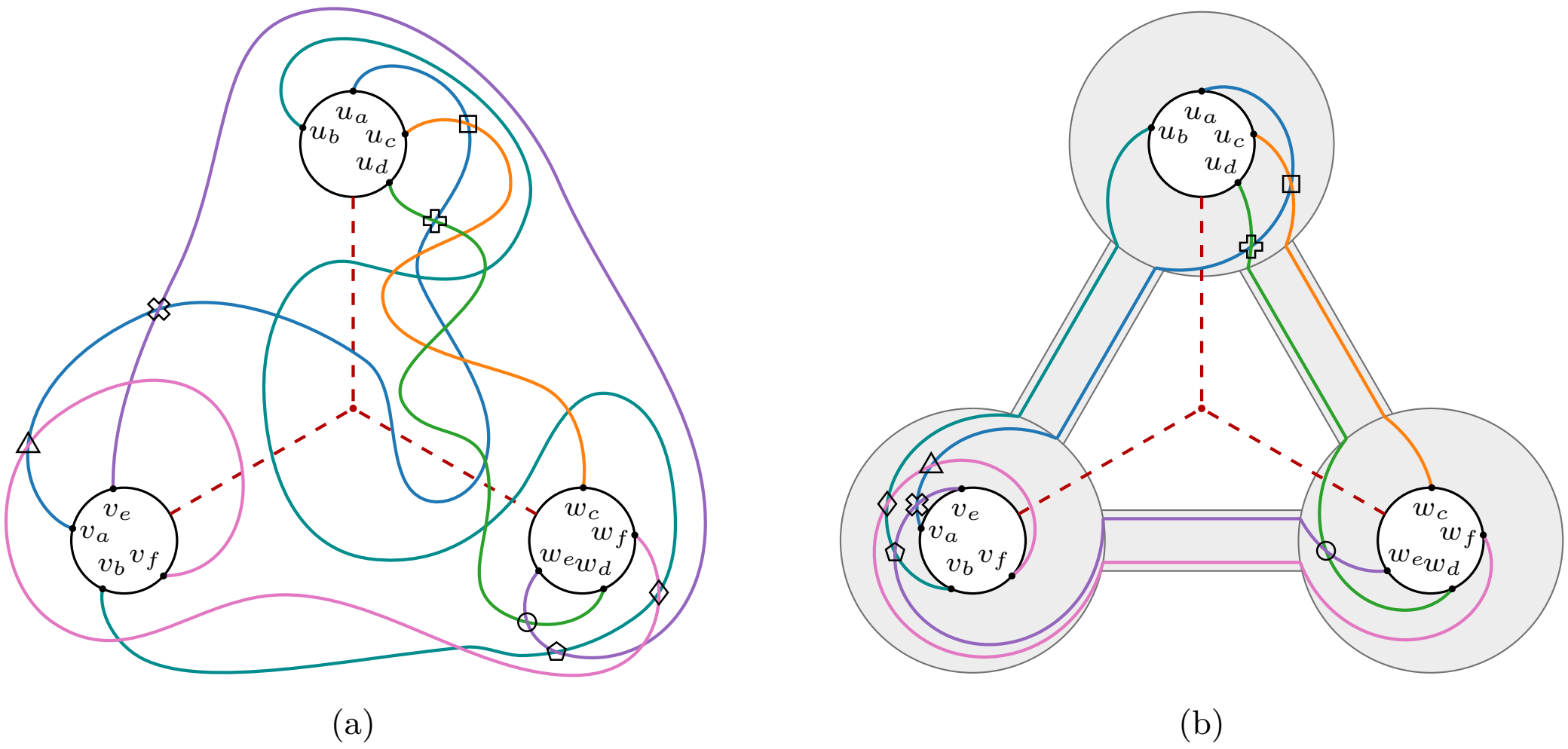

  \centering
\pgfdeclareplotmark{tripod hollow plus}{%
  \draw[line join=miter]
    (-1.15pt,3.15pt) -- (1.15pt,3.15pt) -- (1.15pt,1.15pt)
    -- (3.15pt,1.15pt) -- (3.15pt,-1.15pt) -- (1.15pt,-1.15pt)
    -- (1.15pt,-3.15pt) -- (-1.15pt,-3.15pt) -- (-1.15pt,-1.15pt)
    -- (-3.15pt,-1.15pt) -- (-3.15pt,1.15pt) -- (-1.15pt,1.15pt)
    -- cycle;
}
\newcommand{\tripodCrossingMarks}[1]{%
  \foreach \markname/\anglemark/\radiusmark/\beforepoint/\afterpoint in {
      square/0/2.30pt/{(1.739,4.304)}/{(1.354,3.396)},
      tripod hollow plus/0/3.15pt/{(1.236,2.835)}/{(.748,2.447)},
      tripod hollow plus/45/3.15pt/{(-2.940,1.502)}/{(-4.306,-1.457)},
      triangle/0/3.65pt/{(-4.917,-.564)}/{(-4.092,-.871)},
      pentagon/0/2.75pt/{(3.076,-3.686)}/{(-4.639,-2.181)},
      diamond/0/3.40pt/{(4.625,-2.786)}/{(-4.757,-1.445)},
      o/0/2.55pt/{(2.632,-3.236)}/{(1.881,-2.155)}} {
    \begin{scope}[shift/.expanded={#1},line width=.48pt]
      \pgftransformresetnontranslations
      \pgftransformscale{.88}
      \pgftransformrotate{\anglemark}
      \pgfsetplotmarksize{\radiusmark}
      \pgfuseplotmark{\markname}
    \end{scope}
  }%
}
\begin{tikzpicture}[scale=.58]
  \path[use as bounding box] (-5.55,-4.8) rectangle (5.55,6.2);
  \foreach \centerpoint/\footpoint in {
      {(0,4)}/{(0,3.2)},
      {(-3.464,-2)}/{(-2.771,-1.6)},
      {(3.464,-2)}/{(2.771,-1.6)}} {
    \draw[semithick] \centerpoint circle (.8);
    \draw[red!70!black,thick,dashed] \footpoint -- (0,0);
  }
  \fill[red!70!black] (0,0) circle (1.6pt);

  \draw[color={rgb,1:red,0.12;green,0.47;blue,0.71},thick]
    (0,4.800)
    .. controls (.20,5.50) and (1.55,5.18) .. (1.74,4.30)
    .. controls (1.96,3.28) and (.70,2.65) .. (1.02,1.90)
    .. controls (1.37,1.09) and (2.33,.07) .. (1.97,-.89)
    .. controls (1.76,-1.45) and (1.04,-1.63) .. (.78,-1.09)
    .. controls (.51,-.53) and (.67,.36) .. (.19,.72)
    .. controls (-.45,1.20) and (-1.97,1.92) .. (-3.08,1.45)
    .. controls (-4.37,.91) and (-5.03,-.05) .. (-4.91,-.91)
    .. controls (-4.85,-1.34) and (-4.55,-1.72) .. (-4.243,-1.817);
  \draw[color={rgb,1:red,0.0;green,0.55;blue,0.55},thick]
    (-.761,4.247)
    .. controls (-1.36,4.60) and (-1.12,5.53) .. (-.27,5.59)
    .. controls (1.04,5.69) and (2.97,4.18) .. (2.65,3.04)
    .. controls (2.22,1.51) and (.99,1.98) .. (.05,2.20)
    .. controls (-.83,2.41) and (-1.38,1.32) .. (-1.35,.25)
    .. controls (-1.32,-.98) and (-.86,-2.15) .. (.28,-2.28)
    .. controls (1.32,-2.40) and (2.00,-1.88) .. (2.48,-1.31)
    .. controls (2.86,-.85) and (3.17,.44) .. (3.98,.20)
    .. controls (4.61,.01) and (4.81,-.76) .. (4.86,-1.42)
    .. controls (4.933,-2.262) and (4.741,-2.799) .. (4.314,-3.125)
    .. controls (3.921,-3.425) and (3.328,-3.726) .. (2.560,-3.740)
    .. controls (2.287,-3.746) and (1.999,-3.585) .. (1.703,-3.613)
    .. controls (-.115,-3.787) and (-2.245,-4.279) .. (-3.20,-3.78)
    .. controls (-3.65,-3.54) and (-3.86,-3.03) .. (-3.789,-2.731);
  \draw[color={rgb,1:red,1.0;green,0.5;blue,0.05},thick]
    (.786,4.150)
    .. controls (1.34,4.65) and (2.45,4.25) .. (2.38,3.33)
    .. controls (2.32,2.55) and (.35,2.47) .. (.45,1.64)
    .. controls (.55,.80) and (2.27,.68) .. (2.93,.29)
    .. controls (3.41,.00) and (3.55,-.69) .. (3.481,-1.200);
  \draw[color={rgb,1:red,0.17;green,0.63;blue,0.17},thick]
    (.548,3.417)
    .. controls (.63,2.78) and (1.75,2.90) .. (1.97,2.31)
    .. controls (2.25,1.56) and (.38,.73) .. (.76,.07)
    .. controls (1.09,-.50) and (1.90,-.20) .. (2.03,-.92)
    .. controls (2.20,-1.88) and (1.52,-2.66) .. (2.26,-3.09)
    .. controls (2.91,-3.46) and (3.68,-3.22) .. (3.789,-2.731);
  \draw[color={rgb,1:red,0.58;green,0.4;blue,0.74},thick]
    (-3.630,-1.217)
    .. controls (-3.66,-.16) and (-3.20,1.00) .. (-2.68,2.05)
    .. controls (-1.87,3.68) and (-2.11,5.49) .. (-.96,5.93)
    .. controls (.42,6.46) and (2.36,5.15) .. (3.11,3.42)
    .. controls (3.85,1.73) and (5.20,.23) .. (5.32,-1.50)
    .. controls (5.44,-3.18) and (4.27,-4.02) .. (3.15,-3.71)
    .. controls (2.58,-3.55) and (2.42,-2.91) .. (2.807,-2.457);
  \draw[color={rgb,1:red,0.89;green,0.47;blue,0.76},thick]
    (-2.870,-2.535)
    .. controls (-1.82,-2.52) and (-1.41,-1.40) .. (-1.82,-.39)
    .. controls (-2.30,.79) and (-3.66,.53) .. (-4.55,-.17)
    .. controls (-5.55,-.95) and (-5.42,-2.64) .. (-4.54,-3.24)
    .. controls (-3.51,-3.94) and (-2.64,-3.10) .. (-1.52,-2.87)
    .. controls (.12,-2.53) and (1.72,-4.07) .. (3.37,-4.04)
    .. controls (4.84,-4.01) and (4.85,-2.37) .. (4.260,-1.916);

  \input{figures/tripod/matching_vertices}
  \tripodCrossingMarks{\beforepoint}
  \node[font=\footnotesize] at (0,-4.8) {(a)};
\end{tikzpicture}\hfill
\begin{tikzpicture}[scale=.58]
  \path[use as bounding box] (-5.55,-4.8) rectangle (5.55,6.2);
  \input{figures/tripod/matching_archimedean}
  \input{figures/tripod/matching_vertices}
  \tripodCrossingMarks{\afterpoint}
  \node[font=\footnotesize] at (0,-4.8) {(b)};
\end{tikzpicture}
  \caption{A three-hole matching with six edges (a)~before redrawing
    and (b)~in Archimedean tripod form, with the same vertices and dashed rays.
    Each of the seven symbols marks a crossing of the same two edges
    with the same sign in both panels.}
  \label{tripod:fig:before-after}
\end{figure}

In the annulus, an edge can wind several times on its way from one
boundary circle to the other. A single shift records this winding
and determines an Archimedean spiral with the same endpoints
(\cref{sec:preliminaries}). What changes when there is a third hole?
The teal edge~$b$ in \cref{tripod:fig:before-after}(a), for instance,
goes around~$W$ on its way from~$U$ to~$V$. Luckily, when minimizing the
number of crossing pairs, we can choose a drawing in which every edge
winds only near the two holes it joins. In \cref{tripod:fig:before-after}(b), a straight segment
joins the two spirals of each edge, one around each end hole. A shift
at each end specifies the winding of its spiral. We obtain this form
by a redrawing that preserves every noncrossing pair.

We first give the necessary definitions.
A \emph{cyclically ordered weighted tripartite graph} is a tuple
$G=(U,V,W,\sigma_U,\sigma_V,\sigma_W,E,w)$, where $(U\cup V\cup W,E)$
is a tripartite graph with vertex classes $U$, $V$, and~$W$,
$\sigma_U$, $\sigma_V$, and~$\sigma_W$ are their respective cyclic
orders, and $w$ assigns each edge~$e$ a positive integer weight~$w_e$.
A \emph{three-hole matching} is such a graph in which every vertex has
degree one. As in \cref{sec:preliminaries}, we assume that $G$ has no
multiple edges.
Let $\Sigma$ be the oriented sphere with the interiors of three disjoint
disks removed, and label the holes $U,V,W$.
In a \emph{three-hole drawing} of~$G$, for $H\in\{U,V,W\}$, the vertices of
class~$H$ lie on the boundary circle~$O_H$ of hole~$H$ in their cyclic
order~$\sigma_H$, read clockwise with the hole on our right.
In a drawing~$\Gamma$, the curve~$\Gamma(e)$ joins
the endpoints of~$e$ and meets the boundary only there. As in the
introduction, the edge curves are simple and meet only at shared
endpoints and proper crossings.
In this and the following appendices, a drawing of~$G$ always means a
three-hole drawing. The weighted counts $\crc(\Gamma)$ and
$\pcrc(\Gamma)$ are defined as in the annulus setting, and $\crc(G)$
and $\pcrc(G)$ are the respective minima over all three-hole drawings of~$G$.

Fix a \emph{tripod} for the drawing and its redrawing, as in
\cref{tripod:fig:before-after}. Its three \emph{rays} $r_U,r_V,r_W$
are simple arcs that meet pairwise only at their common interior
endpoint~$o$, where they occur in this counterclockwise order.
Orient~$r_H$ from its \emph{foot}~$p_H$ on~$O_H$ to~$o$. The foot
lies away from the vertices and is the only boundary point of the ray.
Reading~$\sigma_H$ clockwise from~$p_H$ gives the linear order~$\pi_H$.
The \emph{oriented cut}~$r_{UW}$ follows~$r_U$ and then~$r_W$ in
reverse. We name the other cuts in the same way, from the
first foot to the second. By a small perturbation preserving the vertices
and all pairwise crossing counts, we may assume that the edges avoid~$o$
and cross the rays transversely in finitely many points.

The edge types are $UV$, $VW$, and~$WU$. Consider a $UV$-edge $e=u_ev_e$,
oriented from~$u_e \in U$ to~$v_e \in V$. The other types follow by cyclic relabeling.
Fill hole~$V$ by gluing its disk back along~$O_V$. The resulting
annulus~$\Sigma_{UW}$ has boundary circles $O_U,O_W$, and~$v_e$ lies in its
interior. The \emph{shift at~$U$} is
$\delta_U(e)=\scrc(r_{UW},\Gamma(e))$.
For the shift at~$V$, return to~$\Sigma$ and
fill hole~$U$. Follow~$e$ from~$v_e$ to~$u_e$ and count its signed
crossings with~$r_{VW}$. With the orientation of~$e$ fixed from~$U$ to~$V$,
this gives $\delta_V(e)=-\scrc(r_{VW},\Gamma(e))$.
The \emph{shift assignment} $\delta_\Gamma\colon E\to\mathbb Z^2$
records the two shifts in the order of the edge type, namely
$(\delta_U(e),\delta_V(e))$, $(\delta_V(e),\delta_W(e))$, or
$(\delta_W(e),\delta_U(e))$. For example, the teal edge~$b$ in
\cref{tripod:fig:before-after}(a) crosses each ray once from left to
right. The two crossings cancel on~$r_{UW}$ and likewise
on~$r_{VW}$, so $\delta_\Gamma(b)=(0,0)$.

\begin{figure}[htbp]
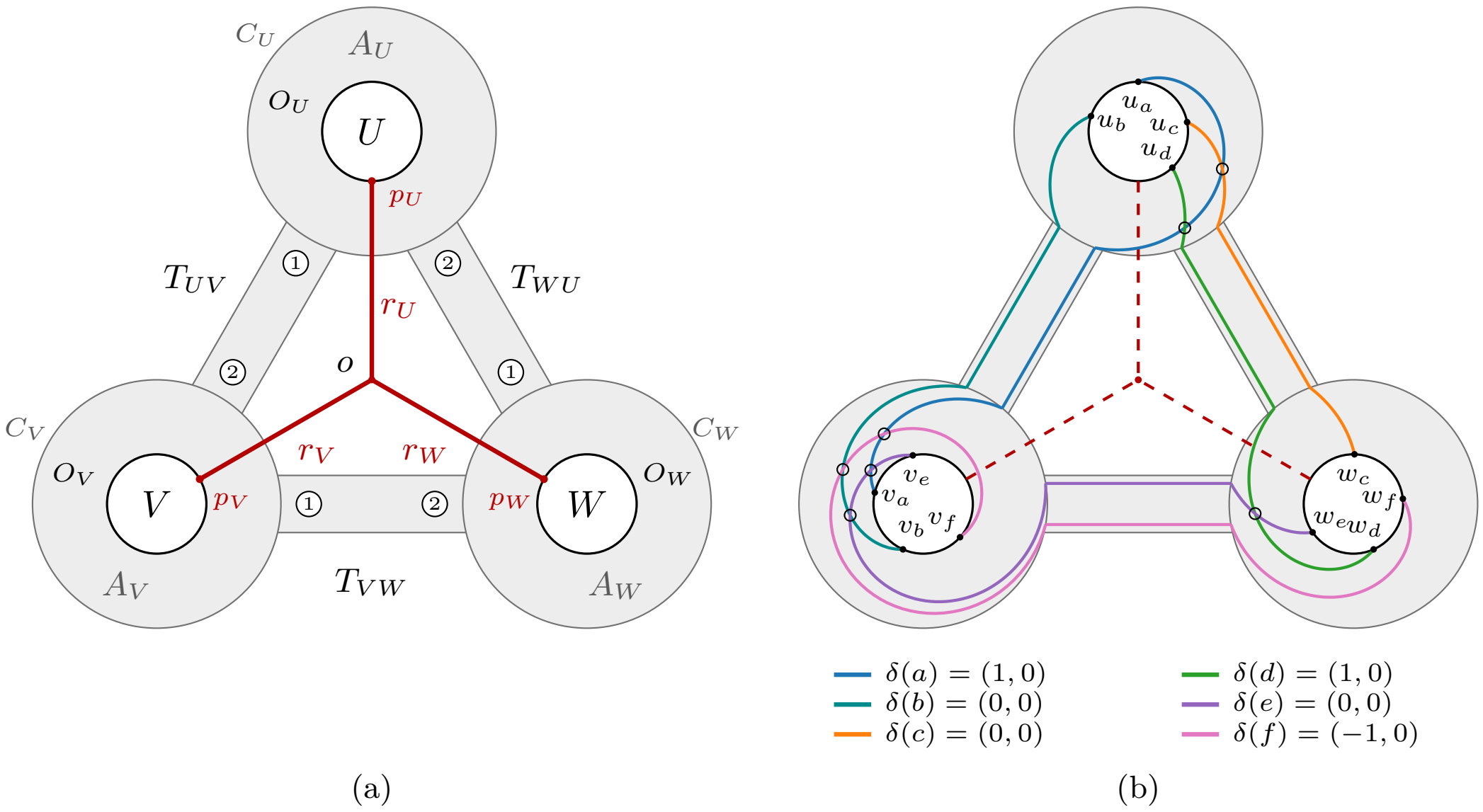

  \centering
  \begin{tikzpicture}[scale=.58]
\fill[black!7] (-0.575,2.084)--(-2.093,-0.544)--(-2.889,-0.084)--(-1.372,2.544)--cycle;
\draw[black!55] (-0.575,2.084)--(-2.093,-0.544) (-1.372,2.544)--(-2.889,-0.084);
\fill[black!7] (-1.518,-1.540)--(1.518,-1.540)--(1.518,-2.460)--(-1.518,-2.460)--cycle;
\draw[black!55] (-1.518,-1.540)--(1.518,-1.540) (-1.518,-2.460)--(1.518,-2.460);
\fill[black!7] (1.372,2.544)--(2.889,-0.084)--(2.093,-0.544)--(0.575,2.084)--cycle;
\draw[black!55] (1.372,2.544)--(2.889,-0.084) (0.575,2.084)--(2.093,-0.544);
\fill[black!7] (0.000,4.000) circle (2.000);
\draw[black!55] (0.000,4.000) circle (2.000);
\filldraw[fill=white,semithick] (0.000,4.000) circle (0.800);
\node at (0.000,4.000) {$U$};
\draw[red!70!black,very thick] (0.000,3.200)--(0.000,0.000);
\fill[black!7] (-3.464,-2.000) circle (2.000);
\draw[black!55] (-3.464,-2.000) circle (2.000);
\filldraw[fill=white,semithick] (-3.464,-2.000) circle (0.800);
\node at (-3.464,-2.000) {$V$};
\draw[red!70!black,very thick] (-2.771,-1.600)--(0.000,0.000);
\fill[black!7] (3.464,-2.000) circle (2.000);
\draw[black!55] (3.464,-2.000) circle (2.000);
\filldraw[fill=white,semithick] (3.464,-2.000) circle (0.800);
\node at (3.464,-2.000) {$W$};
\draw[red!70!black,very thick] (2.771,-1.600)--(0.000,0.000);
\fill[red!70!black] (0.000,0.000) circle (1.6pt);
\node[font=\small] at (150:.5) {$o$};
\node[red!70!black,font=\small] at (0.450,1.150) {$r_U$};
\fill[red!70!black] (0.000,3.200) circle (1.8pt);
\node[font=\tiny,circle,draw,fill=white,inner sep=.7pt] at (-1.225,1.878) {1};
\node[font=\tiny,circle,draw,fill=white,inner sep=.7pt] at (1.225,1.878) {2};
\node[black!65,font=\small] at (0.000,5.400) {$A_U$};
\node[font=\scriptsize] at (-1.316,4.479) {$O_U$};
\node[font=\scriptsize,black!65] at (-1.854,5.556) {$C_U$};
\node[font=\scriptsize,red!70!black] at (0.573,2.923) {$p_U$};
\node[red!70!black,font=\small] at (-0.869,-1.195) {$r_V$};
\fill[red!70!black] (-2.771,-1.600) circle (1.8pt);
\node[font=\tiny,circle,draw,fill=white,inner sep=.7pt] at (-1.014,-2.000) {1};
\node[font=\tiny,circle,draw,fill=white,inner sep=.7pt] at (-2.239,0.122) {2};
\node[black!65,font=\small] at (-3.943,-3.316) {$A_V$};
\node[font=\scriptsize] at (-4.780,-1.521) {$O_V$};
\node[font=\scriptsize,black!65] at (-5.560,-0.790) {$C_V$};
\node[font=\scriptsize,red!70!black] at (-2.245,-1.957) {$p_V$};
\node[red!70!black,font=\small] at (0.869,-1.195) {$r_W$};
\fill[red!70!black] (2.771,-1.600) circle (1.8pt);
\node[font=\tiny,circle,draw,fill=white,inner sep=.7pt] at (2.239,0.122) {1};
\node[font=\tiny,circle,draw,fill=white,inner sep=.7pt] at (1.014,-2.000) {2};
\node[black!65,font=\small] at (3.943,-3.316) {$A_W$};
\node[font=\scriptsize] at (4.780,-1.521) {$O_W$};
\node[font=\scriptsize,black!65] at (5.560,-0.790) {$C_W$};
\node[font=\scriptsize,red!70!black] at (2.245,-1.957) {$p_W$};
\node[font=\small] at (-2.823,1.630) {$T_{UV}$};
\node[font=\small] at (-0.000,-3.260) {$T_{VW}$};
\node[font=\small] at (2.823,1.630) {$T_{WU}$};
\node[font=\footnotesize] at (0,-6.6) {(a)};
\end{tikzpicture}\hfill\begin{tikzpicture}[scale=.58]
\input{figures/tripod/matching_archimedean}
\draw[black,thin] (1.354,3.396) circle (2.6pt);
\draw[black,thin] (0.748,2.447) circle (2.6pt);
\draw[black,thin] (-4.306,-1.457) circle (2.6pt);
\draw[black,thin] (-4.092,-0.871) circle (2.6pt);
\draw[black,thin] (-4.639,-2.181) circle (2.6pt);
\draw[black,thin] (-4.757,-1.445) circle (2.6pt);
\draw[black,thin] (1.881,-2.155) circle (2.6pt);
\input{figures/tripod/matching_vertices}
\draw[color={rgb,1:red,0.12;green,0.47;blue,0.71},very thick] (-4.90,-4.75)--(-4.30,-4.75);
\node[anchor=west,font=\scriptsize,inner sep=1pt] at (-4.15,-4.75) {$\delta(a)=(1,0)$};
\draw[color={rgb,1:red,0.0;green,0.55;blue,0.55},very thick] (-4.90,-5.23)--(-4.30,-5.23);
\node[anchor=west,font=\scriptsize,inner sep=1pt] at (-4.15,-5.23) {$\delta(b)=(0,0)$};
\draw[color={rgb,1:red,1.0;green,0.5;blue,0.05},very thick] (-4.90,-5.71)--(-4.30,-5.71);
\node[anchor=west,font=\scriptsize,inner sep=1pt] at (-4.15,-5.71) {$\delta(c)=(0,0)$};
\draw[color={rgb,1:red,0.17;green,0.63;blue,0.17},very thick] (0.70,-4.75)--(1.30,-4.75);
\node[anchor=west,font=\scriptsize,inner sep=1pt] at (1.45,-4.75) {$\delta(d)=(1,0)$};
\draw[color={rgb,1:red,0.58;green,0.4;blue,0.74},very thick] (0.70,-5.23)--(1.30,-5.23);
\node[anchor=west,font=\scriptsize,inner sep=1pt] at (1.45,-5.23) {$\delta(e)=(0,0)$};
\draw[color={rgb,1:red,0.89;green,0.47;blue,0.76},very thick] (0.70,-5.71)--(1.30,-5.71);
\node[anchor=west,font=\scriptsize,inner sep=1pt] at (1.45,-5.71) {$\delta(f)=(-1,0)$};
\node[font=\footnotesize] at (0,-6.6) {(b)};
\end{tikzpicture}
  \caption{(a)~The tripod has center~$o$ and a foot~$p_H$ on each
    circle~$O_H$. The annulus~$A_H$ lies between $O_H$ and~$C_H$.
    The marks 1 and~2 order the tubes clockwise from~$r_H$.
    Each tube is marked~1 at its first named hole.
    (b)~The redrawing from \cref{tripod:fig:before-after}(b) with its shifts.
    The tripod is dashed. Read from~$u_a$, edge $a=u_av_a$ crosses~$r_U$ once clockwise. Read from~$v_f$,
    edge~$f$ crosses~$r_V$ once counterclockwise. Read the shifts at~$U$
    then~$V$ for $a,b$, at~$W$ then~$U$ for $c,d$, and at~$V$ then~$W$ for $e,f$.
    For example, $\delta(d)=(1,0)$ gives shift~$1$ at~$W$ and shift~$0$ at~$U$.
    The small circles mark the seven crossings, two in~$A_U$, four
    in~$A_V$, and one in~$A_W$.}
  \label{tripod:fig:three-hole-layout}
\end{figure}

Conversely, given a shift assignment~$\delta$, identify~$\Sigma$ with
the layout in \cref{tripod:fig:three-hole-layout}(a) by an
orientation-preserving homeomorphism matching the labelled holes and rays.
Each hole~$H$ has a surrounding annulus~$A_H$ with inner circle~$O_H$ and
concentric outer circle~$C_H$. Three straight strips, the \emph{tubes}
$T_{UV},T_{VW},T_{WU}$, join the respective annuli along arcs of their
outer circles. The annuli and tubes meet only along these arcs. Each ray
crosses its own annulus radially and avoids the other annuli and the tubes.
Clockwise along~$C_U$ from~$r_U$, the attachment of~$T_{UV}$ precedes
that of~$T_{WU}$. A $UV$-edge will consist of two Archimedean spirals
joined by a straight segment in~$T_{UV}$. The segments in each tube
are parallel. Read outward from their vertices, the spirals cross
$r_U$ and~$r_V$ with signed counts
$\delta_U(e)$ and~$\delta_V(e)$, respectively. The point where a spiral
joins the tube is its \emph{port}.

We denote the redrawing by $\Gamma_\delta$. The port orders specified in
\cref{tripod:def:archimedean-three-holes} give the following normal form.

\begin{lemma}
  \label{tripod:lem:normal-three}
  Fix a tripod.  Let $\Gamma$ be a three-hole drawing of~$G$, and let
  $\delta=\delta_\Gamma$.  The
  Archimedean tripod drawing~$\Gamma_\delta$ has the same vertex
  positions as~$\Gamma$ and satisfies $\delta_{\Gamma_\delta}=\delta$.
  \begin{enumerate}[(i)]
  \item Any two edges that are noncrossing in~$\Gamma$ are
    noncrossing in~$\Gamma_\delta$.  In particular,
    $\pcrc(\Gamma_\delta)\le\pcrc(\Gamma)$.
  \item Any two edges that join different pairs of holes cross at most
    as often in~$\Gamma_\delta$ as in~$\Gamma$.
  \end{enumerate}
\end{lemma}

The \emph{preferred order}~$\prec_U$ lists the edges at~$U$ tube by
tube, clockwise from~$r_U$. Within each tube, order them by decreasing
shift at~$U$, breaking ties by the order~$\pi_U$ of their vertices.
If two edges in the same tube have the same shift and vertex at~$U$,
order them by increasing shift at the other hole, breaking any remaining
tie by the reverse vertex order there. Their vertices there are distinct
because $G$ has no multiple edges.
Define $\prec_V$ and~$\prec_W$ according to the same rule, cyclically.

\begin{definition}
  \label{tripod:def:archimedean-three-holes}
  In the \emph{Archimedean tripod drawing}~$\Gamma_\delta$, the
  $UV$-edges run through~$T_{UV}$ in parallel straight segments,
  with ports in clockwise order $\prec_U$ at~$U$ and hence in reverse
  clockwise order at~$V$.
  Use $\prec_V$ at~$V$ for~$T_{VW}$ and $\prec_W$ at~$W$
  for~$T_{WU}$. At each end hole~$H$ of an edge~$e$, draw the Archimedean
  spiral~$\gamma$ from its vertex to its port so that
  $\scrc_\delta(r_H,\gamma)=\delta_H(e)$. Choose the segment positions within
  these orders to avoid triple crossings.
\end{definition}

A $UV$-edge of~$\Gamma_\delta$ meets~$r_{UW}$ only on~$r_U$
and~$r_{VW}$ only on~$r_V$. Its two spirals therefore realize the
prescribed shifts. Hence $\Gamma_\delta$ is a three-hole drawing
of~$G$ with $\delta_{\Gamma_\delta}=\delta$, and its vertices can be
placed as in any given drawing of~$G$.

To prove \cref{tripod:lem:normal-three}, we first count crossings in
$\Gamma_\delta$ and then compare it with the original drawing.
All crossings in~$\Gamma_\delta$ lie in the annuli.

Let $\gamma,\rho$ be the spirals of two edges $e,f$ with distinct
endpoints at~$U$, oriented from their vertices to their ports in~$A_U$.
Put $d_U(e,f)=\delta_U(f)-\delta_U(e)+\bino{u_f<_{\pi_U}u_e}$.
With the ports as outer vertices, the annulus formula~\eqref{eq:bino_cr}
gives $\scrc(\gamma,\rho)=d_U(e,f)$ if the port of~$e$ precedes that
of~$f$ clockwise from~$r_U$, and $\scrc(\gamma,\rho)=d_U(e,f)-1$
otherwise. In either case
$\cross(\gamma,\rho)=|\scrc(\gamma,\rho)|$. In the preferred
order~$\prec_U$ this gives the \emph{local cost}
$c_U(e,f)=|d_U(e,f)-\bino{f\prec_U e}|$. Define $d_V,c_V$ and
$d_W,c_W$ according to the same rule, cyclically.

\begin{observation}
  \label{tripod:obs:three-hole-crossings}
  Let $e$ and~$f$ be independent edges in~$\Gamma_\delta$. If they use
  different tubes, name the edges and cyclically relabel the holes so that
  $e$ is a $UV$-edge and $f$ is a $VW$-edge. Then
  $\crc_\delta(e,f)=c_V(e,f)=|d_V(e,f)-1|$.
  If both are $UV$-edges, then
  \begin{equation}
    \label{tripod:eq:same-tube-min}
    \crc_\delta(e,f)=\bigl|d_U(e,f)-\bino{f\prec_U e}\bigr|
                    +\bigl|d_V(e,f)-\bino{e\prec_U f}\bigr|.
  \end{equation}
  This is the sum of the two local costs, with one extra crossing
  exactly when both ends prefer the same clockwise order. In particular,
  the edges are noncrossing if and only if $(d_U(e,f),d_V(e,f))$ is
  $(0,1)$ or~$(1,0)$.
\end{observation}

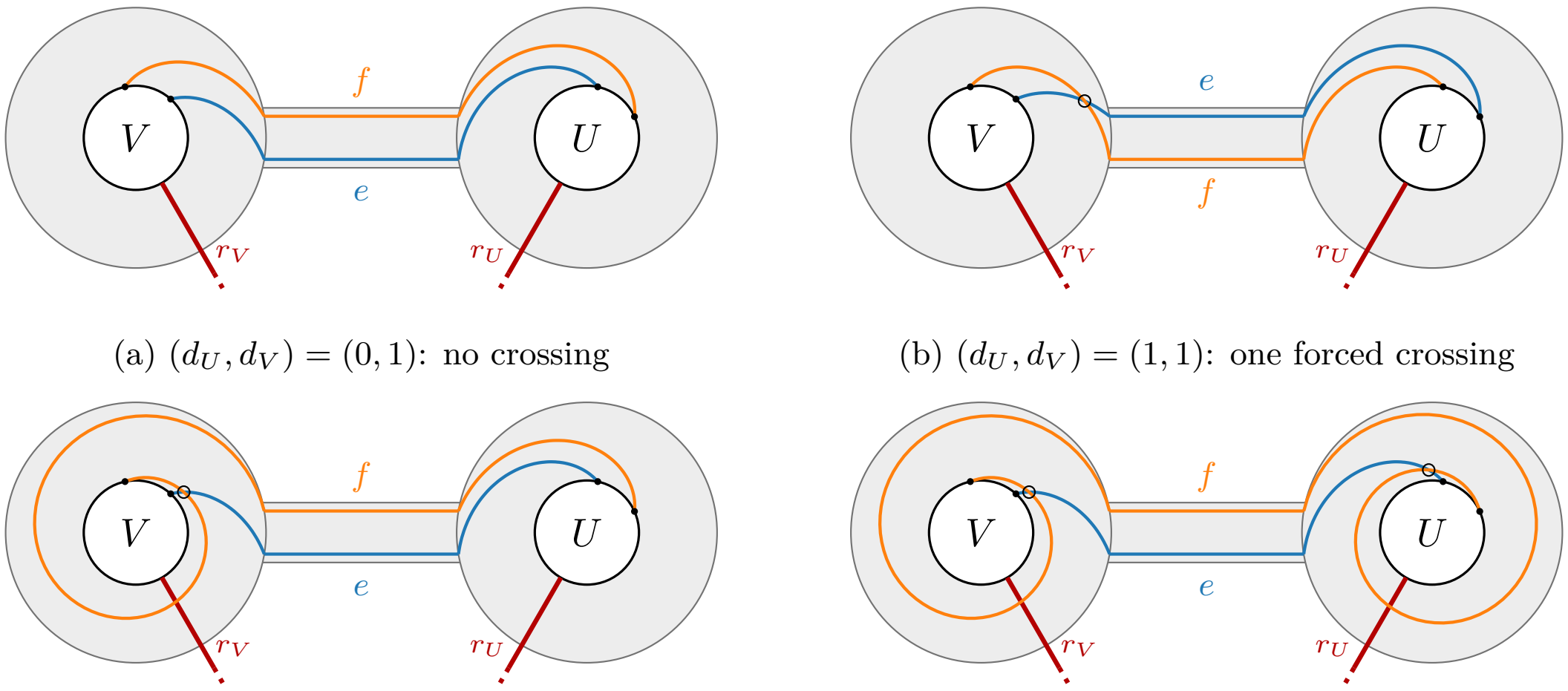
\begin{figure}[htbp]
  \centering
  \newcommand{\tripodLeftHole}{V}
  \newcommand{\tripodRightHole}{U}
  \begin{tikzpicture}[scale=.58]
\providecommand{\tripodLeftHole}{X}
\providecommand{\tripodRightHole}{Y}
\fill[black!7] (1.946,0.460)--(4.982,0.460)--(4.982,-0.460)--(1.946,-0.460)--cycle;
\draw[black!55] (1.946,0.460)--(4.982,0.460) (1.946,-0.460)--(4.982,-0.460);
\fill[black!7] (0.000,0.000) circle (2.000);
\draw[black!55] (0.000,0.000) circle (2.000);
\filldraw[fill=white,semithick] (0.000,0.000) circle (0.800);
\node at (0.000,0.000) {$\tripodLeftHole$};
\draw[red!70!black,very thick] (0.400,-0.693)--(1.200,-2.078);
\draw[red!70!black,very thick,dotted] (1.200,-2.078)--(1.375,-2.382);
\fill[black!7] (6.928,0.000) circle (2.000);
\draw[black!55] (6.928,0.000) circle (2.000);
\filldraw[fill=white,semithick] (6.928,0.000) circle (0.800);
\node at (6.928,0.000) {$\tripodRightHole$};
\draw[red!70!black,very thick] (6.528,-0.693)--(5.728,-2.078);
\draw[red!70!black,very thick,dotted] (5.728,-2.078)--(5.553,-2.382);
\draw[color={rgb,1:red,0.12;green,0.47;blue,0.71},thick,line join=round] plot coordinates {(0.535,0.595) (0.551,0.598) (0.567,0.602) (0.583,0.605) (0.599,0.608) (0.615,0.611) (0.631,0.613) (0.648,0.615) (0.664,0.617) (0.681,0.619) (0.698,0.620) (0.715,0.621) (0.732,0.621) (0.749,0.622) (0.766,0.622) (0.784,0.621) (0.801,0.621) (0.818,0.620) (0.836,0.619) (0.854,0.617) (0.871,0.615) (0.889,0.613) (0.907,0.610) (0.925,0.608) (0.943,0.604) (0.961,0.601) (0.979,0.597) (0.997,0.593) (1.015,0.588) (1.033,0.584) (1.051,0.579) (1.069,0.573) (1.088,0.567) (1.106,0.561) (1.124,0.555) (1.142,0.548) (1.160,0.541) (1.178,0.533) (1.196,0.525) (1.214,0.517) (1.232,0.509) (1.250,0.500) (1.268,0.491) (1.286,0.481) (1.304,0.471) (1.322,0.461) (1.340,0.451) (1.357,0.440) (1.375,0.429) (1.392,0.417) (1.410,0.405) (1.427,0.393) (1.444,0.380) (1.461,0.368) (1.478,0.354) (1.495,0.341) (1.512,0.327) (1.528,0.313) (1.545,0.298) (1.561,0.283) (1.577,0.268) (1.593,0.253) (1.609,0.237) (1.625,0.221) (1.641,0.204) (1.656,0.187) (1.671,0.170) (1.686,0.153) (1.701,0.135) (1.716,0.117) (1.731,0.098) (1.745,0.080) (1.759,0.061) (1.773,0.041) (1.787,0.022) (1.800,0.002) (1.813,-0.018) (1.826,-0.039) (1.839,-0.060) (1.852,-0.081) (1.864,-0.102) (1.876,-0.124) (1.888,-0.146) (1.899,-0.168) (1.911,-0.191) (1.922,-0.213) (1.932,-0.236) (1.943,-0.260) (1.953,-0.283) (1.963,-0.307) (1.972,-0.331)};
\draw[color={rgb,1:red,0.12;green,0.47;blue,0.71},thick,line join=round] plot coordinates {(7.095,0.783) (7.080,0.799) (7.065,0.815) (7.049,0.831) (7.033,0.847) (7.016,0.862) (6.998,0.877) (6.980,0.892) (6.961,0.906) (6.942,0.920) (6.922,0.933) (6.901,0.946) (6.880,0.959) (6.858,0.971) (6.836,0.982) (6.813,0.993) (6.790,1.004) (6.766,1.014) (6.742,1.023) (6.717,1.032) (6.692,1.040) (6.666,1.048) (6.640,1.055) (6.614,1.061) (6.587,1.067) (6.560,1.072) (6.532,1.076) (6.504,1.080) (6.475,1.082) (6.447,1.085) (6.418,1.086) (6.388,1.087) (6.359,1.087) (6.329,1.086) (6.299,1.084) (6.269,1.081) (6.238,1.078) (6.208,1.074) (6.177,1.069) (6.146,1.063) (6.115,1.057) (6.084,1.049) (6.053,1.041) (6.022,1.032) (5.991,1.022) (5.960,1.011) (5.929,0.999) (5.898,0.987) (5.867,0.973) (5.836,0.959) (5.805,0.943) (5.775,0.927) (5.744,0.910) (5.714,0.892) (5.684,0.874) (5.655,0.854) (5.625,0.833) (5.596,0.812) (5.567,0.790) (5.539,0.766) (5.511,0.742) (5.483,0.717) (5.456,0.692) (5.429,0.665) (5.403,0.638) (5.377,0.609) (5.352,0.580) (5.327,0.550) (5.303,0.520) (5.279,0.488) (5.256,0.456) (5.234,0.423) (5.212,0.389) (5.191,0.355) (5.170,0.319) (5.151,0.283) (5.132,0.247) (5.114,0.209) (5.096,0.171) (5.080,0.132) (5.064,0.093) (5.049,0.053) (5.035,0.013) (5.022,-0.029) (5.009,-0.070) (4.998,-0.112) (4.988,-0.155) (4.978,-0.199) (4.970,-0.242) (4.962,-0.287) (4.956,-0.331)};
\draw[color={rgb,1:red,0.12;green,0.47;blue,0.71},thick] (1.972,-0.331)--(4.956,-0.331);
\draw[color={rgb,1:red,1.0;green,0.5;blue,0.05},thick,line join=round] plot coordinates {(-0.166,0.783) (-0.155,0.798) (-0.143,0.814) (-0.130,0.830) (-0.117,0.845) (-0.104,0.860) (-0.089,0.875) (-0.075,0.890) (-0.060,0.905) (-0.044,0.919) (-0.028,0.933) (-0.012,0.947) (0.006,0.960) (0.023,0.973) (0.041,0.986) (0.060,0.998) (0.078,1.010) (0.098,1.022) (0.118,1.033) (0.138,1.044) (0.159,1.055) (0.180,1.065) (0.201,1.075) (0.223,1.084) (0.245,1.093) (0.268,1.101) (0.291,1.109) (0.315,1.117) (0.338,1.123) (0.363,1.130) (0.387,1.136) (0.412,1.141) (0.437,1.146) (0.463,1.150) (0.488,1.154) (0.514,1.158) (0.541,1.160) (0.567,1.162) (0.594,1.164) (0.621,1.165) (0.648,1.165) (0.676,1.165) (0.704,1.164) (0.731,1.162) (0.759,1.160) (0.788,1.157) (0.816,1.154) (0.844,1.150) (0.873,1.145) (0.902,1.140) (0.930,1.134) (0.959,1.127) (0.988,1.120) (1.017,1.112) (1.046,1.103) (1.075,1.093) (1.104,1.083) (1.133,1.073) (1.162,1.061) (1.191,1.049) (1.219,1.036) (1.248,1.022) (1.277,1.008) (1.305,0.993) (1.333,0.978) (1.362,0.961) (1.390,0.944) (1.418,0.926) (1.445,0.908) (1.473,0.889) (1.500,0.869) (1.527,0.848) (1.554,0.827) (1.580,0.805) (1.606,0.782) (1.632,0.759) (1.658,0.735) (1.683,0.710) (1.708,0.685) (1.732,0.659) (1.756,0.633) (1.780,0.605) (1.803,0.577) (1.826,0.549) (1.848,0.519) (1.870,0.490) (1.892,0.459) (1.913,0.428) (1.933,0.396) (1.953,0.364) (1.972,0.331)};
\draw[color={rgb,1:red,1.0;green,0.5;blue,0.05},thick,line join=round] plot coordinates {(7.659,0.325) (7.662,0.352) (7.663,0.379) (7.664,0.406) (7.663,0.433) (7.662,0.461) (7.660,0.489) (7.656,0.517) (7.652,0.546) (7.647,0.575) (7.640,0.603) (7.633,0.632) (7.624,0.661) (7.615,0.690) (7.604,0.719) (7.592,0.748) (7.579,0.777) (7.565,0.805) (7.550,0.834) (7.534,0.862) (7.516,0.890) (7.498,0.918) (7.478,0.945) (7.457,0.972) (7.436,0.998) (7.413,1.025) (7.389,1.050) (7.364,1.075) (7.338,1.100) (7.311,1.123) (7.283,1.146) (7.253,1.169) (7.223,1.191) (7.192,1.212) (7.160,1.232) (7.127,1.251) (7.093,1.269) (7.059,1.287) (7.023,1.303) (6.986,1.319) (6.949,1.333) (6.911,1.347) (6.872,1.359) (6.833,1.370) (6.793,1.380) (6.752,1.389) (6.710,1.396) (6.668,1.403) (6.626,1.408) (6.583,1.412) (6.539,1.414) (6.496,1.415) (6.451,1.415) (6.407,1.414) (6.362,1.411) (6.317,1.406) (6.271,1.400) (6.226,1.393) (6.180,1.384) (6.134,1.374) (6.089,1.362) (6.043,1.349) (5.998,1.334) (5.952,1.318) (5.907,1.300) (5.862,1.281) (5.817,1.260) (5.773,1.238) (5.728,1.214) (5.685,1.188) (5.642,1.162) (5.599,1.133) (5.557,1.103) (5.516,1.072) (5.475,1.039) (5.435,1.005) (5.396,0.969) (5.357,0.932) (5.320,0.894) (5.283,0.854) (5.248,0.813) (5.213,0.770) (5.180,0.726) (5.147,0.681) (5.116,0.634) (5.086,0.587) (5.057,0.538) (5.030,0.488) (5.004,0.437) (4.979,0.385) (4.956,0.331)};
\draw[color={rgb,1:red,1.0;green,0.5;blue,0.05},thick] (1.972,0.331)--(4.956,0.331);
\fill (0.535,0.595) circle (1.5pt);
\fill (7.095,0.783) circle (1.5pt);
\fill (-0.166,0.783) circle (1.5pt);
\fill (7.659,0.325) circle (1.5pt);
\node[font=\footnotesize] at (3.464,-3.35) {(a) $(d_{\tripodRightHole},d_{\tripodLeftHole})=(0,1)$: no crossing};
\node[font=\footnotesize,color={rgb,1:red,0.12;green,0.47;blue,0.71}] at (3.464,-0.850) {$e$};
\node[font=\footnotesize,color={rgb,1:red,1.0;green,0.5;blue,0.05}] at (3.464,0.850) {$f$};
\node[font=\scriptsize,red!70!black] at (1.514,-1.782) {$r_{\tripodLeftHole}$};
\node[font=\scriptsize,red!70!black] at (5.414,-1.782) {$r_{\tripodRightHole}$};
\end{tikzpicture}\hfill\begin{tikzpicture}[scale=.58]
\providecommand{\tripodLeftHole}{X}
\providecommand{\tripodRightHole}{Y}
\fill[black!7] (1.946,0.460)--(4.982,0.460)--(4.982,-0.460)--(1.946,-0.460)--cycle;
\draw[black!55] (1.946,0.460)--(4.982,0.460) (1.946,-0.460)--(4.982,-0.460);
\fill[black!7] (0.000,0.000) circle (2.000);
\draw[black!55] (0.000,0.000) circle (2.000);
\filldraw[fill=white,semithick] (0.000,0.000) circle (0.800);
\node at (0.000,0.000) {$\tripodLeftHole$};
\draw[red!70!black,very thick] (0.400,-0.693)--(1.200,-2.078);
\draw[red!70!black,very thick,dotted] (1.200,-2.078)--(1.375,-2.382);
\fill[black!7] (6.928,0.000) circle (2.000);
\draw[black!55] (6.928,0.000) circle (2.000);
\filldraw[fill=white,semithick] (6.928,0.000) circle (0.800);
\node at (6.928,0.000) {$\tripodRightHole$};
\draw[red!70!black,very thick] (6.528,-0.693)--(5.728,-2.078);
\draw[red!70!black,very thick,dotted] (5.728,-2.078)--(5.553,-2.382);
\draw[color={rgb,1:red,0.12;green,0.47;blue,0.71},thick,line join=round] plot coordinates {(0.535,0.595) (0.549,0.600) (0.562,0.606) (0.576,0.612) (0.590,0.617) (0.604,0.622) (0.618,0.627) (0.632,0.632) (0.646,0.636) (0.660,0.641) (0.674,0.645) (0.689,0.649) (0.704,0.653) (0.718,0.657) (0.733,0.660) (0.748,0.664) (0.763,0.667) (0.778,0.670) (0.793,0.673) (0.808,0.675) (0.824,0.678) (0.839,0.680) (0.855,0.682) (0.870,0.684) (0.886,0.686) (0.901,0.687) (0.917,0.688) (0.933,0.689) (0.949,0.690) (0.965,0.691) (0.981,0.691) (0.997,0.692) (1.013,0.692) (1.029,0.692) (1.046,0.691) (1.062,0.691) (1.078,0.690) (1.095,0.689) (1.111,0.688) (1.128,0.686) (1.144,0.685) (1.161,0.683) (1.177,0.681) (1.194,0.679) (1.211,0.676) (1.227,0.674) (1.244,0.671) (1.261,0.668) (1.277,0.665) (1.294,0.661) (1.311,0.657) (1.328,0.653) (1.345,0.649) (1.362,0.645) (1.378,0.640) (1.395,0.636) (1.412,0.631) (1.429,0.625) (1.446,0.620) (1.463,0.614) (1.480,0.609) (1.497,0.602) (1.513,0.596) (1.530,0.590) (1.547,0.583) (1.564,0.576) (1.581,0.569) (1.598,0.561) (1.614,0.554) (1.631,0.546) (1.648,0.538) (1.664,0.530) (1.681,0.521) (1.698,0.512) (1.714,0.504) (1.731,0.494) (1.747,0.485) (1.764,0.476) (1.780,0.466) (1.796,0.456) (1.813,0.445) (1.829,0.435) (1.845,0.424) (1.861,0.413) (1.877,0.402) (1.893,0.391) (1.909,0.380) (1.925,0.368) (1.941,0.356) (1.957,0.344) (1.972,0.331)};
\draw[color={rgb,1:red,0.12;green,0.47;blue,0.71},thick,line join=round] plot coordinates {(7.659,0.325) (7.662,0.352) (7.663,0.379) (7.664,0.406) (7.663,0.433) (7.662,0.461) (7.660,0.489) (7.656,0.517) (7.652,0.546) (7.647,0.575) (7.640,0.603) (7.633,0.632) (7.624,0.661) (7.615,0.690) (7.604,0.719) (7.592,0.748) (7.579,0.777) (7.565,0.805) (7.550,0.834) (7.534,0.862) (7.516,0.890) (7.498,0.918) (7.478,0.945) (7.457,0.972) (7.436,0.998) (7.413,1.025) (7.389,1.050) (7.364,1.075) (7.338,1.100) (7.311,1.123) (7.283,1.146) (7.253,1.169) (7.223,1.191) (7.192,1.212) (7.160,1.232) (7.127,1.251) (7.093,1.269) (7.059,1.287) (7.023,1.303) (6.986,1.319) (6.949,1.333) (6.911,1.347) (6.872,1.359) (6.833,1.370) (6.793,1.380) (6.752,1.389) (6.710,1.396) (6.668,1.403) (6.626,1.408) (6.583,1.412) (6.539,1.414) (6.496,1.415) (6.451,1.415) (6.407,1.414) (6.362,1.411) (6.317,1.406) (6.271,1.400) (6.226,1.393) (6.180,1.384) (6.134,1.374) (6.089,1.362) (6.043,1.349) (5.998,1.334) (5.952,1.318) (5.907,1.300) (5.862,1.281) (5.817,1.260) (5.773,1.238) (5.728,1.214) (5.685,1.188) (5.642,1.162) (5.599,1.133) (5.557,1.103) (5.516,1.072) (5.475,1.039) (5.435,1.005) (5.396,0.969) (5.357,0.932) (5.320,0.894) (5.283,0.854) (5.248,0.813) (5.213,0.770) (5.180,0.726) (5.147,0.681) (5.116,0.634) (5.086,0.587) (5.057,0.538) (5.030,0.488) (5.004,0.437) (4.979,0.385) (4.956,0.331)};
\draw[color={rgb,1:red,0.12;green,0.47;blue,0.71},thick] (1.972,0.331)--(4.956,0.331);
\draw[color={rgb,1:red,1.0;green,0.5;blue,0.05},thick,line join=round] plot coordinates {(-0.166,0.783) (-0.152,0.799) (-0.137,0.815) (-0.121,0.831) (-0.105,0.847) (-0.088,0.862) (-0.070,0.877) (-0.052,0.892) (-0.033,0.906) (-0.014,0.920) (0.006,0.933) (0.027,0.946) (0.048,0.959) (0.070,0.971) (0.092,0.982) (0.115,0.993) (0.138,1.004) (0.162,1.014) (0.186,1.023) (0.211,1.032) (0.236,1.040) (0.262,1.048) (0.288,1.055) (0.314,1.061) (0.341,1.067) (0.369,1.072) (0.396,1.076) (0.424,1.080) (0.453,1.082) (0.481,1.085) (0.511,1.086) (0.540,1.087) (0.569,1.087) (0.599,1.086) (0.629,1.084) (0.659,1.081) (0.690,1.078) (0.720,1.074) (0.751,1.069) (0.782,1.063) (0.813,1.057) (0.844,1.049) (0.875,1.041) (0.906,1.032) (0.937,1.022) (0.968,1.011) (0.999,0.999) (1.030,0.987) (1.061,0.973) (1.092,0.959) (1.123,0.943) (1.153,0.927) (1.184,0.910) (1.214,0.892) (1.244,0.874) (1.274,0.854) (1.303,0.833) (1.332,0.812) (1.361,0.790) (1.389,0.766) (1.417,0.742) (1.445,0.717) (1.472,0.692) (1.499,0.665) (1.525,0.638) (1.551,0.609) (1.577,0.580) (1.601,0.550) (1.626,0.520) (1.649,0.488) (1.672,0.456) (1.695,0.423) (1.716,0.389) (1.738,0.355) (1.758,0.319) (1.778,0.283) (1.796,0.247) (1.815,0.209) (1.832,0.171) (1.849,0.132) (1.864,0.093) (1.879,0.053) (1.893,0.013) (1.906,-0.029) (1.919,-0.070) (1.930,-0.112) (1.940,-0.155) (1.950,-0.199) (1.958,-0.242) (1.966,-0.287) (1.972,-0.331)};
\draw[color={rgb,1:red,1.0;green,0.5;blue,0.05},thick,line join=round] plot coordinates {(7.095,0.783) (7.080,0.799) (7.065,0.815) (7.049,0.831) (7.033,0.847) (7.016,0.862) (6.998,0.877) (6.980,0.892) (6.961,0.906) (6.942,0.920) (6.922,0.933) (6.901,0.946) (6.880,0.959) (6.858,0.971) (6.836,0.982) (6.813,0.993) (6.790,1.004) (6.766,1.014) (6.742,1.023) (6.717,1.032) (6.692,1.040) (6.666,1.048) (6.640,1.055) (6.614,1.061) (6.587,1.067) (6.560,1.072) (6.532,1.076) (6.504,1.080) (6.475,1.082) (6.447,1.085) (6.418,1.086) (6.388,1.087) (6.359,1.087) (6.329,1.086) (6.299,1.084) (6.269,1.081) (6.238,1.078) (6.208,1.074) (6.177,1.069) (6.146,1.063) (6.115,1.057) (6.084,1.049) (6.053,1.041) (6.022,1.032) (5.991,1.022) (5.960,1.011) (5.929,0.999) (5.898,0.987) (5.867,0.973) (5.836,0.959) (5.805,0.943) (5.775,0.927) (5.744,0.910) (5.714,0.892) (5.684,0.874) (5.655,0.854) (5.625,0.833) (5.596,0.812) (5.567,0.790) (5.539,0.766) (5.511,0.742) (5.483,0.717) (5.456,0.692) (5.429,0.665) (5.403,0.638) (5.377,0.609) (5.352,0.580) (5.327,0.550) (5.303,0.520) (5.279,0.488) (5.256,0.456) (5.234,0.423) (5.212,0.389) (5.191,0.355) (5.170,0.319) (5.151,0.283) (5.132,0.247) (5.114,0.209) (5.096,0.171) (5.080,0.132) (5.064,0.093) (5.049,0.053) (5.035,0.013) (5.022,-0.029) (5.009,-0.070) (4.998,-0.112) (4.988,-0.155) (4.978,-0.199) (4.970,-0.242) (4.962,-0.287) (4.956,-0.331)};
\draw[color={rgb,1:red,1.0;green,0.5;blue,0.05},thick] (1.972,-0.331)--(4.956,-0.331);
\draw[black,thin] (1.589,0.565) circle (2.6pt);
\fill (0.535,0.595) circle (1.5pt);
\fill (7.659,0.325) circle (1.5pt);
\fill (-0.166,0.783) circle (1.5pt);
\fill (7.095,0.783) circle (1.5pt);
\node[font=\footnotesize] at (3.464,-3.35) {(b) $(d_{\tripodRightHole},d_{\tripodLeftHole})=(1,1)$: one forced crossing};
\node[font=\footnotesize,color={rgb,1:red,0.12;green,0.47;blue,0.71}] at (3.464,0.850) {$e$};
\node[font=\footnotesize,color={rgb,1:red,1.0;green,0.5;blue,0.05}] at (3.464,-0.850) {$f$};
\node[font=\scriptsize,red!70!black] at (1.514,-1.782) {$r_{\tripodLeftHole}$};
\node[font=\scriptsize,red!70!black] at (5.414,-1.782) {$r_{\tripodRightHole}$};
\end{tikzpicture}

  \smallskip
  \begin{tikzpicture}[scale=.58]
\providecommand{\tripodLeftHole}{X}
\providecommand{\tripodRightHole}{Y}
\fill[black!7] (1.946,0.460)--(4.982,0.460)--(4.982,-0.460)--(1.946,-0.460)--cycle;
\draw[black!55] (1.946,0.460)--(4.982,0.460) (1.946,-0.460)--(4.982,-0.460);
\fill[black!7] (0.000,0.000) circle (2.000);
\draw[black!55] (0.000,0.000) circle (2.000);
\filldraw[fill=white,semithick] (0.000,0.000) circle (0.800);
\node at (0.000,0.000) {$\tripodLeftHole$};
\draw[red!70!black,very thick] (0.400,-0.693)--(1.200,-2.078);
\draw[red!70!black,very thick,dotted] (1.200,-2.078)--(1.375,-2.382);
\fill[black!7] (6.928,0.000) circle (2.000);
\draw[black!55] (6.928,0.000) circle (2.000);
\filldraw[fill=white,semithick] (6.928,0.000) circle (0.800);
\node at (6.928,0.000) {$\tripodRightHole$};
\draw[red!70!black,very thick] (6.528,-0.693)--(5.728,-2.078);
\draw[red!70!black,very thick,dotted] (5.728,-2.078)--(5.553,-2.382);
\draw[color={rgb,1:red,0.12;green,0.47;blue,0.71},thick,line join=round] plot coordinates {(0.535,0.595) (0.551,0.598) (0.567,0.602) (0.583,0.605) (0.599,0.608) (0.615,0.611) (0.631,0.613) (0.648,0.615) (0.664,0.617) (0.681,0.619) (0.698,0.620) (0.715,0.621) (0.732,0.621) (0.749,0.622) (0.766,0.622) (0.784,0.621) (0.801,0.621) (0.818,0.620) (0.836,0.619) (0.854,0.617) (0.871,0.615) (0.889,0.613) (0.907,0.610) (0.925,0.608) (0.943,0.604) (0.961,0.601) (0.979,0.597) (0.997,0.593) (1.015,0.588) (1.033,0.584) (1.051,0.579) (1.069,0.573) (1.088,0.567) (1.106,0.561) (1.124,0.555) (1.142,0.548) (1.160,0.541) (1.178,0.533) (1.196,0.525) (1.214,0.517) (1.232,0.509) (1.250,0.500) (1.268,0.491) (1.286,0.481) (1.304,0.471) (1.322,0.461) (1.340,0.451) (1.357,0.440) (1.375,0.429) (1.392,0.417) (1.410,0.405) (1.427,0.393) (1.444,0.380) (1.461,0.368) (1.478,0.354) (1.495,0.341) (1.512,0.327) (1.528,0.313) (1.545,0.298) (1.561,0.283) (1.577,0.268) (1.593,0.253) (1.609,0.237) (1.625,0.221) (1.641,0.204) (1.656,0.187) (1.671,0.170) (1.686,0.153) (1.701,0.135) (1.716,0.117) (1.731,0.098) (1.745,0.080) (1.759,0.061) (1.773,0.041) (1.787,0.022) (1.800,0.002) (1.813,-0.018) (1.826,-0.039) (1.839,-0.060) (1.852,-0.081) (1.864,-0.102) (1.876,-0.124) (1.888,-0.146) (1.899,-0.168) (1.911,-0.191) (1.922,-0.213) (1.932,-0.236) (1.943,-0.260) (1.953,-0.283) (1.963,-0.307) (1.972,-0.331)};
\draw[color={rgb,1:red,0.12;green,0.47;blue,0.71},thick,line join=round] plot coordinates {(7.095,0.783) (7.080,0.799) (7.065,0.815) (7.049,0.831) (7.033,0.847) (7.016,0.862) (6.998,0.877) (6.980,0.892) (6.961,0.906) (6.942,0.920) (6.922,0.933) (6.901,0.946) (6.880,0.959) (6.858,0.971) (6.836,0.982) (6.813,0.993) (6.790,1.004) (6.766,1.014) (6.742,1.023) (6.717,1.032) (6.692,1.040) (6.666,1.048) (6.640,1.055) (6.614,1.061) (6.587,1.067) (6.560,1.072) (6.532,1.076) (6.504,1.080) (6.475,1.082) (6.447,1.085) (6.418,1.086) (6.388,1.087) (6.359,1.087) (6.329,1.086) (6.299,1.084) (6.269,1.081) (6.238,1.078) (6.208,1.074) (6.177,1.069) (6.146,1.063) (6.115,1.057) (6.084,1.049) (6.053,1.041) (6.022,1.032) (5.991,1.022) (5.960,1.011) (5.929,0.999) (5.898,0.987) (5.867,0.973) (5.836,0.959) (5.805,0.943) (5.775,0.927) (5.744,0.910) (5.714,0.892) (5.684,0.874) (5.655,0.854) (5.625,0.833) (5.596,0.812) (5.567,0.790) (5.539,0.766) (5.511,0.742) (5.483,0.717) (5.456,0.692) (5.429,0.665) (5.403,0.638) (5.377,0.609) (5.352,0.580) (5.327,0.550) (5.303,0.520) (5.279,0.488) (5.256,0.456) (5.234,0.423) (5.212,0.389) (5.191,0.355) (5.170,0.319) (5.151,0.283) (5.132,0.247) (5.114,0.209) (5.096,0.171) (5.080,0.132) (5.064,0.093) (5.049,0.053) (5.035,0.013) (5.022,-0.029) (5.009,-0.070) (4.998,-0.112) (4.988,-0.155) (4.978,-0.199) (4.970,-0.242) (4.962,-0.287) (4.956,-0.331)};
\draw[color={rgb,1:red,0.12;green,0.47;blue,0.71},thick] (1.972,-0.331)--(4.956,-0.331);
\draw[color={rgb,1:red,1.0;green,0.5;blue,0.05},thick,line join=round] plot coordinates {(-0.166,0.783) (-0.099,0.807) (-0.028,0.826) (0.045,0.839) (0.120,0.845) (0.197,0.844) (0.274,0.836) (0.352,0.821) (0.429,0.799) (0.504,0.769) (0.578,0.733) (0.649,0.689) (0.717,0.638) (0.781,0.581) (0.840,0.517) (0.894,0.448) (0.942,0.372) (0.984,0.292) (1.019,0.207) (1.047,0.119) (1.066,0.027) (1.078,-0.067) (1.081,-0.164) (1.075,-0.261) (1.061,-0.358) (1.038,-0.455) (1.006,-0.551) (0.965,-0.644) (0.915,-0.735) (0.857,-0.821) (0.790,-0.903) (0.716,-0.980) (0.634,-1.050) (0.545,-1.114) (0.451,-1.170) (0.350,-1.217) (0.245,-1.256) (0.135,-1.286) (0.022,-1.306) (-0.094,-1.317) (-0.211,-1.317) (-0.329,-1.306) (-0.446,-1.285) (-0.563,-1.253) (-0.677,-1.210) (-0.788,-1.157) (-0.894,-1.094) (-0.996,-1.021) (-1.092,-0.939) (-1.181,-0.847) (-1.262,-0.747) (-1.335,-0.640) (-1.398,-0.525) (-1.452,-0.404) (-1.494,-0.278) (-1.526,-0.147) (-1.547,-0.013) (-1.555,0.124) (-1.551,0.262) (-1.535,0.400) (-1.507,0.538) (-1.466,0.673) (-1.413,0.806) (-1.348,0.934) (-1.271,1.057) (-1.183,1.174) (-1.084,1.283) (-0.975,1.384) (-0.857,1.476) (-0.730,1.557) (-0.595,1.628) (-0.454,1.687) (-0.306,1.733) (-0.155,1.767) (0.001,1.787) (0.159,1.793) (0.318,1.785) (0.476,1.764) (0.634,1.728) (0.788,1.677) (0.939,1.613) (1.084,1.536) (1.223,1.445) (1.355,1.342) (1.477,1.226) (1.590,1.100) (1.692,0.963) (1.782,0.816) (1.859,0.662) (1.923,0.499) (1.972,0.331)};
\draw[color={rgb,1:red,1.0;green,0.5;blue,0.05},thick,line join=round] plot coordinates {(7.659,0.325) (7.662,0.352) (7.663,0.379) (7.664,0.406) (7.663,0.433) (7.662,0.461) (7.660,0.489) (7.656,0.517) (7.652,0.546) (7.647,0.575) (7.640,0.603) (7.633,0.632) (7.624,0.661) (7.615,0.690) (7.604,0.719) (7.592,0.748) (7.579,0.777) (7.565,0.805) (7.550,0.834) (7.534,0.862) (7.516,0.890) (7.498,0.918) (7.478,0.945) (7.457,0.972) (7.436,0.998) (7.413,1.025) (7.389,1.050) (7.364,1.075) (7.338,1.100) (7.311,1.123) (7.283,1.146) (7.253,1.169) (7.223,1.191) (7.192,1.212) (7.160,1.232) (7.127,1.251) (7.093,1.269) (7.059,1.287) (7.023,1.303) (6.986,1.319) (6.949,1.333) (6.911,1.347) (6.872,1.359) (6.833,1.370) (6.793,1.380) (6.752,1.389) (6.710,1.396) (6.668,1.403) (6.626,1.408) (6.583,1.412) (6.539,1.414) (6.496,1.415) (6.451,1.415) (6.407,1.414) (6.362,1.411) (6.317,1.406) (6.271,1.400) (6.226,1.393) (6.180,1.384) (6.134,1.374) (6.089,1.362) (6.043,1.349) (5.998,1.334) (5.952,1.318) (5.907,1.300) (5.862,1.281) (5.817,1.260) (5.773,1.238) (5.728,1.214) (5.685,1.188) (5.642,1.162) (5.599,1.133) (5.557,1.103) (5.516,1.072) (5.475,1.039) (5.435,1.005) (5.396,0.969) (5.357,0.932) (5.320,0.894) (5.283,0.854) (5.248,0.813) (5.213,0.770) (5.180,0.726) (5.147,0.681) (5.116,0.634) (5.086,0.587) (5.057,0.538) (5.030,0.488) (5.004,0.437) (4.979,0.385) (4.956,0.331)};
\draw[color={rgb,1:red,1.0;green,0.5;blue,0.05},thick] (1.972,0.331)--(4.956,0.331);
\draw[black,thin] (0.736,0.621) circle (2.6pt);
\fill (0.535,0.595) circle (1.5pt);
\fill (7.095,0.783) circle (1.5pt);
\fill (-0.166,0.783) circle (1.5pt);
\fill (7.659,0.325) circle (1.5pt);
\node[font=\footnotesize] at (3.464,-3.35) {(c) $(d_{\tripodRightHole},d_{\tripodLeftHole})=(0,2)$: one crossing in $A_{\tripodLeftHole}$};
\node[font=\footnotesize,color={rgb,1:red,0.12;green,0.47;blue,0.71}] at (3.464,-0.850) {$e$};
\node[font=\footnotesize,color={rgb,1:red,1.0;green,0.5;blue,0.05}] at (3.464,0.850) {$f$};
\node[font=\scriptsize,red!70!black] at (1.514,-1.782) {$r_{\tripodLeftHole}$};
\node[font=\scriptsize,red!70!black] at (5.414,-1.782) {$r_{\tripodRightHole}$};
\end{tikzpicture}\hfill\begin{tikzpicture}[scale=.58]
\providecommand{\tripodLeftHole}{X}
\providecommand{\tripodRightHole}{Y}
\fill[black!7] (1.946,0.460)--(4.982,0.460)--(4.982,-0.460)--(1.946,-0.460)--cycle;
\draw[black!55] (1.946,0.460)--(4.982,0.460) (1.946,-0.460)--(4.982,-0.460);
\fill[black!7] (0.000,0.000) circle (2.000);
\draw[black!55] (0.000,0.000) circle (2.000);
\filldraw[fill=white,semithick] (0.000,0.000) circle (0.800);
\node at (0.000,0.000) {$\tripodLeftHole$};
\draw[red!70!black,very thick] (0.400,-0.693)--(1.200,-2.078);
\draw[red!70!black,very thick,dotted] (1.200,-2.078)--(1.375,-2.382);
\fill[black!7] (6.928,0.000) circle (2.000);
\draw[black!55] (6.928,0.000) circle (2.000);
\filldraw[fill=white,semithick] (6.928,0.000) circle (0.800);
\node at (6.928,0.000) {$\tripodRightHole$};
\draw[red!70!black,very thick] (6.528,-0.693)--(5.728,-2.078);
\draw[red!70!black,very thick,dotted] (5.728,-2.078)--(5.553,-2.382);
\draw[color={rgb,1:red,0.12;green,0.47;blue,0.71},thick,line join=round] plot coordinates {(0.535,0.595) (0.551,0.598) (0.567,0.602) (0.583,0.605) (0.599,0.608) (0.615,0.611) (0.631,0.613) (0.648,0.615) (0.664,0.617) (0.681,0.619) (0.698,0.620) (0.715,0.621) (0.732,0.621) (0.749,0.622) (0.766,0.622) (0.784,0.621) (0.801,0.621) (0.818,0.620) (0.836,0.619) (0.854,0.617) (0.871,0.615) (0.889,0.613) (0.907,0.610) (0.925,0.608) (0.943,0.604) (0.961,0.601) (0.979,0.597) (0.997,0.593) (1.015,0.588) (1.033,0.584) (1.051,0.579) (1.069,0.573) (1.088,0.567) (1.106,0.561) (1.124,0.555) (1.142,0.548) (1.160,0.541) (1.178,0.533) (1.196,0.525) (1.214,0.517) (1.232,0.509) (1.250,0.500) (1.268,0.491) (1.286,0.481) (1.304,0.471) (1.322,0.461) (1.340,0.451) (1.357,0.440) (1.375,0.429) (1.392,0.417) (1.410,0.405) (1.427,0.393) (1.444,0.380) (1.461,0.368) (1.478,0.354) (1.495,0.341) (1.512,0.327) (1.528,0.313) (1.545,0.298) (1.561,0.283) (1.577,0.268) (1.593,0.253) (1.609,0.237) (1.625,0.221) (1.641,0.204) (1.656,0.187) (1.671,0.170) (1.686,0.153) (1.701,0.135) (1.716,0.117) (1.731,0.098) (1.745,0.080) (1.759,0.061) (1.773,0.041) (1.787,0.022) (1.800,0.002) (1.813,-0.018) (1.826,-0.039) (1.839,-0.060) (1.852,-0.081) (1.864,-0.102) (1.876,-0.124) (1.888,-0.146) (1.899,-0.168) (1.911,-0.191) (1.922,-0.213) (1.932,-0.236) (1.943,-0.260) (1.953,-0.283) (1.963,-0.307) (1.972,-0.331)};
\draw[color={rgb,1:red,0.12;green,0.47;blue,0.71},thick,line join=round] plot coordinates {(7.095,0.783) (7.080,0.799) (7.065,0.815) (7.049,0.831) (7.033,0.847) (7.016,0.862) (6.998,0.877) (6.980,0.892) (6.961,0.906) (6.942,0.920) (6.922,0.933) (6.901,0.946) (6.880,0.959) (6.858,0.971) (6.836,0.982) (6.813,0.993) (6.790,1.004) (6.766,1.014) (6.742,1.023) (6.717,1.032) (6.692,1.040) (6.666,1.048) (6.640,1.055) (6.614,1.061) (6.587,1.067) (6.560,1.072) (6.532,1.076) (6.504,1.080) (6.475,1.082) (6.447,1.085) (6.418,1.086) (6.388,1.087) (6.359,1.087) (6.329,1.086) (6.299,1.084) (6.269,1.081) (6.238,1.078) (6.208,1.074) (6.177,1.069) (6.146,1.063) (6.115,1.057) (6.084,1.049) (6.053,1.041) (6.022,1.032) (5.991,1.022) (5.960,1.011) (5.929,0.999) (5.898,0.987) (5.867,0.973) (5.836,0.959) (5.805,0.943) (5.775,0.927) (5.744,0.910) (5.714,0.892) (5.684,0.874) (5.655,0.854) (5.625,0.833) (5.596,0.812) (5.567,0.790) (5.539,0.766) (5.511,0.742) (5.483,0.717) (5.456,0.692) (5.429,0.665) (5.403,0.638) (5.377,0.609) (5.352,0.580) (5.327,0.550) (5.303,0.520) (5.279,0.488) (5.256,0.456) (5.234,0.423) (5.212,0.389) (5.191,0.355) (5.170,0.319) (5.151,0.283) (5.132,0.247) (5.114,0.209) (5.096,0.171) (5.080,0.132) (5.064,0.093) (5.049,0.053) (5.035,0.013) (5.022,-0.029) (5.009,-0.070) (4.998,-0.112) (4.988,-0.155) (4.978,-0.199) (4.970,-0.242) (4.962,-0.287) (4.956,-0.331)};
\draw[color={rgb,1:red,0.12;green,0.47;blue,0.71},thick] (1.972,-0.331)--(4.956,-0.331);
\draw[color={rgb,1:red,1.0;green,0.5;blue,0.05},thick,line join=round] plot coordinates {(-0.166,0.783) (-0.099,0.807) (-0.028,0.826) (0.045,0.839) (0.120,0.845) (0.197,0.844) (0.274,0.836) (0.352,0.821) (0.429,0.799) (0.504,0.769) (0.578,0.733) (0.649,0.689) (0.717,0.638) (0.781,0.581) (0.840,0.517) (0.894,0.448) (0.942,0.372) (0.984,0.292) (1.019,0.207) (1.047,0.119) (1.066,0.027) (1.078,-0.067) (1.081,-0.164) (1.075,-0.261) (1.061,-0.358) (1.038,-0.455) (1.006,-0.551) (0.965,-0.644) (0.915,-0.735) (0.857,-0.821) (0.790,-0.903) (0.716,-0.980) (0.634,-1.050) (0.545,-1.114) (0.451,-1.170) (0.350,-1.217) (0.245,-1.256) (0.135,-1.286) (0.022,-1.306) (-0.094,-1.317) (-0.211,-1.317) (-0.329,-1.306) (-0.446,-1.285) (-0.563,-1.253) (-0.677,-1.210) (-0.788,-1.157) (-0.894,-1.094) (-0.996,-1.021) (-1.092,-0.939) (-1.181,-0.847) (-1.262,-0.747) (-1.335,-0.640) (-1.398,-0.525) (-1.452,-0.404) (-1.494,-0.278) (-1.526,-0.147) (-1.547,-0.013) (-1.555,0.124) (-1.551,0.262) (-1.535,0.400) (-1.507,0.538) (-1.466,0.673) (-1.413,0.806) (-1.348,0.934) (-1.271,1.057) (-1.183,1.174) (-1.084,1.283) (-0.975,1.384) (-0.857,1.476) (-0.730,1.557) (-0.595,1.628) (-0.454,1.687) (-0.306,1.733) (-0.155,1.767) (0.001,1.787) (0.159,1.793) (0.318,1.785) (0.476,1.764) (0.634,1.728) (0.788,1.677) (0.939,1.613) (1.084,1.536) (1.223,1.445) (1.355,1.342) (1.477,1.226) (1.590,1.100) (1.692,0.963) (1.782,0.816) (1.859,0.662) (1.923,0.499) (1.972,0.331)};
\draw[color={rgb,1:red,1.0;green,0.5;blue,0.05},thick,line join=round] plot coordinates {(7.659,0.325) (7.635,0.402) (7.603,0.477) (7.563,0.550) (7.515,0.619) (7.460,0.684) (7.398,0.744) (7.328,0.799) (7.253,0.847) (7.172,0.887) (7.086,0.920) (6.996,0.944) (6.903,0.960) (6.807,0.966) (6.710,0.962) (6.612,0.949) (6.515,0.925) (6.420,0.892) (6.327,0.849) (6.238,0.796) (6.154,0.734) (6.075,0.662) (6.003,0.583) (5.938,0.495) (5.882,0.400) (5.835,0.299) (5.798,0.193) (5.771,0.082) (5.755,-0.032) (5.751,-0.149) (5.758,-0.266) (5.777,-0.384) (5.808,-0.500) (5.851,-0.614) (5.906,-0.725) (5.972,-0.830) (6.049,-0.930) (6.136,-1.022) (6.233,-1.106) (6.339,-1.181) (6.452,-1.246) (6.573,-1.299) (6.700,-1.341) (6.832,-1.370) (6.967,-1.386) (7.104,-1.389) (7.243,-1.378) (7.381,-1.353) (7.517,-1.314) (7.649,-1.262) (7.777,-1.196) (7.899,-1.117) (8.014,-1.026) (8.120,-0.922) (8.216,-0.808) (8.301,-0.684) (8.373,-0.551) (8.433,-0.410) (8.479,-0.263) (8.511,-0.110) (8.528,0.046) (8.529,0.204) (8.514,0.363) (8.483,0.521) (8.437,0.677) (8.375,0.828) (8.297,0.973) (8.205,1.112) (8.099,1.241) (7.980,1.361) (7.849,1.469) (7.706,1.564) (7.554,1.645) (7.393,1.711) (7.225,1.762) (7.052,1.796) (6.875,1.813) (6.696,1.812) (6.516,1.793) (6.338,1.757) (6.163,1.703) (5.993,1.631) (5.830,1.542) (5.675,1.437) (5.531,1.317) (5.398,1.181) (5.278,1.033) (5.173,0.872) (5.083,0.700) (5.011,0.520) (4.956,0.331)};
\draw[color={rgb,1:red,1.0;green,0.5;blue,0.05},thick] (1.972,0.331)--(4.956,0.331);
\draw[black,thin] (0.736,0.621) circle (2.6pt);
\draw[black,thin] (6.875,0.961) circle (2.6pt);
\fill (0.535,0.595) circle (1.5pt);
\fill (7.095,0.783) circle (1.5pt);
\fill (-0.166,0.783) circle (1.5pt);
\fill (7.659,0.325) circle (1.5pt);
\node[font=\footnotesize] at (3.464,-3.35) {(d) $(d_{\tripodRightHole},d_{\tripodLeftHole})=(-1,2)$: two crossings};
\node[font=\footnotesize,color={rgb,1:red,0.12;green,0.47;blue,0.71}] at (3.464,-0.850) {$e$};
\node[font=\footnotesize,color={rgb,1:red,1.0;green,0.5;blue,0.05}] at (3.464,0.850) {$f$};
\node[font=\scriptsize,red!70!black] at (1.514,-1.782) {$r_{\tripodLeftHole}$};
\node[font=\scriptsize,red!70!black] at (5.414,-1.782) {$r_{\tripodRightHole}$};
\end{tikzpicture}
  \caption{Two $UV$-edges in~$\Gamma_\delta$. Their ports follow
    $\prec_U$ at the right-hand hole~$U$. Both shifts of~$e$ are zero.
    (a)~The edges do not cross.
    (b)~Both local costs are zero. Both ends prefer~$f$ before~$e$,
    forcing one crossing in~$A_V$.
    (c)~The preferred orders are compatible and $c_V(e,f)=1$
    accounts for the crossing.
    (d)~Here $\delta_U(f)=-1$ and $\delta_V(f)=1$. This
    pair crosses once at each end. Filling hole~$W$ allows the
    two crossings to cancel.}
  \label{tripod:fig:forced-crossing}
\end{figure}

\begin{proof}
  For a $UV$-edge~$e$ and a $VW$-edge~$f$, all crossings lie in~$A_V$.
  The shifts at~$V$ are the second entry of~$\delta(e)$ and the first
  of~$\delta(f)$. The attachment of~$T_{VW}$ precedes that of~$T_{UV}$
  clockwise from~$r_V$, so the port of~$f$ precedes the port of~$e$.

  The ports of two $UV$-edges follow $\prec_U$ at~$U$ and its reverse
  at~$V$, giving~\eqref{tripod:eq:same-tube-min} by the annulus formula.
  At either end~$H$, $f\prec_H e$ holds exactly when $d_H(e,f)\ge1$,
  so reversing the preferred order adds one crossing in~$A_H$.
  Both ends attain their local costs when their preferred orders are
  opposite. If both ends prefer the same clockwise order, we use the order according to $\prec_U$ at~$U$.
  The parallel segments then give the opposite order at~$V$, so the pair
  crosses $c_V(e,f)+1$ times in~$A_V$ (\cref{tripod:fig:forced-crossing}(b)).
  The two indicators are complementary, so both summands vanish together
  exactly in the two stated cases.
\end{proof}

\begin{lemma}[Edges joining different pairs of holes]
  \label{tripod:lem:noncrossing-different-tubes}
  Let $\Gamma$ be a drawing and let $\delta=\delta_\Gamma$. Let $e$ be a
  $UV$-edge and $f$ a $VW$-edge independent of~$e$. Orient both edges
  away from~$V$. Then $\crc_\delta(e,f)=|\scrc_\Gamma(e,f)|$.
  In particular, $e$ and~$f$ cross at least $\crc_\delta(e,f)$ times
  in~$\Gamma$.
\end{lemma}

\begin{proof}
  Fill the three holes. Close~$e$ by a return arc~$a_e$ following
  $r_{VU}$ in reverse, and~$f$ by~$a_f$ following $r_{VW}$ in reverse.
  Join the vertices to the feet inside the filled disks and separate the
  return arcs slightly along their common ray~$r_V$. Use the same vertex
  positions and return arcs in both drawings.

  The two closed curves on the sphere have signed crossing number zero.
  Indeed, split one at its self-crossings into simple closed curves.
  The other enters the left side of each as often as it leaves.
  The cut orientations give $\scrc(\Gamma(e),a_f)=\delta_V(e)$ and
  $\scrc(a_e,\Gamma(f))=-\delta_V(f)$. These terms and $\scrc(a_e,a_f)$
  agree in the two drawings. Subtracting the two zero totals gives
  $\scrc_\Gamma(e,f)=\scrc_\delta(e,f)$.
  All redrawn crossings lie in~$A_V$, where the two spirals are oriented
  outwards. Equation~\eqref{eq:bino_cr} gives
  $\crc_\delta(e,f)=|\scrc_\delta(e,f)|$.
\end{proof}

\begin{lemma}[Edges joining the same pair of holes]
  \label{tripod:lem:noncrossing-same-tube}
  Let $e$ and~$f$ be independent $UV$-edges that do not cross in a
  drawing~$\Gamma$, and let $\delta=\delta_\Gamma$. Then
  $(d_U(e,f),d_V(e,f))$ is $(1,0)$ or~$(0,1)$.
\end{lemma}

\begin{proof}
  After filling~$W$, the disjoint edges~$e,f$ cut the annulus into two
  disks. Let~$R$ be the one that misses the filled hole. Traverse its
  boundary with~$R$ on the left and name the edges so that the walk
  follows~$e$ from~$U$ to~$V$ and~$f$ back. The two boundary arcs run
  clockwise, $\alpha$ from~$u_f$ to~$u_e$ on~$O_U$ and $\beta$ from
  $v_e$ to~$v_f$ on~$O_V$.

  Both cuts end outside~$R$ at~$p_W$. Along~$r_{UW}$, exits and entries
  cancel in pairs, with one extra exit exactly when $p_U\in\alpha$.
  Along~$r_{VW}$ the corresponding condition is $p_V\in\beta$.
  Each exit crosses $\partial R$ from left to right. Since the boundary
  follows~$e$ from~$U$ and~$f$ from~$V$, exits minus entries give
  $\delta_U(f)-\delta_U(e)$ and $\delta_V(e)-\delta_V(f)$,
  respectively. Reading the vertex orders from their feet gives
  \[
    \delta_U(f)-\delta_U(e)=\bino{u_e<_{\pi_U}u_f}
    \qquad\text{and}\qquad
    \delta_V(f)-\delta_V(e)=-\bino{v_f<_{\pi_V}v_e}.
  \]
  Substitution gives $(d_U(e,f),d_V(e,f))=(1,0)$. Interchanging
  $e$ and~$f$ replaces each entry by one minus its value, giving~$(0,1)$.
\end{proof}

\begin{proof}[Proof of \cref{tripod:lem:normal-three}]
  We have already seen that $\Gamma_\delta$ has the vertex positions
  of~$\Gamma$ and that $\delta_{\Gamma_\delta}=\delta$. For independent edges
  joining different pairs of holes, \cref{tripod:lem:noncrossing-different-tubes}
  gives~(ii) and hence~(i). For independent $UV$-edges that do not
  cross in~$\Gamma$, \cref{tripod:lem:noncrossing-same-tube} gives
  exactly the noncrossing condition of \cref{tripod:obs:three-hole-crossings}.
  This proves the lemma for three-hole matchings.

  For a general graph, split each shared vertex into consecutive points
  on its circle, one per incident edge, in the order in which the edges
  leave the vertex. Rerouting in small disjoint neighborhoods that avoid
  the tripod and all crossings preserves every crossing
  and every shift. Draw the resulting matching in Archimedean tripod
  form, then merge the copies of each vertex at its original position,
  keeping the ports and shifts fixed. Spirals whose vertices remain
  distinct keep the same crossing count. For two spirals whose vertices
  are merged, the neighboring-pair formula in \cref{sec:preliminaries}
  gives the smaller of the counts for the two possible orders of their
  split endpoints. Thus merging cannot increase the crossing count of
  any pair.

  At the $U$-end of~$T_{UV}$, the merged order can differ
  from~$\prec_U$ only within a consecutive block of edges that share
  a vertex and a shift at~$U$. Their spirals in~$A_U$ do not cross
  one another in any port order. Reorder the block so that its ports
  at the other end~$V$ follow~$\prec_V$. Its edges have distinct
  vertices at~$V$, so every pair in the block now attains its local
  cost there. At both ends the block keeps its order relative to all
  ports outside it. Thus no pair gains a crossing, and reordering all
  tied blocks gives~$\Gamma_\delta$. This proves~(i) and~(ii).
\end{proof}

As in \cref{sec:preliminaries}, a pair $\{e,f\}$ contributes
$w_ew_f\pcrc_\delta(e,f)$ to $\pcrc(\delta)=\pcrc(\Gamma_\delta)$,
where $\pcrc_\delta(e,f)=\bino{\crc_\delta(e,f)>0}$. Every shift
assignment yields a drawing, so \cref{tripod:lem:normal-three}(i) gives
$\pcrc(G)=\min_{\delta\colon E\to\mathbb Z^2}\pcrc(\delta)$.
For three-hole matchings, \cref{tripod:obs:three-hole-crossings}
gives the crossing pairs directly from the shifts and vertex orders.

\subsection{Untangling from Three Crossings per Pair}
\label{app:three-untangle}

We prove \cref{thm:upto-three} using the crossing formulas of
\cref{tripod:obs:three-hole-crossings}.

Let $\Gamma_\delta$ be an Archimedean tripod drawing of an unweighted
three-hole matching. Recall from \cref{tripod:app:normal-form} that two
edges $e,f$ with a common end hole~$U$ have the local cost
$c_U(e,f)=|d_U(e,f)-\bino{f\prec_U e}|$, where
$d_U(e,f)=\delta_U(f)-\delta_U(e)+\bino{u_f<_{\pi_U}u_e}$.
By \cref{tripod:obs:three-hole-crossings}, edges in different tubes cross
$c_U(e,f)$ times at their common hole~$U$. Two $UV$-edges cross
$c_U(e,f)+c_V(e,f)$ times if $\bino{f\prec_U e}\neq\bino{f\prec_V e}$,
and once more otherwise. The pair $\{e,f\}$ is \emph{two-sided} if
$c_U(e,f),c_V(e,f)\ge1$ and $\bino{f\prec_U e}\neq\bino{f\prec_V e}$.
Its signed crossing counts at the two ends then have opposite signs. We call~$e$ \emph{active} if some edge $f$ satisfies
$\crc_\delta(e,f)\ge2$.

\begin{definition}
  \label{def:three-hole-move}
  Let $e$ be active. For each $f$ with $\crc_\delta(e,f)\ge2$, change its shift at
  each common end hole $H \in \{U,V,W\}$ of $e$ and $f$, move $\delta_H(f)$ towards
  $\delta_H(e)$ by
  \begin{equation}
    \min\{c_H(e,f),\crc_\delta(e,f)-1\}.
  \end{equation}
  We say that $\delta'$ is obtained by \emph{moving $\delta$ towards $e$}.
\end{definition}

A positive amount occurs only if $\delta_H(f)\neq\delta_H(e)$, so the
direction is well defined. Since the amount is at most $c_H(e,f)$, the
move lowers $c_H(e,f)$ by exactly this amount and keeps the comparison
$\bino{f\prec_H e}$. By \eqref{tripod:eq:same-tube-min}, moved two-sided pairs
become disjoint, and the other moved pairs in one tube retain one
crossing, from the cap or from incompatible orders. For different
tubes the first term is $\crc_\delta(e,f)$ by
\cref{tripod:obs:three-hole-crossings}, so the cap leaves one crossing.
The extra crossing for incompatible orders can bring a pair to four
crossings after a move. Thus, we work in the class $\mathcal D_3$, which allows at
most three crossings per pair and also the four-crossing case of
two edges in one tube with local costs $3$ and $0$ and one extra crossing
caused by incompatible orders. As in \cref{lem:average}, let $\delta'$ be obtained by moving $\delta$
towards $e$. For distinct edges $f,g\in E\setminus\{e\}$, we put
\begin{equation}
  \rho(e,f,g)=\pcrc_{\delta'}(f,g)-\pcrc_\delta(f,g).
\end{equation}
Thus $\rho(e,f,g)$ is $1$ if $f,g$ start crossing under the move towards
$e$, $-1$ if they stop crossing, and $0$ otherwise.

\begin{lemma}
  \label{lem:three-edges}
  Let $e,f,g$ be distinct edges of a drawing $\Gamma_\delta\in\mathcal D_3$.
  Let $\delta',\delta'',\delta'''$ be obtained by moving $\delta$
  towards $e,f,g$, respectively.
  \begin{enumerate}[(i)]
    \item $\Gamma_{\delta'},\Gamma_{\delta''},\Gamma_{\delta'''} \in \mathcal D_3$.
    \item $\crc_{\delta'}(f,g)+\crc_{\delta''}(e,g)+\crc_{\delta'''}(e,f)
        \le \crc_\delta(f,g)+\crc_\delta(e,g)+\crc_\delta(e,f)$.
    \item $\rho(e,f,g)+\rho(f,e,g)+\rho(g,e,f)\le1$.
      Equality holds precisely when the edges can be named such that
      $\{e,f\}$ and $\{e,g\}$ are two-sided with
      $\bino{f\prec_U e}=\bino{g\prec_U e}$, $\crc_\delta(e,f)=2$,
      $\crc_\delta(e,g)=3$, and $f,g$ are disjoint.
    \item If $\{e,f\}$ and $\{e,g\}$ are two-sided with the same local costs
      at both ends and $\bino{f\prec_U e}=\bino{g\prec_U e}$, then
      $\crc_\delta(f,g)\le1$ and $\rho(e,f,g)+\rho(f,e,g)+\rho(g,e,f)=-2$.
  \end{enumerate}
\end{lemma}

\begin{proof}[Proof sketch]
A move restricts to the same move on every triple containing the
chosen active edge, so (i) can be checked on those triples. If the three
edges join different pairs of holes, the two edges opposite a move can
cross only at the third hole, where their shifts are fixed.
Each moved partner crosses the chosen edge at most once. Hence
all three terms in~(iii) vanish, (i) and~(ii) hold, and (iv) does not
apply.

Otherwise, we may assume that two of the edges are $UV$-edges. Otherwise, by cyclically 
relabeling the holes, we may assume that two edges are $UV$-edges. The third edge is a $UV$-, $VW$-, or $WU$-edge. 
At each hole, subtract one shift of an incident edge from all shifts there. This
fixes one shift at zero and preserves all orders and local costs.
Since each local cost is at most $3$ in $\mathcal D_3$, we get
\[
  \left|\delta_U(f)-\delta_U(e)\right|
  =\left|d_U(e,f)-\bino{u_f<_{\pi_U}u_e}\right|
  \le \left|d_U(e,f)-\bino{f\prec_U e}\right|+1
  \le 4.
\]
The same bound holds at the other holes.

As in the proof of \cref{lem:average}, we distinguish configurations
of three edges. Here there are many more cases. The script in
\cref{app:tripod-code} enumerates all endpoint orders
and shifts in $\{-4,\ldots,4\}$ with one zero shift per hole,
keeps the triples in $\mathcal D_3$, and checks (i)--(iv).
The $216$ positive cases of (iii) all have the values $d_H$ of
\cref{fig:tripod-triple-positive} up to renaming the edges,
mirroring, and exchanging the ends. Up to the order of the terms,
the contribution patterns for sums $+1$ and $-2$ are $(1,0,0)$ and
$(0,-1,-1)$, respectively. \Cref{fig:tripod-triple-negative} shows
the latter in (iv). The exhaustive check yields (i)-(iv).
\begin{figure}[ht]
  \centering
  \input{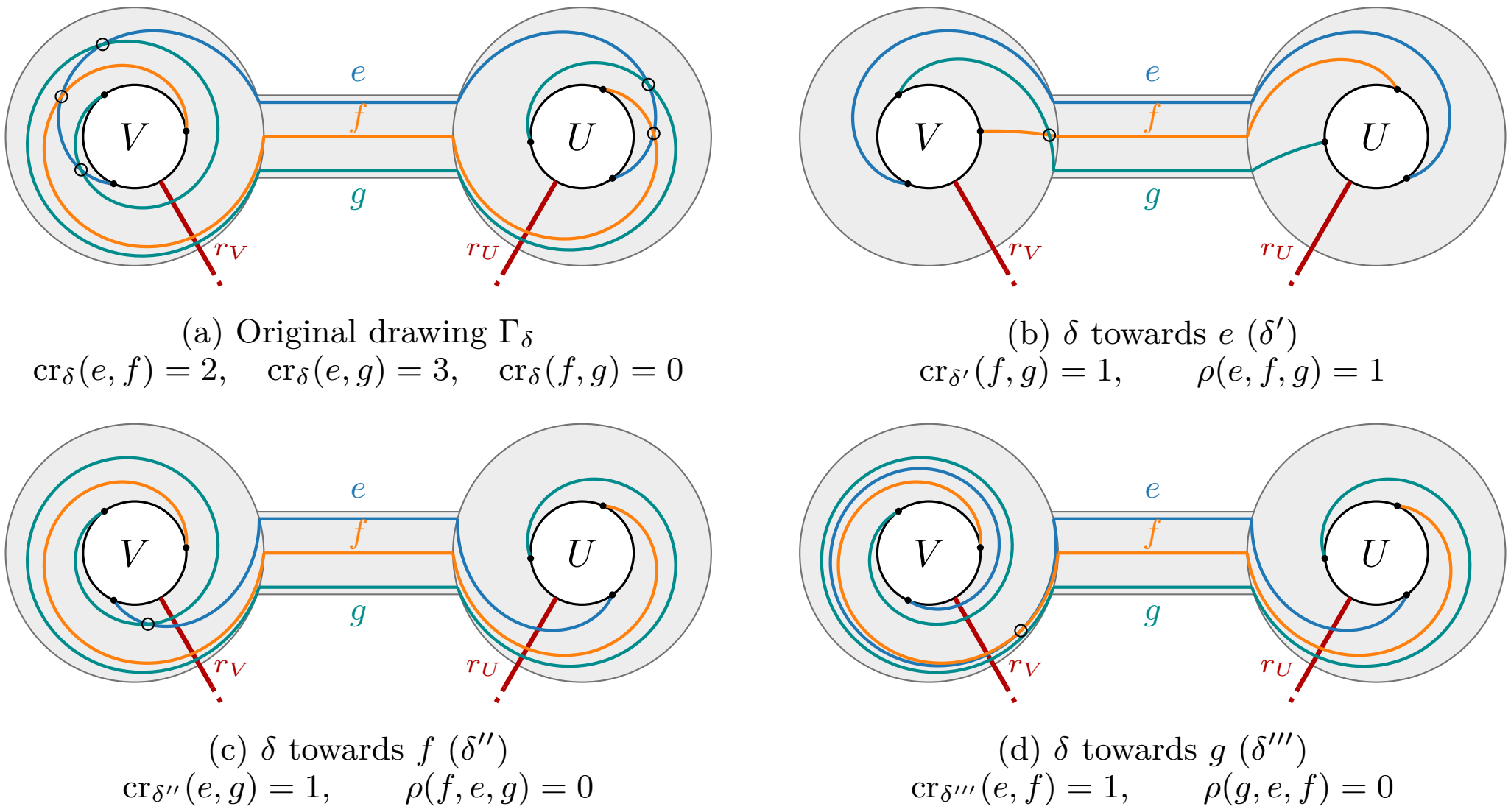}
  \caption{Representative of the $+1$ case in (iii). In (a), the
    endpoint orders are $g,f,e$ at $U$ and $e,g,f$ at $V$, and the
    shifts of $e,f,g$ are $(0,0)$, $(1,-1)$, and $(1,-2)$.
    In (b), both partners shift equally at $U$, and $g$ shifts one
    turn more at $V$. This changes $(d_U(f,g),d_V(f,g))$ from $(1,0)$
    to $(1,1)$, giving one crossing in $A_V$ by \eqref{tripod:eq:same-tube-min}.}
  \label{fig:tripod-triple-positive}
\end{figure}
\begin{figure}[ht]
  \centering
  \input{figures/tripod/fig_triple_iv}
  \caption{The contribution pattern in (iv). The endpoint orders
    and initial shifts are as in \cref{fig:tripod-triple-positive},
    with $\delta_V(g)=-1$. Thus $f$ and $g$ have the same local costs
    and comparisons with~$e$, and they cross once
    in (a). In (b), $f$ and $g$ receive equal shift changes and keep
    their crossing. The moves in (c) and (d) both shift only $e$
    on the triple, by the same amounts. The resulting drawing has
    $e$ disjoint from both partners.}
  \label{fig:tripod-triple-negative}
\end{figure}
\end{proof}

As in \cref{sec:matching-equality}, it suffices to bound the sum over
active edges. Let $\delta'$ be obtained by moving $\delta$ towards $e$
and write
\begin{equation}
  \Delta(e)=\pcrc(\delta')-\pcrc(\delta),
  \label{eq:three-hole-delta}
\end{equation}
which is again zero if $e$ is inactive.

\begin{lemma}
  \label{lem:three-hole-average}
  Let $\delta$ describe a drawing in $\mathcal D_3$ in which some pair
  crosses at least twice. Then $\sum_{e\in E}\Delta(e)\le0$, and the
  total change of the crossing number over all moves is negative.
\end{lemma}

\begin{proof}
Grouping the changes by pairs with one active edge and unordered triples gives
\begin{equation}
  \begin{aligned}
    \sum_{e\text{ active}}\Delta(e)
      ={}&-\#\{(e,f): \{e,f\}\text{ is two-sided}\}\\
         &+\sum_{\{e,f,g\}\subseteq E}
            \bigl(\rho(e,f,g)+\rho(f,e,g)+\rho(g,e,f)\bigr).
  \end{aligned}
  \label{eq:three-hole-charging}
\end{equation}
The first term counts the two-sided partners $e,f$ that become disjoint
under the move $\delta$ towards $e$. In the second term, only the triples described
in \cref{lem:three-edges}(iii) contribute positively.

Fix a $UV$-edge $e$. For $b\in\{0,1\}$, let $n_{ij}$ count the
two-sided partners $f$ with $\bino{f\prec_U e}=b$ and with $i$
crossings at $U$ and $j$ at $V$. The only possibilities for $(i,j)$
are $(1,1),(1,2),(2,1)$. For fixed $b$, these counts determine
$d(e,f)$ by \eqref{tripod:eq:same-tube-min}: its entries are
$(i+1,-j)$ if $b=1$ and $(-i,j+1)$ if $b=0$.
Each such partner saves one pair under the move towards $e$.
Two partners in the same group give a triple of sum $-2$ by \cref{lem:three-edges}(iv),
whereas a triple of sum $1$ needs one partner from the $(1,1)$ group
and one from either other group by \cref{lem:three-edges}(iii).
In both cases, the two partners cross at most once, so the triple
has exactly two two-sided pairs. Their common edge determines $e$,
and their preferred comparisons determine $b$. We count each triple
only once. The contribution for $e$ and $b$ is at most
\[
  \begin{aligned}
    &-n_{11}-n_{12}-n_{21}
       -2\binom{n_{11}}{2}-2\binom{n_{12}}{2}-2\binom{n_{21}}{2}
       +n_{11}(n_{12}+n_{21})\\
    &\quad=-n_{11}^2-n_{12}^2-n_{21}^2+n_{11}n_{12}+n_{11}n_{21}\le0,
  \end{aligned}
\]
since $2ab\le a^2+b^2$. Summing over all edges and both values of $b$
gives $\sum_{e\in E}\Delta(e)\le0$.

For the crossing number, we group the changes in the same way. Every
pair $\{e,f\}$ with $\crc_\delta(e,f)\ge2$ loses at least one crossing
under the move towards $e$, and by \cref{lem:three-edges}\,(ii), the
triples contribute at most $0$. Since some pair crosses at least twice,
the total change of the crossing number is negative.
\end{proof}

\thmuptothree*
\label{thm:upto-three*}
\begin{proof}
The initial drawing $\Gamma_\delta$ belongs to $\mathcal D_3$.
As long as some pair crosses at least twice, apply
\cref{lem:three-hole-average}. If some move decreases $\pcrc$, choose
it. Otherwise all $\Delta(e)$ are nonnegative, so
$\sum_{e\in E}\Delta(e)\le0$ forces them all to be zero. The negative
total change in $\crc$ then gives a move decreasing $\crc$.
The direct pair computation and \cref{lem:three-edges}\,(i) keep
the drawing in $\mathcal D_3$. Since $(\pcrc,\crc)$ decreases
lexicographically, the procedure terminates at a shift assignment
$\delta^*$ with the required properties.
\end{proof}

\subsection{When Averaging Fails}
\label{app:three-average}
\label{tripod:app:ai-no-move}

Both the annulus proof and the three-hole reduction show that the total $\sum_{e\in E}\Delta(e)$ is nonpositive. For the move of \cref{def:three-hole-move}, the bound
$\sum_{e\in E}\Delta(e)\le0$ fails once pairs may cross five times.
\cref{tab:positive-anchor-data} gives an instance with $1121$ edges, all
in $T_{UV}$. It consists of a single edge $a$ and eight bundles $b,\dots,i$ of
parallel copies. The copies of a bundle are consecutive in both
endpoint orders, reversed at $V$, and have the same shifts, so they do
not cross each other. Every bundle forms two-sided pairs with $a$.
Each copy crosses $a$ between three and five times, as listed in the
table. Copies of different bundles cross at most four times, and four
only for $c$ and~$i$. Hence every pair of edges crosses at most five
times.

\begin{table}[htbp]
  \centering
  \caption{The positive-sum example; $\Delta$ is taken for the move towards one copy.}
  \label{tab:positive-anchor-data}
  \begin{tabular}{cccccr}
    \toprule
    Edges & Ranks in $(\pi_U,\pi_V)$ & $(\delta_U,\delta_V)$ & Copies & Crossings with $a$ & $\Delta$\\
    \midrule
    $a$ & $(1,5)$ & $(2,-2)$ & $1$   & -- & $195680$\\
    $b$ & $(8,3)$ & $(1,0)$ & $120$ & $3$ & $7880$\\
    $c$ & $(9,4)$ & $(1,1)$ & $120$ & $4$ & $-14520$\\
    $d$ & $(4,8)$ & $(0,0)$ & $120$ & $3$ & $4680$\\
    $e$ & $(6,1)$ & $(0,0)$ & $200$ & $4$ & $-5000$\\
    $f$ & $(7,2)$ & $(0,1)$ & $120$ & $5$ & $7760$\\
    $g$ & $(3,7)$ & $(-1,0)$ & $200$ & $4$ & $-9800$\\
    $h$ & $(5,9)$ & $(-1,1)$ & $120$ & $5$ & $4560$\\
    $i$ & $(2,6)$ & $(-2,0)$ & $120$ & $5$ & $12680$\\
    \bottomrule
  \end{tabular}
\end{table}

\begin{figure}[htbp]
  \centering
  \includegraphics[width=\textwidth, page=12]{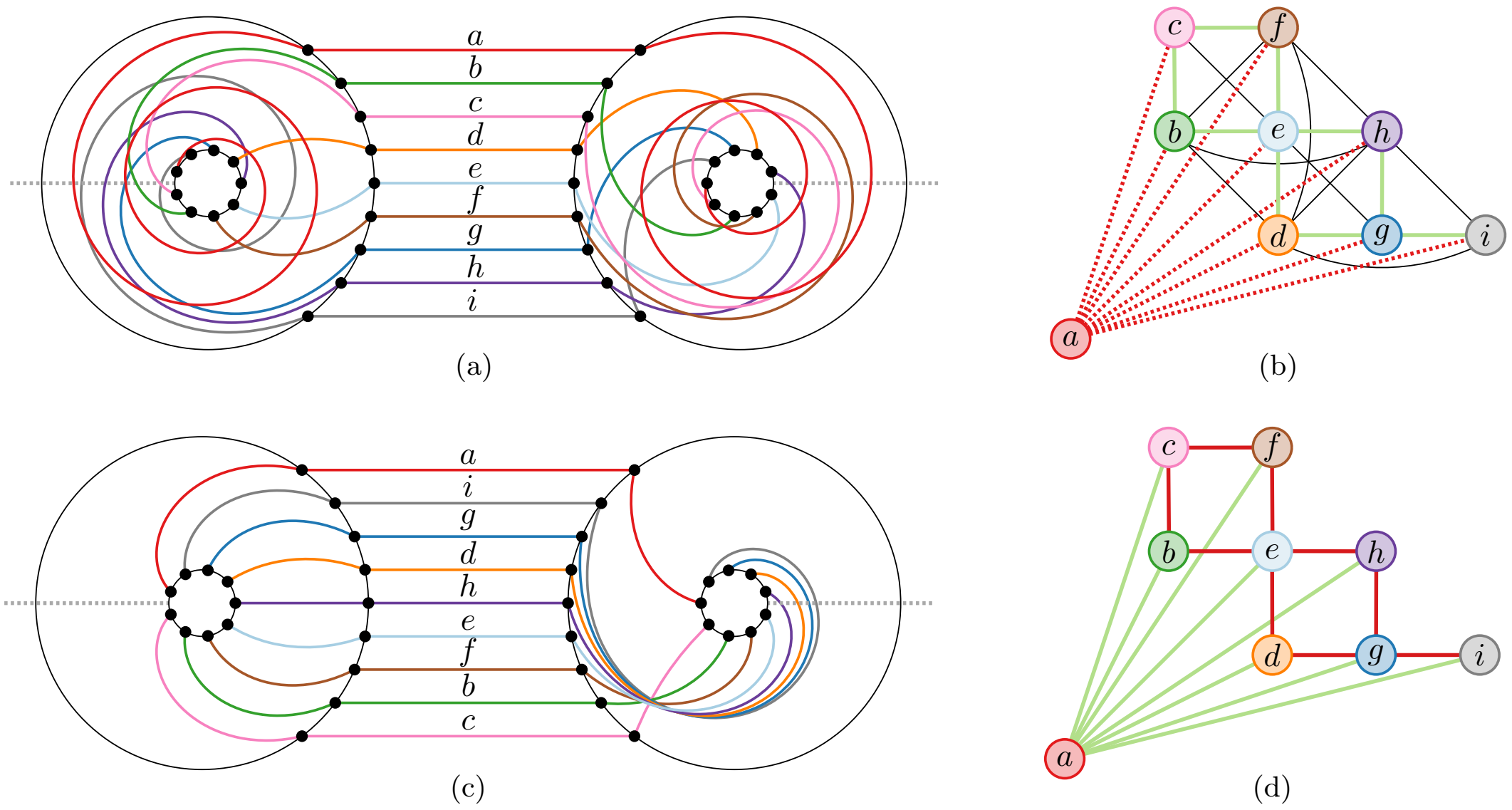}
  \caption{Mechanism of the counterexample in \cref{tab:positive-anchor-data}.
    (a) The drawing, one curve per bundle. (b) Its conflict graph. Red dotted:
    two-sided pairs; black: pairs crossing once; green: noncrossing pairs.
    Omitted pairs cross at least twice. (c) The drawing after the move towards $a$.
    (d) Its conflict graph. Red: pairs that newly cross; green:
    noncrossing pairs. All omitted pairs cross exactly once. Panel~(a) uses the
    shifts in \cref{tab:positive-anchor-data}. To draw~(c) after the move
    towards~$a$, we subtract~$2$ from every shift at~$U$ and add~$2$ to every
    shift at~$V$.}
  \label{fig:counterexample}
\end{figure}

Summing the changes over all choices gives $480$.
Still, the $520$ moves towards copies of $c$, $e$, and $g$ decrease $\pcrc$.
\Cref{fig:counterexample} shows the mechanism of the counterexample.
The move towards $a$ ``pulls'' all bundles so that $a$ crosses none of them, which
saves $1120$ crossing pairs. But the nine noncrossing pairs of bundles
(green edges in \Cref{fig:counterexample}b)
now cross once, which costs $196800$. So the single move towards $a$
``outweighs'' all other moves together. Since no edge ends at $W$, filling $W$ gives an annulus
instance, for which $\pcrc=\crc$.

With the help of a large language model, we extended this staircase
construction to a drawing with $1008$ edges and $494\,800$ crossing
pairs. Every move of \cref{def:three-hole-move} strictly increases
$\pcrc$ in this drawing. The example is omitted here but can be reproduced
by common large language models.

\subsection{Generalization to Four Holes}
\begin{figure}[!ht]
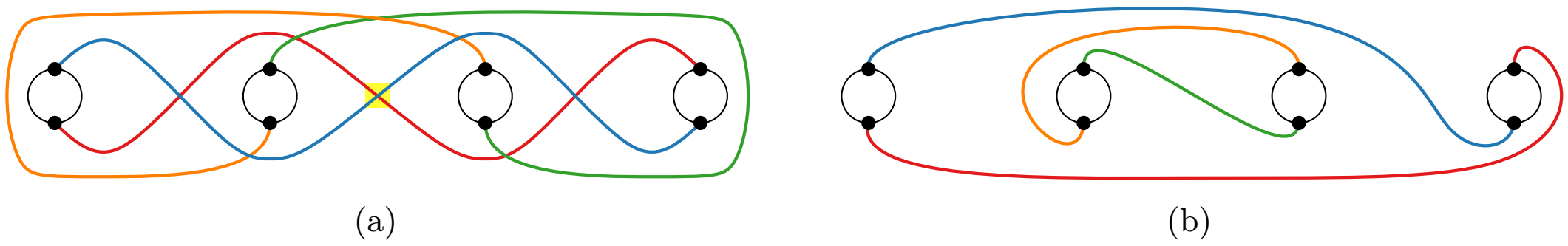

  \begin{subfigure}{.48\textwidth}
    \centering
    \includegraphics[page=10]{figures/cases_pcr_cr.pdf}
    \subcaption{}
  \end{subfigure}
  \hfill
  \begin{subfigure}{.48\textwidth}
    \centering
    \includegraphics[page=11]{figures/cases_pcr_cr.pdf}
    \subcaption{}
  \end{subfigure}
  \caption{Two drawings of the same four-hole instance.}
  \label{case4holes}
\end{figure}

With four holes, a pair of edges can cross repeatedly even when the
two edges have no common end hole.
In \cref{case4holes}(a), sliding the marked red--blue
crossing into a small annulus around either end hole while keeping the
orange and green edges fixed would require a triple crossing. Finding
a normal form for four holes is therefore a separate challenge.

\section{Polynomial-Time Algorithm for the Pair-of-Pants Crossing Number}
\label{sec:three-hole-algorithm}
\label{tripod:app:ai}

A \emph{pair of pants} is the surface obtained by removing the
interiors of three disjoint disks from a sphere. Label its boundary
circles $O_U,O_V,O_W$. As in \cref{tripod:app:normal-form}, the input
is a cyclically ordered weighted tripartite graph
$G=(U,V,W,\sigma_U,\sigma_V,\sigma_W,E,w)$. The vertices of each
class $H$ lie on $O_H$ in the prescribed clockwise order $\sigma_H$.
Every edge joins distinct boundary circles and has positive integer
weight $w_e$.

A crossing of edges $e,f$ contributes $w_e w_f$ to $\crc(\Gamma)$,
and $\crc(G)$ is the minimum over drawings with these boundary orders.
A drawing is simple if every pair crosses at most once and adjacent
edges are disjoint apart from their common endpoint. The \POPCN\
generalizes \ACN\ from two to three boundary circles.

\begin{nolinenumbers}
\defdecproblem%
{\POPCN}
{A cyclically ordered weighted tripartite graph~$G$ and a non-negative
    integer~$k$.}%
{Is $\crc(G)$ at most~$k$?}%
\end{nolinenumbers}

\begingroup
  \renewcommand{\popcnstar}{\hyperref[thm:popcn*]{$\star$}}
  \thmpopcn*\label{thm:popcn:appendix-start}
\endgroup

For polynomially bounded weights, including the unweighted case,
the running time is $O(m^{11+o(1)})$.

\subparagraph{Proof Outline.}
We first show how to redraw a drawing on three holes in Archimedean
tripod form without increasing its crossing number.
\Cref{tripod:lem:normal-three} preserves noncrossing pairs and
bounds the crossings of edges in different tubes. For a simple
drawing, the remaining case is a pair in one tube that crosses
once. It also crosses once after the redrawing, so an
Archimedean tripod drawing attains $\crc(G)$.

We describe such an optimal tripod drawing by three kinds of choices.
\begin{enumerate}[(1)]
  \item \emph{Feet.} For each hole~$H$,
    the foot $p_H$ fixes the starting point for the
    linear order $\pi_H$ on each boundary circle. Suitable feet
    allow all shifts to lie in $\{0,1\}$.
  \item \emph{Separators.} With the linear orders fixed, a separator
    $q_H$ in each order restricts the shifts of edges in the two
    tubes at $H$. This rules out double crossings between those tubes.
  \item \emph{Thresholds.} A pair of edges $e,f$ in the $UV$-tube
  behaves like an annulus pair with shifts $k_e=\delta_U(e)+\delta_V(e)$
  and $k_f=\delta_U(f)+\delta_V(f)$, so the network encodes only these
  totals. For an edge~$e$ with $k_e=1$, a threshold in each tube decides
  at which end the shift is used.
\end{enumerate}
There are $O(m^3)$ choices of feet, $O(m^3)$ choices of separators, and
$O(m^3)$ choices of thresholds. We show that some combination admits an
optimal tripod drawing. For each fixed combination, a minimum
$s$--$t$ cut finds the best compatible drawing. Thus $O(m^9)$
$s$--$t$ cut computations suffice.

\subparagraph{Tripod Drawings with Binary Shifts.}
Recall that the tripod rays $r_U,r_V,r_W$ go from their feet
$p_U,p_V,p_W$ to a common point. Reading $\sigma_H$ clockwise
from $p_H$ gives $\pi_H$. The cut $r_{UW}$ follows $r_U$ and then
$r_W$ in reverse, and the other cuts are defined cyclically.

In an Archimedean tripod drawing $\Gamma_\delta$, each hole has
a local annulus $A_H$ for its spirals. Parallel segments in the
tubes $T_{UV},T_{VW},T_{WU}$ join the annuli, and a \emph{port}
is where a spiral meets its tube. The ports follow the preferred
orders $\prec_H$ (\cref{tripod:def:archimedean-three-holes}).

The signed crossing number $\scrc(c_1,c_2)$ counts a crossing as
$+1$ when $c_2$ passes $c_1$ from left to right and as $-1$ in the
reverse direction. Write $\scrc_\Gamma(e,f)=\scrc(\Gamma(e),\Gamma(f))$
for oriented edges. Orient a $UV$-edge $e=u_ev_e$ from $U$ to $V$.
Its shifts in $\Gamma$ are $\delta_U(e)=\scrc(r_{UW},\Gamma(e))$
and $\delta_V(e)=-\scrc(r_{VW},\Gamma(e))$. In $\Gamma_\delta$,
these are the signed counts along the spirals from their vertices
to their ports. For two edges $e,f$ with distinct endpoints at $U$, recall
\[
  d_U(e,f)=\delta_U(f)-\delta_U(e)+\bino{u_f<_{\pi_U}u_e}.
\]
It measures the shift difference with a correction for the order of
the vertices. When the spirals are read from their vertices to their
ports, their signed count in $A_U$ is $d_U(e,f)$ if the port of $e$
comes first clockwise from $r_U$, and $d_U(e,f)-1$ otherwise.
The local crossing count is the absolute value of this signed count.
At a shared vertex, use the smaller local count over the two
orders obtained by splitting the vertex. Two spirals starting at
the same vertex do not cross.

For independent $UV$-edges, write $\scrc_\delta(e,f)$ for their
signed crossing number in $\Gamma_\delta$ with both edges
oriented from $U$ to $V$. Reversing both outward spirals at $V$
preserves their crossing signs. The clockwise port orders at $U$
and $V$ are opposite, so exactly one of the local counts subtracts
$1$. Hence
\begin{equation}
  \label{eq:three-hole-signed}
  \scrc_\delta(e,f)=d_U(e,f)+d_V(e,f)-1.
\end{equation}
After filling $W$, a $UV$-edge has annulus shift
$\delta_U(e)+\delta_V(e)$ because the signed count across $r_{UV}$
is the difference of the counts across $r_{UW}$ and $r_{VW}$.
Thus an edge and its tripod redrawing are homotopic with fixed
endpoints in this annulus. For independent edges this preserves
the signed crossing number, giving
$\scrc_\Gamma(e,f)=\scrc_\delta(e,f)$ when $\delta=\delta_\Gamma$.

\begin{lemma}
  \label{lem:three-hole-shifts}
  Let $G$ be a cyclically ordered weighted tripartite graph.
  \begin{enumerate}[(i)]
    \item For any choice of feet, there is a simple Archimedean
      tripod drawing attaining $\crc(G)$ with shifts in $\{0,1,2\}$.
    \item There is a choice of feet for which a simple Archimedean
      tripod drawing attaining $\crc(G)$ uses shifts in $\{0,1\}$.
  \end{enumerate}
\end{lemma}
\begin{proof}
  For (i), take a simple optimum by the weighted rerouting argument
  of \cref{sec:preliminaries}. Begin with the matching case.
  \Cref{tripod:lem:normal-three} already preserves disjoint pairs
  and never increases crossings of pairs in different tubes.
  It remains to consider two $UV$-edges $e,f$ crossing once in $\Gamma$.

  Join $e$ and the reverse of $f$ along the boundary circles. After
  filling $V$, the two choices of arc on $O_U$ give signed counts
  $-d_U(e,f)$ and $1-d_U(e,f)$ across $r_{UW}$. In either case the
  curve splits at the crossing into two simple loops, each with
  absolute winding at most $1$. Thus $d_U(e,f)\in\{-1,0,1,2\}$,
  and filling $U$ gives the same bound at $V$.
  Since $\scrc_\Gamma(e,f)=\pm1$, \eqref{eq:three-hole-signed} gives
  $d_U(e,f)+d_V(e,f)\in\{0,2\}$. One entry is therefore $0$ or $1$.
  Choosing the port order to make that local count zero leaves
  one crossing at the other end. The tripod order attains this
  minimum by \cref{tripod:obs:three-hole-crossings}.

  For a general graph, split the shared vertices, apply the matching
  argument, and merge the copies and reorder tied ports as in
  \cref{tripod:lem:normal-three}. This never increases a pair's
  crossing count and gives a simple tripod optimum. At $U$, any two
  spirals in $A_U$ cross at least $|\delta_U(f)-\delta_U(e)|-1$
  times. By simplicity the shifts at each hole span at most $2$.
  Normalize the smallest shift at each nonempty hole to $0$ by
  subtracting it from all shifts there.

  For (ii), suppose shifts $0$ and $2$ both occur at $U$. Every
  shift-$0$ vertex precedes every shift-$2$ vertex in $\pi_U$.
  The reverse order would give $d_U(e,f)=3$ with $e$ of shift $0$
  and $f$ of shift $2$, forcing two crossings. A common vertex
  would force a crossing between neighbors. Move $p_U$
  counterclockwise to a position between the last shift-$0$ vertex
  and the first shift-$2$ vertex, changing the ray only near $O_U$.
  The vertices passed are exactly those after this position in
  the old order. Their shifts decrease by $1$, so all shifts are
  now in $\{0,1\}$. Apply the same argument at $V$ and $W$.
\end{proof}

\subparagraph{Separators.}
At $U$, the ports of $T_{UV}$ precede those of $T_{WU}$. A $UV$-edge
of shift $0$ and a $WU$-edge of shift $1$ at $U$ cross twice if their
vertices are in the wrong order. In a simple
drawing, the vertices of $UV$-edges with shift $0$ at $U$ precede
those of $WU$-edges with shift $1$ there. A \emph{separator} $q_U$
between them in $\pi_U$ restricts the shifts in both tubes.
It can also lie before the first or after the last vertex.

\begin{lemma}
  \label{lem:three-hole-separators}
  In a simple Archimedean tripod drawing with shifts in $\{0,1\}$,
  there is a separator $q_U$ such that the shifts at $U$ obey the
  following table. The conditions at $V,W$ are defined cyclically.
  \[
  \begin{array}{c|cc}
    \text{edge type} & \text{endpoint before }q_U & \text{endpoint after }q_U\\
    \hline
    UV & \{0,1\} & \{1\}\\
    WU & \{0\} & \{0,1\}
  \end{array}
  \]
\end{lemma}
\begin{proof}
  Let $e$ be a $UV$-edge of shift $0$ at $U$ and $f$ a $WU$-edge
  of shift $1$ there. The port of $e$ comes first. If
  $u_f<_{\pi_U}u_e$, then $d_U(e,f)=2$ and the pair crosses twice.
  At a shared vertex the pair crosses once, also forbidden in a
  simple drawing. Thus every such $u_e$ precedes every such $u_f$.
  A separator between them gives precisely the two restrictions
  in the table.
\end{proof}

For a $UV$-edge, its end at $U$ is \emph{free} if $u_e$ precedes
$q_U$, and its end at $V$ is free if $v_e$ follows $q_V$. Define
free ends cyclically for the other edge types. The remaining ends
are \emph{fixed}. A fixed end of a $UV$-edge has shift $1$ at $U$
and $0$ at $V$. An edge is free if both ends are free, and fixed
otherwise.

\subparagraph{Encoding the Shifts.}
For a $UV$-edge $e$, put $k_e=\delta_U(e)+\delta_V(e)$, and define
$k_e$ cyclically for the other edge types. The totals $0$ and $2$
give $(0,0)$ and $(1,1)$, respectively. For $k_e=1$, a fixed edge
must use $(1,0)$, while a free edge may use $(1,0)$ or $(0,1)$.
A single threshold for the tube will determine this choice for
all its free edges with $k_e=1$.

\begin{figure}[tb]
  \centering
  \begingroup
\input{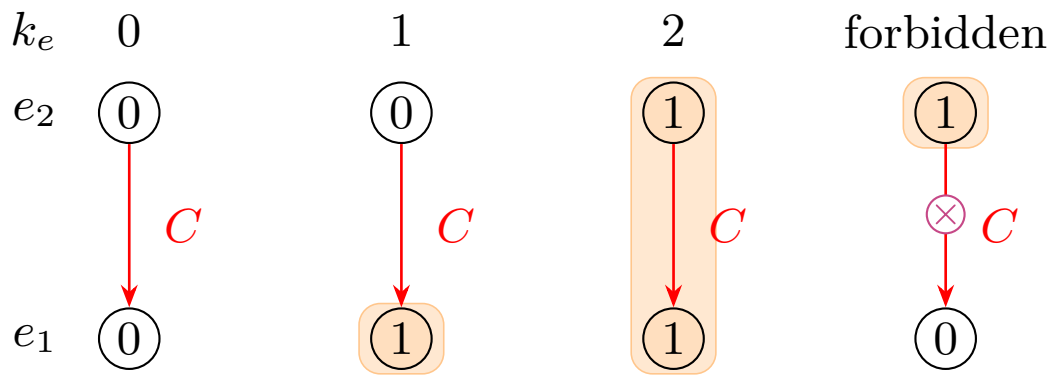}
\begin{tikzpicture}[flow diagram]
  \def\stateheight{1.8}
  \node[anchor=east] at (-.35,\stateheight) {$e_2$};
  \node[anchor=east] at (-.35,0) {$e_1$};
  \node[anchor=east] at (-.35,{\stateheight+.65}) {$k_e$};
  \foreach \x/\k/\upperbit/\lowerbit in {
      0/0/0/0,1.8/1/0/1,3.6/2/1/1,5.4/{\text{forbidden}}/1/0}{
    \ifnum\lowerbit=1\relax
      \path[sourcearea] (\x-.28,-.28) rectangle
        (\x+.28,{\upperbit*\stateheight+.28});
    \else
      \ifnum\upperbit=1\relax
        \path[sourcearea] (\x-.28,{\stateheight-.28})
          rectangle (\x+.28,{\stateheight+.28});
      \fi
    \fi
    \ifnum\upperbit=1\relax\def\upperfill{orange!25}\else\def\upperfill{white}\fi
    \ifnum\lowerbit=1\relax\def\lowerfill{orange!25}\else\def\lowerfill{white}\fi
    \node[bit,fill=\upperfill] (upper) at (\x,\stateheight) {$\upperbit$};
    \node[bit,fill=\lowerfill] (lower) at (\x,0) {$\lowerbit$};
    \draw[hard] (upper) -- node[right=3pt] {$C$} (lower);
    \ifnum\upperbit>\lowerbit\relax
      \path (upper.south) -- node[midway,charged] {} ([yshift=1.5mm]lower.north);
    \fi
    \node at (\x,{\stateheight+.65}) {$\k$};
  }
\end{tikzpicture}
\endgroup
  \caption{Binary encoding of $k_e$. Orange shading marks the source side.
    The link $e_2\link e_1$ of capacity $C$ excludes the assignment
    $x_{e,1}=0$, $x_{e,2}=1$.}
  \label{fig:three-hole-flow-shifts}
\end{figure}

Since costs within a tube depend only on the totals (see below),
we use, as in \cref{sec:algorithm}, two binary variables
\[
  x_{e,1}=\bino{k_e\ge1},\qquad x_{e,2}=\bino{k_e\ge2}.
\]
Under $x_{e,2}\le x_{e,1}$, the assignments $(0,0),(1,0),(1,1)$
encode $k_e=0,1,2$, respectively, with $k_e=x_{e,1}+x_{e,2}$
(\cref{fig:three-hole-flow-shifts}).

\subparagraph{Pairs in the Same Tube.}
To reuse the annulus cut costs, we want to count crossings in
$T_{UV}$ from the totals $k_e,k_f$. For independent $UV$-edges,
\eqref{eq:three-hole-signed} gives
\begin{equation}
  \label{eq:three-hole-total-shifts}
  \scrc_\delta(e,f)=k_f-k_e+
    \bino{u_f<_{\pi_U}u_e}+\bino{v_f<_{\pi_V}v_e}-1.
\end{equation}
Fill $W$ and draw $e,f$ as Archimedean spirals in the resulting
annulus. Write $L(e,f)$ for their crossing count there. The annulus
shifts are $k_e,k_f$, so $L(e,f)=|\scrc_\delta(e,f)|$ for independent
edges. For neighboring edges, take the smaller value over the two
comparisons at the shared vertex. In either case $L(e,f)$ depends
only on the totals and the vertex orders.

A double crossing at opposite ends of the tube can cancel in the
annulus count. The following lemma identifies this configuration
and its counterpart for neighboring edges.

\begin{lemma}
  \label{lem:three-hole-signed-cost}
  Let $e,f$ be distinct $UV$-edges in a tripod drawing with
  $\delta(e)=(1,0)$, $\delta(f)=(0,1)$, $u_e\le_{\pi_U}u_f$, and
  $v_f\le_{\pi_V}v_e$. Then
  \[
    \bigl(L(e,f),\crc_\delta(e,f)\bigr)=
    \begin{cases}
      (0,2), &\text{if $e$ and $f$ are independent},\\
      (0,1), &\text{if $e$ and $f$ share a vertex}.
    \end{cases}
  \]
\end{lemma}
\begin{proof}
  Consider binary shifts and fix the endpoint comparisons. Let $s=1$
  if the port of $f$ precedes that of $e$ at $U$, and $s=0$ otherwise.
  The signed local counts are $d_U(e,f)-s$ and $d_V(e,f)-(1-s)$.
  The tripod attains the minimum of the sum of their absolute values
  over~$s$; for neighbors, the minimum is also taken over the two
  comparisons at the common vertex. For independent edges, this is
  \cref{tripod:obs:three-hole-crossings}. For neighbors with different
  shifts at the common vertex, the preferred port order there attains
  the minimum, since reversing it adds one crossing. If the shifts
  agree there, both port orders give zero crossings at the common
  vertex, and the preferred order at the other end attains the minimum.

  Each $d$-value belongs to $\{-1,0,1,2\}$. If one is $0$ or $1$,
  choose $s$ so that the local count there vanishes. If both are
  $-1$ or both are $2$, the counts have the same sign. In both
  cases the minimum is $|d_U(e,f)+d_V(e,f)-1|$.
  The two remaining patterns are $(-1,2)$ and $(2,-1)$.
  Their signed sum is zero, while each end contributes one crossing
  in a minimizing port order.

  The pattern $(-1,2)$ is possible exactly under the hypotheses
  of the lemma, and $(2,-1)$ exchanges $e$ and $f$. At a shared
  vertex, one comparison yields the pattern and hence annulus cost
  $0$. The other changes $-1$ to $0$ or $2$ to $1$, removing the
  crossing at the common end. The distinct end still contributes one.
\end{proof}

For binary shifts, the calculation also shows that this configuration,
up to exchanging $e$ and $f$, is the only one with
$\crc_\delta(e,f)\ne L(e,f)$. A simple drawing excludes both cases of
\cref{lem:three-hole-signed-cost}, so $L(e,f)$ gives the exact count
for every same-tube pair in a simple tripod drawing with binary shifts.

\subparagraph{Pairs in Different Tubes.}
Such a pair can cross only at its common hole. For a $UV$-edge $e$
and a $WU$-edge $f$, the port of $e$ comes first at $U$. The local
formula gives
\begin{equation}
  \label{eq:three-hole-mixed-cost}
  \crc_\delta(e,f)=
  \begin{cases}
    |\delta_U(e)-\delta_U(f)|,        &u_e<_{\pi_U}u_f,\\
    1-\delta_U(e)+\delta_U(f),        &u_f<_{\pi_U}u_e,\\
    \delta_U(f)(1-\delta_U(e)),       &u_e=u_f .
  \end{cases}
\end{equation}
The separator $q_U$ excludes $(\delta_U(e),\delta_U(f))=(0,1)$
whenever $u_f\le_{\pi_U}u_e$. Thus the second case costs at most
one crossing and the third costs zero. We charge these mixed
costs from the individual shifts. Within a tube, the threshold
rule will exclude the double-crossing configuration of
\cref{lem:three-hole-signed-cost}, including its neighboring case,
so we can charge $L(e,f)$ from the totals.

\subparagraph{Threshold Edges.}
Fix the feet and separators for a tripod drawing. For a free $UV$-edge
$e$, compare the weighted crossing costs of $(1,0)$ and $(0,1)$
against edges whose shift at the common hole is fixed by its
separator. At $U$ these are the $WU$-edges fixed by $q_U$, and at
$V$ the $VW$-edges fixed by $q_V$. The first cost uses shift $1$
at $U$ and $0$ at $V$. The second counts the same pairs using
shift $0$ at $U$ and $1$ at $V$.

Let $b_U(e)$ be the total weight of these fixed edges at $U$ whose
vertices follow $u_e$, minus the total weight of those whose vertices
precede $u_e$. A fixed edge incident with $u_e$ contributes zero.
Define $b_V(e)$ in the same way using the fixed edges at $V$.
By \eqref{eq:three-hole-mixed-cost}, the cost of $(1,0)$ minus
the cost of $(0,1)$ against these edges is $w_e(b_U(e)-b_V(e))$.
For the comparison with fixed edges, a negative score
$b_U(e)-b_V(e)$ favors $U$, and a positive score favors $V$.

Order all free $UV$-edges by increasing score, breaking ties by
later $U$-vertices first and then earlier $V$-vertices first.
A \emph{threshold edge} is the last edge of a chosen prefix. We
encode the threshold by the prefix length $z_{UV}$, with
$z_{UV}=0$ for the empty prefix. A free edge with $k_e=1$ uses
$(1,0)$ in the prefix and $(0,1)$ after it. Define $z_{VW}$ and
$z_{WU}$ cyclically.

Every threshold excludes the double-crossing configuration in
\cref{lem:three-hole-signed-cost} and its neighboring case. Since
the free edges of the other tubes add the same offset to every score,
a suitable threshold also chooses a least-cost end for shift $1$
for each free edge of total shift $1$ in an optimum.

\begin{lemma}
  \label{lem:three-hole-thresholds}
  Let $G$ be a cyclically ordered weighted tripartite graph.
  \begin{enumerate}[(i)]
    \item For any fixed feet, separators, and thresholds, every
      binary shift assignment respecting these choices satisfies
      $\crc_\delta(e,f)=L(e,f)$ for pairs in the same tube.
    \item Some choice of feet, separators, and thresholds admits
      an Archimedean tripod drawing attaining $\crc(G)$.
  \end{enumerate}
\end{lemma}
\begin{proof}
  For (i), suppose that $e,f$ satisfy the hypotheses of
  \cref{lem:three-hole-signed-cost}. Since $f$ uses $(0,1)$,
  it is free. The orders $u_e\le_{\pi_U}u_f$ and
  $v_f\le_{\pi_V}v_e$ make $e$ free as well. As a vertex moves
  forward in its order, the contribution of each fixed edge at
  that hole is nonincreasing. Hence
  $b_U(f)\le b_U(e)$ and $b_V(f)\ge b_V(e)$, so $f$ precedes $e$
  in the list, also in case of a tie. If $e$ uses $(1,0)$, it
  belongs to the prefix and so does $f$. This excludes the only
  configuration in which the two crossing counts differ.

  For (ii), start with a simple optimum with binary shifts and
  separators from \cref{lem:three-hole-shifts,lem:three-hole-separators}.
  Keep the totals $k_e$ fixed. In $T_{UV}$, consider the free
  edges with $k_e=1$, holding the shifts in the other tubes fixed;
  call these edges \emph{candidates}.
  Switching such an edge $e$ from $(0,1)$ to $(1,0)$ changes its
  cost against edges fixed at their common hole by
  $w_e(b_U(e)-b_V(e))$.

  For an edge $f$ in the other tube whose shift at the common
  hole is free, the separator puts the two vertices in port
  order. The local cost is the absolute difference of the shifts.
  An edge $f$ of shift $y$ and weight $w_f$ contributes
  $w_e w_f(1-2y)$ to the change at $U$, and the negative of that
  expression at $V$, where $e$ changes from $1$ to $0$. After
  division by $w_e$, their total adds the same offset to every
  candidate's score.

  Thus $(1,0)$ is cheaper precisely when the score plus this
  offset is negative. Use $(0,1)$ at equality. These choices
  form a prefix among the candidates and are realized by a
  prefix of the full list. The mixed costs can only decrease.
  The costs within $T_{UV}$ are $L(e,f)$ both before, by simplicity,
  and afterwards, by (i), so the reassignment preserves optimality.
  Repeat for the other two tubes. The lists depend only on the
  feet and separators, so the earlier thresholds remain valid.
\end{proof}

We enumerate a foot $p_H$ and a separator $q_H$ at each hole,
and a prefix in each tube. An empty hole contributes a single
choice of $(p_H,q_H)$, and an empty tube has only the empty prefix.
Ignoring isolated vertices, each of the nine choices has at most
$m+1$ positions. This gives at most $(m+1)^9$ combinations.

\subparagraph{The Network.}

Fix the feet, separators, and thresholds. Construct a directed flow
network $\mathcal F_G$ with source $s$, sink $t$, and nodes $e_1,e_2$
for each edge $e$. As in \cref{sec:algorithm}, the bit $x_{e,i}$ is
$1$ exactly when $e_i$ lies on the source side. A link of capacity $c$
from $s$ to a node with bit $x$ contributes $c(1-x)$, and a link
from that node to $t$ contributes $cx$. Between nodes with bits $x,x'$,
a directed link contributes $cx(1-x')$ and opposite links
$\dlink$ contribute $c|x-x'|$.

Put $C=1+\sum_{\{e,f\}\subseteq E}w_e w_f$. We encode the choices
of separators and thresholds as follows for a $UV$-edge $e$.
Apply the same rules cyclically to $VW$- and $WU$-edges.
\begin{itemize}
  \item \emph{Node assignment.} If $e$ is fixed or belongs to
    the prefix at $z_{UV}$, use $e_1$ at $U$ and $e_2$ at $V$.
    Otherwise use $e_2$ at $U$ and $e_1$ at $V$. The node used
    at a hole encodes the shift there. In either assignment,
    add the solid red link $e_2\link e_1$ of capacity $C$ to
    enforce $x_{e,2}\le x_{e,1}$. Thus when $k_e=1$, only the
    hole assigned to $e_1$ receives a unit.
    In \cref{fig:three-hole-flow-example}, the superscript marks that
    assignment. For example, $b_1^U$ encodes $\delta_U(b)$.
  \item \emph{Separators.} If $u_e$ is after $q_U$, the shift
    at $U$ is fixed to $1$. Add the dashed red link $s\link e_1$
    of capacity $C$. If $v_e$ is before $q_V$, the shift at $V$
    is fixed to $0$. Add the dashed red link $e_2\link t$ of
    capacity $C$. Both links apply when both ends are fixed.
\end{itemize}
The threshold therefore determines which of the two existing nodes
to use when a pair's cost depends on a local shift. The separators prescribe
values of individual bits through links to the terminals.

\begin{figure}[ht]
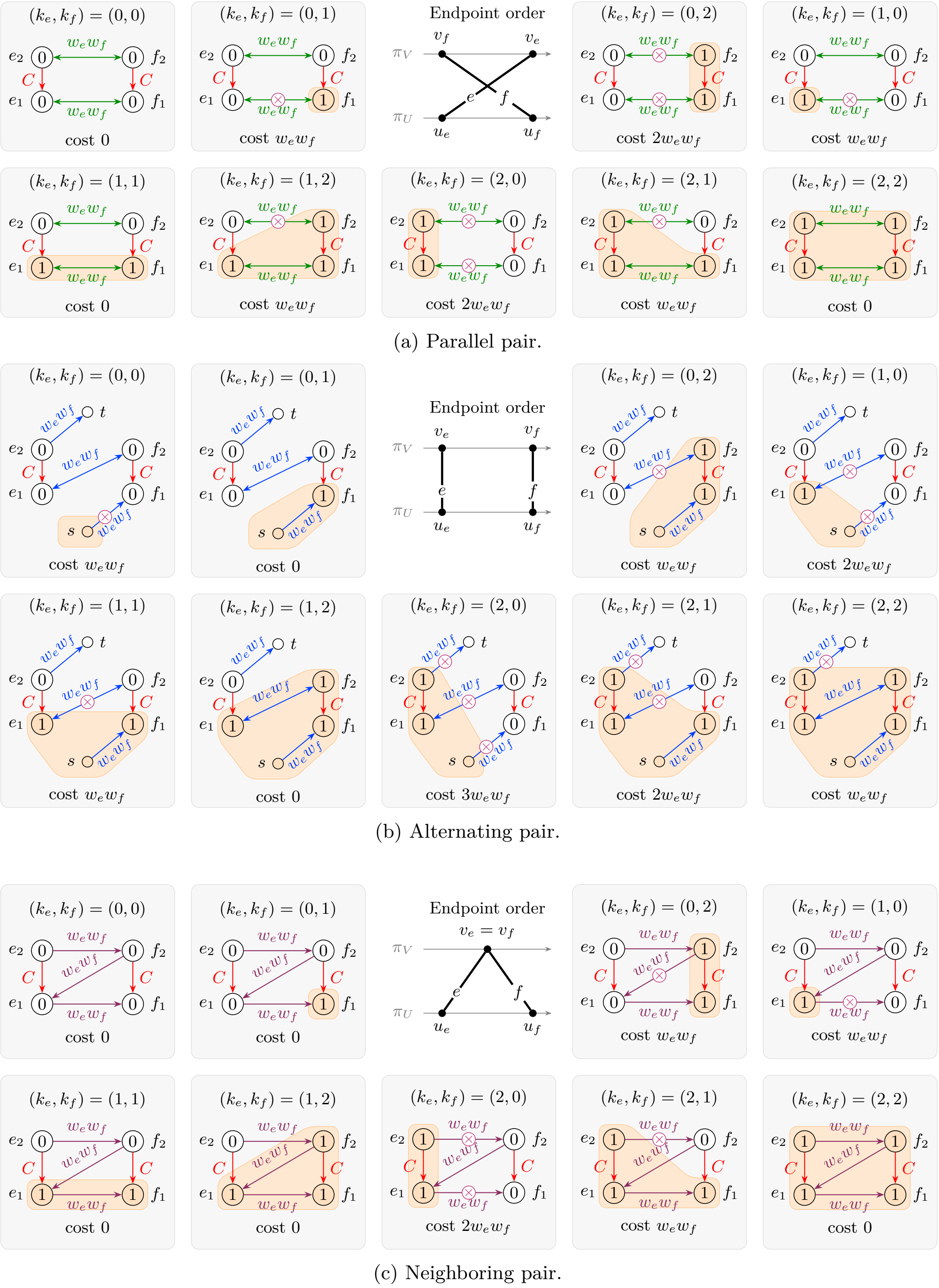

  \centering
  \begingroup
\input{figures/flow-cut.tex}
\renewcommand{\flowCaseLabels}[3]{%
  \node[anchor=south,inner sep=0pt] at ([yshift=4mm]case-top)
    {$(k_e,k_f)=(#1,#2)$};
  \node[anchor=north,inner sep=0pt] at ([yshift=-4mm]case-bottom)
    {cost \flowCost{#3}};
}

\begin{subfigure}{\linewidth}
  \centering
  \flowMeasureSketch{1}
  \resizebox{\linewidth}{!}{%
    \begin{tikzpicture}[flow diagram]
      \flowPlaceSketch
      \foreach \de/\df/\col/\row in \flowCasePositions {
        \begin{scope}[case position=28mm]
          \flowCasePanel{28mm}{
            \flowNodes{\de}{\df}{0}
            \draw[pair,green!55!black] (e2) -- node[above] {$w_e w_f$} (f2);
            \draw[pair,green!55!black] (e1) -- node[below] {$w_e w_f$} (f1);
            \ifnum\xetwo=\xftwo\relax\else
              \path (e2.east) -- node[midway,charged] {} (f2.west);
            \fi
            \ifnum\xeone=\xfone\relax\else
              \path (e1.east) -- node[midway,charged] {} (f1.west);
            \fi
            \pgfmathtruncatemacro{\paircost}{abs(\de-\df)}
            \flowCaseLabels{\de}{\df}{\paircost}
          }
        \end{scope}
      }
    \end{tikzpicture}%
  }\par
  \subcaption{\nolinenumbers{}Parallel pair.}
  \label{fig:three-hole-flow-opposite-order}
\end{subfigure}\par
\smallskip
\begin{subfigure}{\linewidth}
  \centering
  \flowMeasureSketch{0}
  \resizebox{\linewidth}{!}{%
    \begin{tikzpicture}[flow diagram]
      \flowPlaceSketch
      \foreach \de/\df/\col/\row in \flowCasePositions {
        \begin{scope}[case position=40mm]
          \flowCasePanel{40mm}{
            \flowNodes{\de}{\df}{1}
            \node[terminal,label=right:$t$] (t) at (.85,1.85) {};
            \node[terminal,fill=orange!25,label=left:$s$] (s) at (.85,-.85) {};
            \coordinate (case-top) at (t.north);
            \coordinate (case-bottom) at (s.south);
            \draw[pair,blue!75!cyan] (e1) -- node[above,sloped] {$w_e w_f$} (f2);
            \draw[soft] (s) -- node[below,sloped] {$w_e w_f$} (f1);
            \draw[soft] (e2) -- node[above,sloped] {$w_e w_f$} (t);
            \pgfmathanglebetweenpoints{\pgfpointanchor{s}{center}}{\pgfpointanchor{f1}{center}}
            \let\terminalangle\pgfmathresult
            \pgfmathsetmacro{\terminalbackangle}{\terminalangle+180}
            \ifnum\xeone=\xftwo\relax\else
              \path (e1) -- node[midway,charged] {} (f2);
            \fi
            \ifnum\xfone=0\relax
              \path (s.\terminalangle) -- node[midway,charged] {}
                ([shift={(\terminalbackangle:1.5mm)}]f1.\terminalbackangle);
            \fi
            \ifnum\xetwo=1\relax
              \path (e2.\terminalangle) -- node[midway,charged] {}
                ([shift={(\terminalbackangle:1.5mm)}]t.\terminalbackangle);
            \fi
            \pgfmathtruncatemacro{\paircost}{abs(\de-\df+1)}
            \flowCaseLabels{\de}{\df}{\paircost}
          }
        \end{scope}
      }
    \end{tikzpicture}%
  }\par
  \subcaption{\nolinenumbers{}Alternating pair.}
  \label{fig:three-hole-flow-same-order}
\end{subfigure}
\endgroup
  \par\smallskip
  \begin{subfigure}{\linewidth}
    \centering
    \begingroup
\input{figures/flow-cut.tex}
\flowMeasureSketch{2}
\resizebox{\linewidth}{!}{%
  \begin{tikzpicture}[flow diagram,y=1cm]
    \flowPlaceSketch
    \foreach \de/\df/\col/\row in \flowCasePositions {
      \begin{scope}[case position=\flowPanelWidth]
        \flowCasePanel[y=1cm]{\flowPanelWidth}{
          \flowNodes{\de}{\df}{0}
          \draw[neighboring link] (e2) -- node[above] {$w_e w_f$} (f2);
          \draw[neighboring link] (e1) -- node[below] {$w_e w_f$} (f1);
          \draw[neighboring link] (f2) -- node[above,sloped] {$w_e w_f$} (e1);
          \ifnum\xetwo>\xftwo\relax
            \path (e2.east) -- node[midway,charged] {} (f2.west);
          \fi
          \ifnum\xeone>\xfone\relax
            \path (e1.east) -- node[midway,charged] {} (f1.west);
          \fi
          \ifnum\xftwo>\xeone\relax
            \path (f2) -- node[midway,charged] {} (e1);
          \fi
          \pgfmathtruncatemacro{\paircost}{max(0,\de-\df)+max(0,\df-\de-1)}
          \node[anchor=south,inner sep=0pt] at ([yshift=4mm]case-top)
            {$(k_e,k_f)=(\de,\df)$};
          \node[anchor=north,inner sep=0pt] at ([yshift=-3mm]case-bottom)
            {cost \flowCost{\paircost}};
        }
      \end{scope}
    }
  \end{tikzpicture}%
}
\endgroup\par
    \subcaption{\nolinenumbers{}Neighboring pair.}
    \label{fig:three-hole-flow-neighboring-same}
  \end{subfigure}
  \caption{Cut costs $w_e w_f\,\crc_\delta(e,f)$ for edges of the same
    tube. As in \cref{fig:flow-pairs}, green, blue, and purple links
    encode parallel, alternating, and neighboring pairs, respectively.
    Orange marks the source side, and crossed circles mark charged links.
    Only the red links have capacity $C$. Panel~(\subref{fig:three-hole-flow-neighboring-same})
    shows $v_e=v_f$ and $u_e<_{\pi_U}u_f$. The other shared-endpoint case
    is symmetric.}
  \label{fig:three-hole-flow-same-tube}
\end{figure}

For two independent $UV$-edges, assume $u_e<_{\pi_U}u_f$. By
\cref{lem:three-hole-thresholds}(i), $\crc_\delta(e,f)=L(e,f)$, which by
\eqref{eq:three-hole-total-shifts} has the same two cut expressions
as in \cref{eq:cut-cost}, with $k_e,k_f$ as the annulus shifts:
\begin{equation}
  \label{eq:three-hole-same-cut-cost}
  \crc_\delta(e,f)=
  \begin{cases}
    |x_{e,1}-x_{f,1}|+|x_{e,2}-x_{f,2}|,&v_f<_{\pi_V}v_e,\\
    1-x_{f,1}+|x_{e,1}-x_{f,2}|+x_{e,2},&v_e<_{\pi_V}v_f .
  \end{cases}
\end{equation}
Add the following links of capacity $w_e w_f$
(\cref{fig:three-hole-flow-same-tube}).
\begin{itemize}
  \item If $v_f<_{\pi_V}v_e$, add $e_1\dlink f_1$ and $e_2\dlink f_2$.
  \item If $v_e<_{\pi_V}v_f$, add
    $s\link f_1$, $e_1\dlink f_2$, and $e_2\link t$.
\end{itemize}

For neighboring $UV$-edges, name $e,f$ so that $e$ comes first at
the distinct end. The two comparisons at the common vertex allow
$k_f-k_e=0$ or $1$ without a crossing. Thus, as in
\cref{eq:adjacent-cut-cost}, the cost is the distance from that interval:
\begin{equation}
  \label{eq:three-hole-neighboring-cut-cost}
  \begin{aligned}
    \crc_\delta(e,f)
      &= \max\{0,k_e-k_f\}+\max\{0,k_f-k_e-1\}\\
      &= x_{e,1}(1-x_{f,1})+x_{e,2}(1-x_{f,2})
         +x_{f,2}(1-x_{e,1}).
  \end{aligned}
\end{equation}
Add $e_1\link f_1$, $e_2\link f_2$, and $f_2\link e_1$,
each of capacity $w_e w_f$.

\begin{figure}[ht]
  \centering
  \begingroup
\input{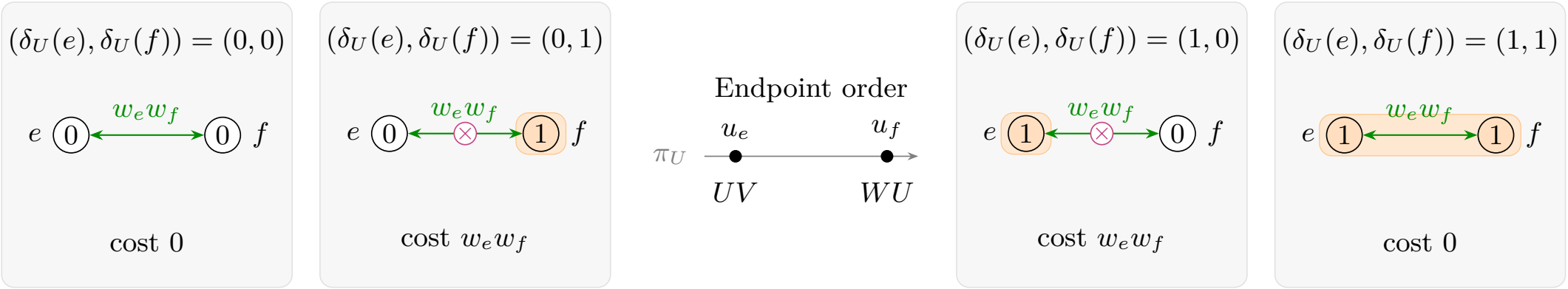}
\newcommand{\tripodMixedPair}[1]{%
  \sbox{\flowCaseBox}{%
    \begin{tikzpicture}[flow diagram,flow graph=1.0604]
      \draw[gray,-{Stealth[length=1.2mm]}] (-.35,.5) -- (2.05,.5);
      \node[anchor=east,gray] at (-.4,.5) {$\pi_U$};
      \node[anchor=south,inner sep=0pt,yshift=6mm] at (.85,.5) {Endpoint order};
      \node[graph endpoint,label=above:$u_e$] at ({1.7*#1},.5) {};
      \node[graph endpoint,label=above:$u_f$] at ({1.7*(1-#1)},.5) {};
      \node[below=1.7mm] at ({1.7*#1},.5) {$UV$};
      \node[below=1.7mm] at ({1.7*(1-#1)},.5) {$WU$};
    \end{tikzpicture}%
  }%
  \resizebox{\linewidth}{!}{%
    \begin{tikzpicture}[flow diagram]
      \flowPlaceSketch
      \foreach \xbit/\ybit/\col in {0/0/0,0/1/1,1/0/3,1/1/4}{
        \begin{scope}[xshift={\flowColumnStep*\col}]
          \flowCasePanel{32mm}{
            \ifnum#1=0\relax
              \ifnum\xbit=1\relax
                \ifnum\ybit=1\relax
                  \path[sourcearea] (-.28,.22) rectangle (1.98,.78);
                \else
                  \path[sourcearea] (-.28,.22) rectangle (.28,.78);
                \fi
              \else
                \ifnum\ybit=1\relax
                  \path[sourcearea] (1.42,.22) rectangle (1.98,.78);
                \fi
              \fi
            \else
              \def\rightsource{}
              \ifnum\ybit=1\relax
                \def\rightsource{-- (1.98,.25) -- (1.98,.78) -- (1.42,.78)}
              \fi
              \ifnum\xbit=1\relax
                \path[sourcearea] (-.28,.78) -- (-.28,.13)
                  -- (.54,-.56) -- (1.18,-.56) \rightsource
                  -- (1.18,.03) -- (.28,.78) -- cycle;
              \else
                \path[sourcearea] (.49,-.56) -- (1.18,-.56) \rightsource
                  -- (1.18,.05) -- (.49,.05) -- cycle;
              \fi
            \fi
            \ifnum\xbit=1\relax\def\xfill{orange!25}\else\def\xfill{white}\fi
            \ifnum\ybit=1\relax\def\yfill{orange!25}\else\def\yfill{white}\fi
            \node[bit,fill=\xfill,label=left:$e$] (x) at (0,.5) {$\xbit$};
            \node[bit,fill=\yfill,label=right:$f$] (y) at (1.7,.5) {$\ybit$};
            \ifnum#1=0\relax
              \draw[pair,green!55!black] (x) -- node[above] {$w_e w_f$} (y);
              \ifnum\xbit=\ybit\relax\else
                \path (x) -- node[midway,charged] {} (y);
              \fi
              \pgfmathtruncatemacro{\paircost}{abs(\xbit-\ybit)}
            \else
              \node[terminal,fill=orange!25,label=right:$s$] (s) at (.85,-.28) {};
              \node[terminal,label=left:$t$] (t) at (.85,1.28) {};
              \draw[soft] (s) -- node[below,sloped] {$w_e w_f$} (x);
              \draw[soft] (y) -- node[above,sloped] {$w_e w_f$} (t);
              \ifnum\xbit=0\relax
                \path (s) -- node[midway,charged] {} (x);
              \fi
              \ifnum\ybit=1\relax
                \path (y) -- node[midway,charged] {} (t);
              \fi
              \pgfmathtruncatemacro{\paircost}{1-\xbit+\ybit}
            \fi
            \node[inner sep=0pt] at (.85,1.76) {$(\delta_U(e),\delta_U(f))=(\xbit,\ybit)$};
            \node at (.85,-.95) {cost \flowCost{\paircost}};
          }
        \end{scope}
      }
    \end{tikzpicture}%
  }%
}
\begin{subfigure}{\linewidth}
  \centering
  \tripodMixedPair{0}\par
  \subcaption{\nolinenumbers{}$u_e<_{\pi_U}u_f$.}
  \label{fig:three-hole-flow-mixed-first}
\end{subfigure}\par
\smallskip
\begin{subfigure}{\linewidth}
  \centering
  \tripodMixedPair{1}\par
  \subcaption{\nolinenumbers{}$u_f<_{\pi_U}u_e$.}
  \label{fig:three-hole-flow-mixed-second}
\end{subfigure}
\endgroup
  \par\smallskip
  \begin{subfigure}{\linewidth}
    \centering
    \begingroup
\input{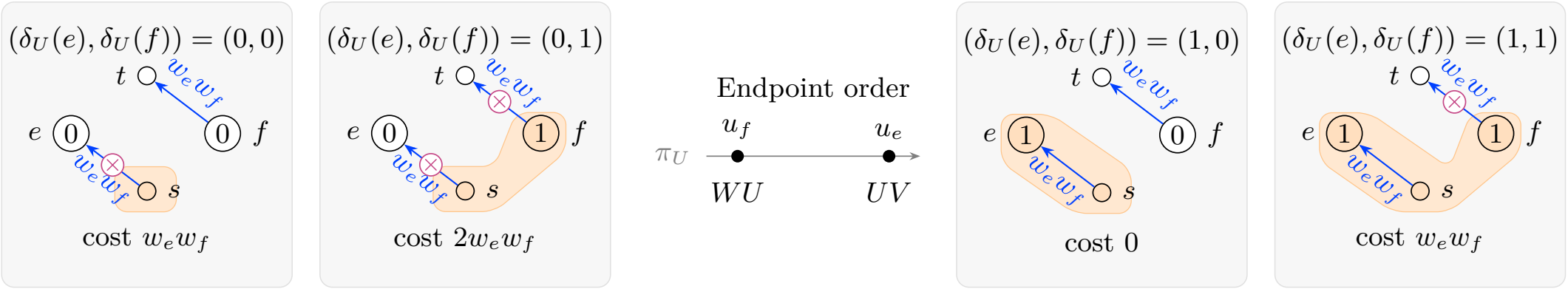}
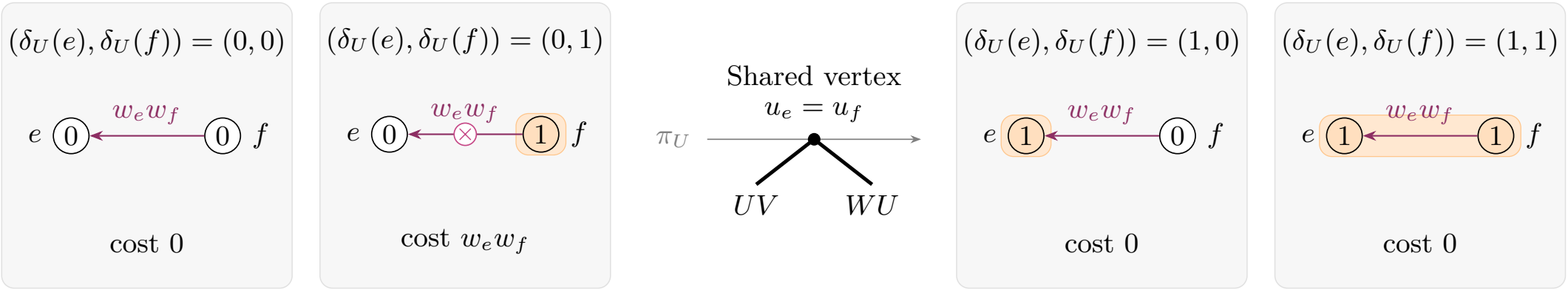
\sbox{\flowCaseBox}{%
  \begin{tikzpicture}[flow diagram,flow graph=1.0604]
    \draw[gray,-{Stealth[length=1.2mm]}] (-.35,.5) -- (2.05,.5);
    \node[anchor=east,gray] at (-.4,.5) {$\pi_U$};
    \node[anchor=south,inner sep=0pt,yshift=6mm] at (.85,.5) {Shared vertex};
    \draw[graph edge] (.85,.5) -- (.20,-.11) (.85,.5) -- (1.50,-.11);
    \node[graph endpoint,label={above:$u_e=u_f$}] at (.85,.5) {};
    \node[below] at (.20,-.11) {$UV$};
    \node[below] at (1.50,-.11) {$WU$};
  \end{tikzpicture}%
}
\resizebox{\linewidth}{!}{%
  \begin{tikzpicture}[flow diagram]
    \flowPlaceSketch
    \foreach \xbit/\ybit/\col in {0/0/0,0/1/1,1/0/3,1/1/4}{
      \begin{scope}[xshift={\flowColumnStep*\col}]
        \flowCasePanel{32mm}{
          \ifnum\xbit=1\relax\def\xfill{orange!25}\else\def\xfill{white}\fi
          \ifnum\ybit=1\relax\def\yfill{orange!25}\else\def\yfill{white}\fi
          \ifnum\xbit=1\relax
            \pgfmathsetmacro{\sourceend}{.28+1.7*\ybit}
            \path[sourcearea] (-.28,.22) rectangle (\sourceend,.78);
          \else
            \ifnum\ybit=1\relax
              \path[sourcearea] (1.42,.22) rectangle (1.98,.78);
            \fi
          \fi
          \node[bit,fill=\xfill,label=left:$e$] (x) at (0,.5) {$\xbit$};
          \node[bit,fill=\yfill,label=right:$f$] (y) at (1.7,.5) {$\ybit$};
          \draw[neighboring link] (y) -- node[above] {$w_e w_f$} (x);
          \ifnum\ybit>\xbit\relax
            \path (x) -- node[midway,charged] {} (y);
          \fi
          \pgfmathtruncatemacro{\paircost}{\ybit*(1-\xbit)}
          \node[inner sep=0pt] at (.85,1.76) {$(\delta_U(e),\delta_U(f))=(\xbit,\ybit)$};
          \node at (.85,-.95) {cost \flowCost{\paircost}};
        }
      \end{scope}
    }
  \end{tikzpicture}%
}
\endgroup\par
    \subcaption{\nolinenumbers{}$u_e=u_f$.}
    \label{fig:three-hole-flow-neighboring-different}
  \end{subfigure}
  \caption{Cut costs for a $UV$-edge $e$ and a $WU$-edge $f$.
    The left and right nodes encode $\delta_U(e)$ and $\delta_U(f)$,
    respectively. Each link has capacity $w_e w_f$. The separator $q_U$
    excludes the assignment $(0,1)$ in panels
    (\subref{fig:three-hole-flow-mixed-second}) and
    (\subref{fig:three-hole-flow-neighboring-different}).}
  \label{fig:three-hole-flow-different-tubes}
\end{figure}

For a $UV$-edge $e$ and a $WU$-edge $f$, let $e_i$ and $f_j$ be the
nodes that encode $\delta_U(e)$ and $\delta_U(f)$, respectively.
By \eqref{eq:three-hole-mixed-cost}, add the following links of
capacity $w_e w_f$ (\cref{fig:three-hole-flow-different-tubes}).
\begin{itemize}
  \item If $u_e<_{\pi_U}u_f$, add $e_i\dlink f_j$.
  \item If $u_f<_{\pi_U}u_e$, add $s\link e_i$ and $f_j\link t$.
  \item If $u_e=u_f$, add $f_j\link e_i$.
\end{itemize}

\subparagraph{An Example.}

\Cref{fig:three-hole-flow-example} compares two networks of the same
graph with five unit-weight edges. The vertex orders are
$u_a,u_b,u_d$ at $U$,
$v_b,v_c,v_a$ at $V$, and $w_d,w_c$ at $W$. The edges are
$a=u_av_a$, $b=u_bv_b$, $c=v_cw_c$, $d=w_du_d$, and $e=u_dv_a$.
Thus $a,e$ are neighbors in $T_{UV}$ and $d,e$ are neighbors in different
tubes. The pairs $a,b$ and $b,e$ show the two same-tube orders,
and $b,d$ and $b,c$ the two orders in different tubes.

In both choices, the separator $q_U$ is between $u_b$ and $u_d$, and $q_V$
precedes $v_b$. Thus $s\link e_1$ fixes $\delta_U(e)=1$ and
$s\link c_1$ fixes $\delta_V(c)=1$. Edges $b$ and $a$ are free. Their scores $b_U-b_V$ are $-1$ and $1$, respectively,
since the fixed end of $c$ lies between $v_b$ and $v_a$. The list for $z_{UV}$ is therefore $b,a$. We use
$z_{VW}=z_{WU}=0$ in both choices.

In the first choice, $q_W$ follows $w_c$, so $c_2\link t$
fixes $\delta_W(c)=0$. The threshold $z_{UV}=1$ assigns $b_1$
to $U$. In the second choice, $q_W$ lies between $w_d$ and $w_c$,
freeing the $W$-end of $c$. Here $z_{UV}=0$, so $b_1$ is assigned
to $V$. The same totals $(k_a,k_b,k_c,k_d,k_e)=(1,1,1,0,2)$
give shifts $(1,0)$ for $b$ in the first drawing and $(0,1)$
in the second. Accordingly, the sole crossing is $b,d$ at $U$
in the first drawing and $b,c$ at $V$ in the second. The paid
links are $b_1\link d_1$ and $b_1\link t$, respectively.

Both cuts have cost one and are globally optimal. A crossing-free
drawing could be put in tripod form by \cref{tripod:lem:normal-three}.
The pair $a,b$ would then require $k_a=k_b$, while the pairs with
$d$ would require $\delta_U(a)=\delta_U(b)$ and the pairs with $c$
would require $\delta_V(a)=\delta_V(b)+1$. These equations contradict
one another, giving $\crc(G)=1$.

\begin{figure}[ht]
  \centering
  \input{figures/tripod/flow-example.tex}
  \caption{The same unit-weight graph with two choices of $q_W$ and
    $z_{UV}$. At left, gray rays start at $p_H$ and short red marks
    indicate the separators $q_H$. Edge and column colors show the totals $k_e$ as
    in \cref{fig:flow-example}. At right, the superscript names the
    hole whose shift the node encodes. For example, $a_1^V$ is node
    $a_1$ and its bit gives $\delta_V(a)=1$, while $a_2^U$ gives
    $\delta_U(a)=0$. Node $b_1^U$ in (\subref{fig:three-hole-first-cut})
    becomes $b_1^V$ in (\subref{fig:three-hole-second-cut}), so the same
    bit $1$ puts the unit at the other hole. Orange nodes lie on the
    source side. Green and blue links also encode mixed pairs with
    opposite links and terminal links, respectively. Crossed circles
    mark the single crossing and the corresponding charged link.}
  \label{fig:three-hole-flow-example}
\end{figure}

\begin{proposition}
  \label{prop:three-hole-mincut}
  For a cyclically ordered weighted tripartite graph, $\crc(G)$ and an optimal shift
  assignment can be computed by finding minimum $s$--$t$ cuts
  in $O(m^9)$ networks, each with $2m+2$ nodes and $O(m^2)$
  links. The networks can each be constructed in $O(m^2)$
  arithmetic operations and have integer capacities in
  $O(m^2\hat{w}^2)$.
\end{proposition}
\begin{proof}
  In each network the cut for $k_e=1$ for every edge crosses
  no capacity-$C$ link. It gives at most one crossing per pair
  in the same tube by \eqref{eq:three-hole-total-shifts} and the
  threshold rule. Pairs in different tubes also cross at most
  once by the separator rule and \eqref{eq:three-hole-mixed-cost}.
  Its cost is at most $\sum_{\{e,f\}\subseteq E}w_e w_f<C$.
  A minimum cut therefore respects all capacity-$C$ links.
  The remaining links charge $w_e w_f\,\crc_\delta(e,f)$ for
  every pair, so the cut cost is the weighted crossing number
  of the encoded drawing.

  Conversely, by \cref{lem:three-hole-thresholds}(ii), some network
  encodes an optimal drawing. The minimum over all networks
  therefore equals $\crc(G)$. The number of choices and the
  construction give the stated bounds.
\end{proof}

\thmpopcn*\label{thm:popcn*}
\begin{proof}
Apply \cref{prop:three-hole-mincut}.
Each of the $O(m^9)$ networks has $M=O(m^2)$ links and can be constructed
in $O(m^2)$ arithmetic operations by inspecting each pair of edges. Its
capacities are $O(m^2\hat{w}^2)$.
The deterministic minimum-cost flow algorithm of van den Brand
et al.~\cite{BrandCPKLGSS-FOCS23} computes a minimum $s$--$t$ cut in
each network in $M^{1+o(1)}\log(2+m\hat{w}) = O(m^{2+o(1)}\log \hat{w})$ time.
Taking the minimum over the $O(m^9)$ networks thus takes
$O(m^{11+o(1)}\log \hat{w})$ time.
\end{proof}

\clearpage
\section{Python Verification of Tripod Triples}
\label{app:tripod-code}
The following Python script checks parts (i)--(iv) of \cref{lem:three-edges} for the tube
patterns $(UV,UV,UV)$ and $(UV,UV,VW)$. The holes $U,V,W$ are numbered
$0,1,2$, respectively.

\begin{nolinenumbers}
\begin{lstlisting}[
  language=Python,
  basicstyle=\footnotesize\ttfamily,
  keywordstyle=\bfseries\color{green!45!black},
  stringstyle=\color{red!65!black},
  commentstyle=\itshape\color{teal!70!black},
  columns=fullflexible, keepspaces=true, showstringspaces=false,
  breaklines=true, breakatwhitespace=true, postbreak=\mbox{\(\hookrightarrow\)\space},
  frame=none, backgroundcolor={}
]
from collections import Counter
from itertools import combinations, permutations, product
from typing import NamedTuple

TUBES = ((0, 1), (1, 2), (2, 0))
PATTERNS = ((0, 0, 0), (0, 0, 1))
ANCHORS = ((0, 1, 2), (1, 0, 2), (2, 0, 1))

class Edge(NamedTuple):
    tube: int
    ranks: tuple[int, int]
    shifts: tuple[int, int]

class Pair(NamedTuple):
    d: tuple[int, ...]
    costs: tuple[int, ...]
    preferred: tuple[bool, ...]
    crossings: int

    @property
    def two_sided(self):
        return len(self.d) == 2 and min(self.d) <= -1 and max(self.d) >= 2

    @property
    def in_d3(self):
        return (self.crossings <= 3
                or (self.crossings == 4 and len(self.costs) == 2
                    and sorted(self.costs) == [0, 3]
                    and self.preferred[0] == self.preferred[1]))

def pair(e, f):
    e_holes, f_holes = TUBES[e.tube], TUBES[f.tube]
    d, preferred = [], []
    for i, hole in enumerate(e_holes):
        if hole not in f_holes:
            continue
        j = f_holes.index(hole)
        d_h = f.shifts[j] - e.shifts[i] + (f.ranks[j] < e.ranks[i])
        d.append(d_h)
        preferred.append(d_h >= 1 if e.tube == f.tube else f.tube == hole)
    costs = tuple(abs(d_h - p_h) for d_h, p_h in zip(d, preferred))
    if len(d) == 1:
        crossings = costs[0]
    else:
        crossings = min(abs(d[0] - p) + abs(d[1] - (1 - p)) for p in (0, 1))
    return Pair(tuple(d), costs, tuple(preferred), crossings)

def move(edges, anchor):
    e = edges[anchor]
    result = list(edges)
    for index, f in enumerate(edges):
        if index == anchor:
            continue
        data = pair(e, f)
        if data.crossings <= 1:
            continue
        shifts = list(f.shifts)
        common = set(TUBES[e.tube]) & set(TUBES[f.tube])
        holes = (h for h in TUBES[e.tube] if h in common)
        for hole, cost in zip(holes, data.costs):
            i, j = TUBES[e.tube].index(hole), TUBES[f.tube].index(hole)
            diff = e.shifts[i] - f.shifts[j]
            step = min(cost, data.crossings - 1)
            assert step <= abs(diff), ("step overshoots", e, f)
            shifts[j] += ((diff > 0) - (diff < 0)) * step
        result[index] = f._replace(shifts=tuple(shifts))
    return tuple(result)

def configurations(pattern):
    at = [tuple((i, TUBES[tube].index(h)) for i, tube in enumerate(pattern)
                if h in TUBES[tube]) for h in range(3)]
    free = [incidence for row in at for incidence in row[1:]]
    for orders in product(*(permutations(range(len(row))) for row in at)):
        ranks = [[0, 0] for _ in pattern]
        for row, order in zip(at, orders):
            for (e, end), rank in zip(row, order):
                ranks[e][end] = rank
        shifts = [[0, 0] for _ in pattern]
        for values in product(range(-4, 5), repeat=len(free)):
            for (e, end), value in zip(free, values):
                shifts[e][end] = value
            yield tuple(Edge(t, tuple(r), tuple(s)) for t, r, s in zip(pattern, ranks, shifts))

def check_triples():
    pairs = tuple(combinations(range(3), 2))
    positive_counts = Counter()
    print("(i) The drawing remains in D3 under each of the three moves.")
    print("(ii) Summed over the three moves, the crossing counts between the other two edges do not increase.")
    print("(iii) The three rho terms sum to at most 1. Equality holds exactly for two-sided partners")
    print("      that are disjoint from each other, agree in their preferred comparisons at both ends,")
    print("      and cross the chosen edge twice and three times, respectively.")
    print("(iv) Two-sided partners of the same edge with equal d-values cross at most once.")
    print("      Their three rho terms sum to -2.")
    print()
    for pattern in PATTERNS:
        total = eligible = positive = 0
        equal_count = 0
        negative_outside_iv = 0
        for edges in configurations(pattern):
            total += 1
            old = {p: pair(edges[p[0]], edges[p[1]]) for p in pairs}
            if any(not data.in_d3 for data in old.values()):
                continue
            eligible += 1
            cr_change = 0
            rho_terms = []
            equal_d_anchor = None
            positive_profile = None
            positive_anchor = None
            for a, f, g in ANCHORS:
                new = move(edges, a)
                after = {p: pair(new[p[0]], new[p[1]]) for p in pairs}
                assert all(data.in_d3 for data in after.values()), ("(i)", edges, a)
                for x in (f, g):
                    p = tuple(sorted((a, x)))
                    before = old[p]
                    expected = before.crossings if before.crossings <= 1 else int(not before.two_sided)
                    assert after[p].crossings == expected, ("anchor pair", edges, a, x)
                before_fg, after_fg = old[f, g], after[f, g]
                cr_change += after_fg.crossings - before_fg.crossings
                rho_terms.append((after_fg.crossings > 0) - (before_fg.crossings > 0))
                af, ag = pair(edges[a], edges[f]), pair(edges[a], edges[g])
                if af.two_sided and ag.two_sided:
                    if af.d == ag.d:
                        equal_d_anchor = a
                        assert before_fg.crossings <= 1, ("(iv)", edges, a)
                    if (af.preferred == ag.preferred and before_fg.crossings == 0
                            and {af.crossings, ag.crossings} == {2, 3}):
                        larger = af if af.crossings == 3 else ag
                        positive_profile = (larger.costs, int(larger.preferred[0]))
                        positive_anchor = a
            rho = sum(rho_terms)
            assert cr_change <= 0, ("(ii)", edges, cr_change)
            assert rho <= 1 and (rho == 1) == (positive_profile is not None), ("(iii)", edges, rho)
            if equal_d_anchor is not None:
                assert rho == -2 and rho_terms[equal_d_anchor] == 0, ("(iv)", edges, rho_terms)
                equal_count += 1
            elif rho == -2:
                negative_outside_iv += 1
            if positive_profile is not None:
                assert rho_terms[positive_anchor] == 1 and sorted(rho_terms) == [0, 0, 1], (
                    "(iii) contributions", edges, rho_terms
                )
                positive += 1
                positive_counts[positive_profile] += 1
        types = "/".join(("UV", "VW", "WU")[t] for t in pattern)
        print(f"{types:<8} {eligible:>4}/{total:<5} in D3 | (i) OK | (ii) OK | "
              f"(iii) OK ({positive} with sum +1) | (iv) OK ({equal_count} with equal d)")
        print(f"         Triples with sum -2 outside (iv): {negative_outside_iv}")
    print()
    print("Positive triples in UV/UV/UV have disjoint partners on the same side of the anchor.")
    for (larger, side), count in sorted(positive_counts.items()):
        print(f"  profiles (1, 1) and {larger}, preferred comparison at U = {side}: {count}")

if __name__ == "__main__":
    check_triples()
\end{lstlisting}
\end{nolinenumbers}

\end{document}